\documentclass[twocolumn]{aastex7}

\usepackage{multirow}
\usepackage{booktabs}
\usepackage{soul}
\usepackage{amsmath}

\begin{document}

\title{Revisiting V375\,Cep and NGC\,7142 in the Gaia Era: An Eclipsing Binary and Its Open Cluster Environment}

\author[0000-0002-9846-3788]{G\"{o}khan Y\"{u}cel}
\affiliation{Department of Space Sciences and Technologies, Faculty of Science, Akdeniz University, 07058, Antalya, T\"{u}rkiye}\email[show]{gokhannyucel@gmail.com}  

\author[0000-0003-4070-4881]{Eric L. Sandquist}
\affiliation{Department of Astronomy, San Diego State University, San Diego, CA 92182, USA}
\email{esandquist@sdsu.edu}

\author[0000-0003-2575-9892]{Remziye Canbay}
\affiliation{Department of Space Sciences and Technologies, Faculty of Science, Akdeniz University, 07058, Antalya, T\"{u}rkiye}
\email{rmzycnby@gmail.com}

\author[0000-0003-0509-2656]{Matthew Shetrone}
\affiliation{University of California Observatories, University of California Santa Cruz, Santa Cruz, CA 95064, USA}
\email{mshetrone@ucolick.org}

\author[0000-0002-3125-9010]{Volkan Bak{\i}\c{s}}
\affiliation{Department of Space Sciences and Technologies, Faculty of Science, Akdeniz University, 07058, Antalya, T\"{u}rkiye}
\email{volkanbakis@akdeniz.edu.tr}

\author[0000-0003-3510-1509]{Sel\c{c}uk Bilir}
\affiliation{Department of Astronomy and Space Sciences, Faculty of Science, Istanbul University, 34119, Istanbul, T\"{u}rkiye}
\email{sbilir@istanbul.edu.tr}


\defcitealias{Sandquist2013a}{S13}

\begin{abstract}
We present a comprehensive analysis of the detached eclipsing binary V375\,Cep and its host open cluster NGC\,7142 by combining photometric, spectroscopic, astrometric, chemical, and evolutionary constraints. For the first time, the spectra of the two components of V375\,Cep are disentangled and analyzed independently. We derive masses of $1.294^{+0.020}_{-0.018}$ and $0.873^{+0.015}_{-0.013}\,M_\odot$, radii of $1.628^{+0.016}_{-0.018}$ and $0.895^{+0.031}_{-0.020}\,R_\odot$, effective temperatures of $6060^{+157}_{-62}$ and $5072^{+197}_{-43}$ K, and metallicities of $[{\rm Fe/H}]=+0.19^{+0.11}_{-0.02}$ and $+0.22^{+0.08}_{-0.06}$ dex for the primary and secondary, respectively. \texttt{MESA} binary evolution models indicate an age of $3.3\pm0.1$ Gyr and predict that the primary will fill its Roche lobe in about 1.2 Gyr, initiating future mass transfer. For NGC~7142, the MCMC analysis of \textit{Gaia} DR3 photometry using PARSEC isochrones yields a distance of $2467^{+205}_{-100}$ pc, an age of $3.3^{+0.7}_{-0.4}$ Gyr, and a mildly super-solar metallicity of [Fe/H]$=+0.19^{+0.06}_{-0.07}$ dex. We identify eight BSS candidates and obtain a photometric binary fraction of $0.390\pm0.023$ for systems with $q\geq0.5$. The close agreement between V375\,Cep and NGC\,7142 in astrometry, systemic velocity, kinematics, Galactic orbital properties, age, reddening, and metallicity strongly supports cluster membership. The detailed abundance pattern of the primary is also broadly consistent with published cluster abundances, although element-dependent differences remain. These results establish V375\,Cep as a well-characterized benchmark for testing stellar and binary evolution in the controlled environment of an intermediate-age open cluster.
\end{abstract}



\makeatletter\def\Hy@Warning#1{}\makeatother
\section{Introduction} 

Eclipsing binary (EB) systems are among the most important astrophysical laboratories for determining the fundamental properties of stars with high precision. The combined analysis of photometric light curves (LCs) and spectroscopic radial velocity (RVs) measurements enables direct and largely model-independent determinations of stellar masses, radii, and orbital parameters, from which effective temperatures, surface gravities, luminosities, and chemical compositions can be reliably derived. Among the different classes of EBs, detached eclipsing binaries (DEBs) are particularly valuable because their components evolve with little or no mass and angular momentum exchange, allowing their intrinsic stellar properties to be determined with exceptional accuracy. Consequently, the precise masses and radii obtained from DEBs provide some of the most stringent observational constraints on stellar structure and evolution models and serve as fundamental benchmarks for calibrating stellar properties across a broad range of masses and evolutionary stages \citep{Andersen1991, Torres2010}.

Over the past two decades, studies of EBs have evolved from analyses of individual systems to large, homogeneous investigations that underpin modern stellar astrophysics. Extensive catalogs of chromospherically active binaries \citep{Strassmeier1988, Strassmeier1993, Karatas2004, Eker2008}, contact binaries \citep{Pribull2003, Bilir2005, Bulut2022}, Algol-type systems \citep{Budding2004, Ibanoglu2006}, and DEBs \citep{Eker2014, Southworth2015} have provided statistically significant samples for investigating stellar populations and establishing robust empirical calibrations. Building upon these observational resources, \citet{Eker2015, Eker2018} established increasingly precise empirical mass--luminosity relations spanning a broad range of stellar masses, while complementary studies significantly improved the empirical calibration of bolometric luminosities and other fundamental stellar parameters \citep{Torres2010, Eker2020, Eker2021a, Eker2021b, Eker2022,  Yucel2026a, Sowell2026}. In parallel, comprehensive analyses combining high-precision photometry with high-resolution spectroscopy have substantially improved the physical parameters of numerous DEBs \citep{Southworth2011, Southworth2013, Yucel2025, Yucel2026b}. Together, these observational advances have provided increasingly stringent empirical constraints for contemporary stellar evolution models, including BaSTI \citep{Pietrinferni2004}, DSEP \citep{Dotter2008}, MESA \citep{Paxton2011}, MIST \citep{Choi2016}, and PARSEC \citep{Bressan2012}, Victoria-Regina \citep{VandenBerg2014}, and Yale-Potsdam \citep{Spada2017}.

Open clusters (OCs) are among the most powerful natural laboratories for testing stellar evolution because their member stars are generally assumed to have formed from the same molecular cloud, sharing a common age, initial chemical composition, distance, and interstellar reddening \citep{Friel1995, Lada2003}. These shared properties enable direct comparisons between cluster parameters derived from isochrone fitting and those obtained from independent observational techniques, providing stringent tests of stellar evolution models. 

The scientific value of an OC is further enhanced when it hosts a DEB near the main-sequence turnoff (MSTO), as the accurately measured masses and radii of the binary components provide independent constraints on the OC age and evolutionary state \citep{Sandquist2003, Sandquist2013b}. In this regard, the old Galactic OC NGC\,7142 represents an important benchmark system because it hosts the DEB V375\,Cep at its MSTO. Using combined photometric and spectroscopic observations, \citet[hereafter S13]{Sandquist2013a} determined the physical properties of V375\,Cep with high precision and demonstrated that the binary provides a reliable age estimate for the cluster. They also found that the secondary component has an inflated radius, suggesting that magnetic activity may influence its structure and should therefore be considered when comparing observations with stellar evolution models. 

In recent years, the Gaia mission \citep{Gaia-mission-2016} has revolutionized studies of Galactic OCs by enabling highly reliable membership determinations and unprecedentedly precise measurements of OC structural and fundamental parameters \citep{CantatGaudin2018, CantatGaudin2020, Hunt2023}. Together with advances in high-resolution spectroscopy and modern stellar evolution calculations, these developments now make it possible to investigate benchmark systems such as V375\,Cep and NGC\,7142 within a far more comprehensive and self-consistent framework. However, despite these advances, no previous study has combined a Gaia DR3-based cluster analysis, updated binary modeling, detailed chemical abundance determinations, and modern stellar evolution calculations into a single, self-consistent investigation of V375\,Cep and NGC\,7142.

In this study, we present a comprehensive and self-consistent investigation of the DEB V375\,Cep and its host OC NGC\,7142 by combining contemporary photometric, spectroscopic, astrometric, and stellar evolution techniques within a unified framework. We first perform a new Gaia DR3-based analysis of NGC\,7142 to derive its structural and fundamental parameters through membership determination, radial density profile analysis, and Markov Chain Monte Carlo (MCMC) isochrone fitting. We then determine the orbital and physical properties of V375\,Cep through a simultaneous analysis of multiband $BVR_CI_C$ LCs and high-resolution spectroscopic observations. The disentangled spectra of the individual components are subsequently used to derive their atmospheric parameters and detailed chemical abundances. Finally, the accurately determined masses, radii, and chemical composition are used as observational constraints for stellar evolution calculations with the Modules for Experiments in Stellar Astrophysics \citep[MESA;][]{Paxton2011, Paxton2015, Paxton2018, Paxton2019, Jermyn2023}, enabling an independent determination of the evolutionary status and age of the system. By analyzing the binary and its host cluster within the same observational and theoretical framework, we directly compare their independently derived ages, chemical compositions, and evolutionary properties, providing a stringent assessment of their mutual consistency. This integrated approach offers the first comprehensive Gaia DR3-based characterization of the V375\,Cep--NGC\,7142 system and establishes one of the most detailed benchmark studies of a DEB in an old Galactic OC.

\section{Data}

\subsection{Gaia-DR3 Data}

Gaia DR3 \citep{Gaia2023} was used as the primary astrometric and photometric dataset for the analysis of NGC\,7142. The initial equatorial coordinates of the cluster center ($\alpha = 21^{\rm h}45^{\rm m}09^{\rm s}.61, \delta= +65^{\rm o}46^{'} 55^{''}.2$ in J2000) were adopted from \citet{CantatGaudin2020} solely to define the query region, and all Gaia DR3 sources within a circular field of radius $70\arcmin$ were retrieved. The search radius was chosen to sample a region well beyond the expected spatial extent of the cluster and to reliably estimate the surrounding field-star density. At the isochrone-based distance of NGC\,7142, this radius corresponds to approximately 50 pc, about 2.8 times the tidal radius of $17.75\pm7.49$ pc reported by \citet{Angelo2023}. Although this field is sufficiently large to characterize the structural properties of the cluster, it may not encompass the full extent of its potential tidal tails, whose identification is beyond the scope of the present study. The query returned a total of 182,848 sources with apparent magnitudes brighter than $G=22$ mag. For each source, the equatorial coordinates ($\alpha$, $\delta$), proper-motion components ($\mu_{\alpha}\cos\delta$, $\mu_{\delta}$), trigonometric parallax ($\varpi$) and its associated uncertainty, together with the $G$, $G_{\rm BP}$, and $G_{\rm RP}$ photometric magnitudes, were extracted from the Gaia DR3 catalog. The literature coordinates were used only as an initial reference for the data extraction, whereas the final cluster center was re-determined from the spatial distribution of the probable cluster members during the structural analysis. This dataset forms the basis for the determination of the structural properties, membership, and fundamental astrophysical parameters of NGC\,7142.

\subsection{LC Data}

\subsubsection{$BVR_CI_C$ Photometric Data}

Our Johnson-Cousins $BVR_CI_C$ photometry of the cluster has largely been described before \citep{Sandquist2011,Sandquist2013a}, but there are some updates since those studies. The imagery was obtained at the Mount Laguna Observatory (MLO) 1m telescope using the CCD2005 camera, a 2048 × 2048 pixel CCD with a field of view about $13\farcm5$ on a side. Since the time of the original studies, it was discovered that there was a nonlinearity in the CCD's response at high count levels due to improperly set readout amplifier voltages during the period December 2008 to November 2013. The correction (D. Leonard 2016, private communication) 
\begin{align} 
\nonumber
\rm{ADU}_{cor} &= \rm{ADU} \times [1.01353 - 0.11576 ({\rm ADU} / 32767) \\ &+ 0.0296378 ({\rm ADU} / 32767)^2] ,
\nonumber
\end{align}
was applied to flat field and cluster images using the procedure \texttt{irlincor}.
While not a major effect on our NGC 7142 photometry, it does improve the relative photometry somewhat.

In the LCs presented here, we employed aperture photometry using the \texttt{DAOPHOT} package within \texttt{IRAF} \citep{Tody1986, Tody1993}. We used 12 apertures to photometer all stars on each frame, and constructed a curve of growth using the routine \texttt{mkapfile}. The curve of growth was used to correct the magnitudes measured in the aperture with the highest signal-to-noise ratio to that of a common large radius. We then used an ensemble photometry technique \citep{Honeycutt,Sandquist2003b} to adjust the zero-points for each image in order to minimize the median magnitude difference for stars from observation to observation.

\subsubsection{TESS Data}

The Transiting Exoplanet Survey Satellite (TESS) observed V375\,Cep in four sectors (16, 17, 18, and 24) between September 2019 and May 2020, with an exposure time of 1800\,s. The LCs were obtained from the A PSF-Based Approach to TESS High Quality Data Of Stellar Clusters \citep[PATHOS;][]{Nardiello2020} via \texttt{lightkurve} v2.5.0. The TESS LCs for individual sectors are shown in Figure~\ref{fig:TESS}. Only data points passing the \texttt{quality\_mask=hard} criterion were considered. Details of the TESS mission are given by \citet{Ricker2015}. The use of TESS data in the LC modeling is discussed in \S~\ref{analysis}.


\subsection{Spectroscopic Data and Radial Velocities}

The spectra for V375 Cep were described previously in \citetalias{Sandquist2013a}, obtained at the Hobby–Eberly Telescope with the High Resolution Spectrograph \citep[HRS;][]{Tull98}. V375 Cep was observed in 2008, 2010, and 2011 at a resolution $R = 15 000$, with wavelengths covering $4825-6750$ \AA \: with a small break at 5800 \AA \: between red and blue CCDs. The data were reduced using the \texttt{echelle} package within \texttt{IRAF} for bias and scattered light removal, one-dimensional spectrum extraction, and wavelength calibration.

Radial velocities for V375 Cep are the same as those presented in \citetalias{Sandquist2013a}, determined from cross-correlation with a solar spectrum \citep{Hinkle} in the range $4880-5750$ \AA \: using the \texttt{IRAF} task \texttt{fxcor} \citep{Tonry1979}. The velocities were put on a standard system using corrections derived from standard stars observed on the same night or adjacent nights. The corrections showed good stability (variations of only a few tenths of a km s$^{-1}$) from night to night, but were more significant from season to season.  

\section{Data Analyses}

\subsection{NGC\,7142}

\subsubsection{Structural Parameters}
The structural properties of NGC\,7142 were investigated using the Gaia DR3 astrometric and photometric dataset extracted within a radius of $70\arcmin$ from the initial cluster center. Before the structural analysis, standard Gaia DR3 astrometric and photometric quality criteria were applied to exclude sources with unreliable measurements. We kept only sources with a five-parameter astrometric solution (\texttt{astrometric\_params\_solved} $=31$), so that both proper-motion components and trigonometric parallaxes were available. In addition, we imposed a constraint on the Renormalized Unit Weight Error (RUWE), which measures the goodness-of-fit of the Gaia astrometric solution after correcting for its dependence on magnitude and color index \citep{Lindegren2021}. We also excluded sources with RUWE$>$1.4, a commonly adopted threshold to remove sources with potentially unreliable or non-single-star astrometric solutions \citep{Gaia2021}. These cuts improve the overall data quality while keeping the sample as complete as possible. All parameters and their uncertainties were treated consistently throughout the study.

\begin{figure}[htbp]
\centering
\includegraphics[width=0.45\textwidth,keepaspectratio]{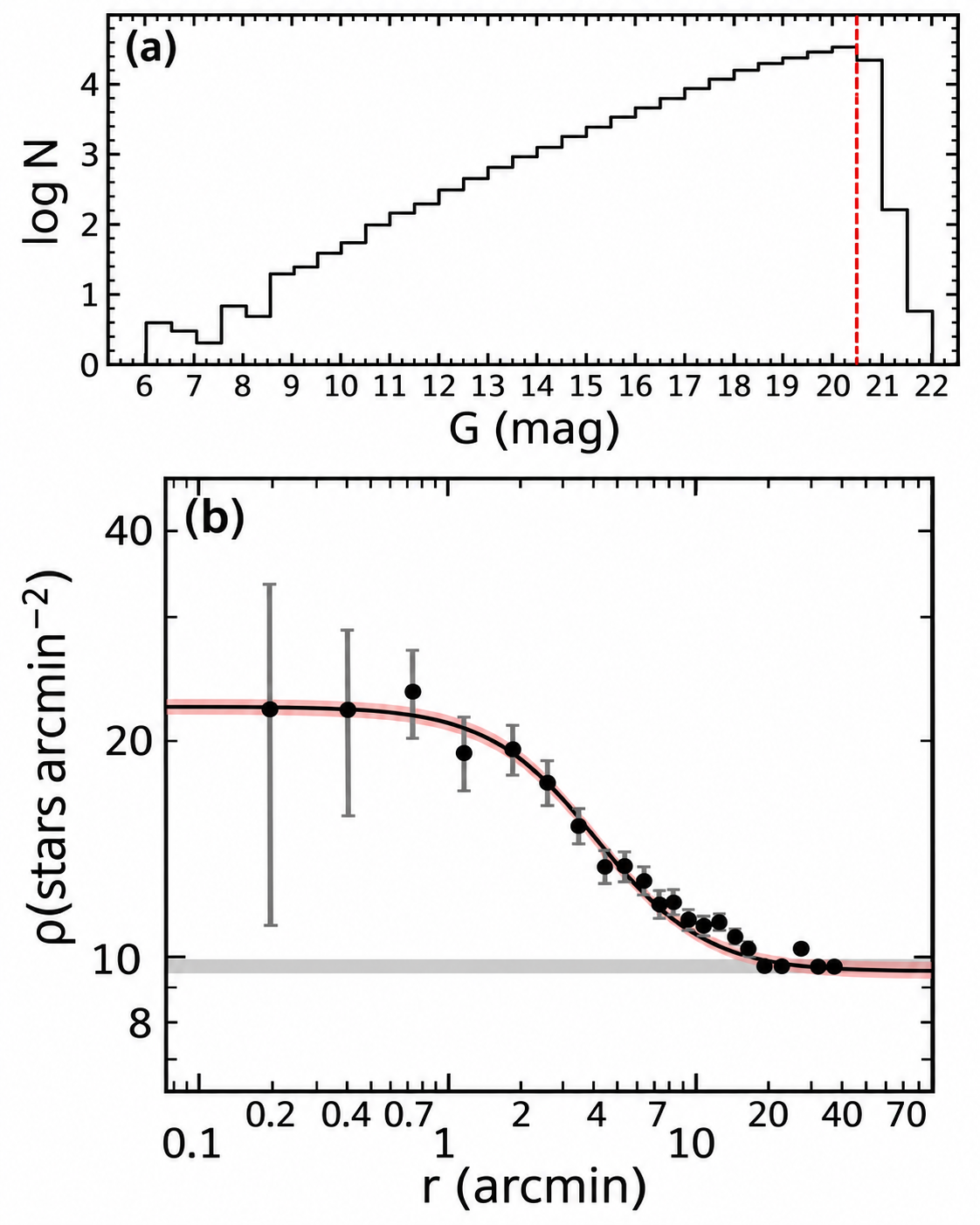}
\caption{Stellar number counts as a function of the Gaia $G$-band magnitude, used to determine the photometric completeness limit (panel a). The vertical dashed line indicates the adopted photometric completeness limit of $G=20.5$ mag}. Radial density profile of NGC\,7142 together with the best-fitting King model (panel b). The black solid curve shows the fitted King profile, the red shaded region represents its uncertainty, the horizontal gray band marks the background stellar density.
\label{fig:ngc7142_rdp}
\end{figure}

The photometric completeness of the NGC\,7142 sample was assessed from the stellar number counts as a function of the Gaia $G$-band magnitude. As shown in Figure~\ref{fig:ngc7142_rdp}a, the source counts increase toward fainter magnitudes, peak at $G\approx20.5$ mag, and then decline due to decreasing detection efficiency. Accordingly, $G=20.5$ mag was adopted as the photometric completeness limit, and only stars brighter than this threshold were retained for the subsequent analyses, yielding a final photometric sample of 128 270 stars. This procedure has previously been adopted in Gaia-based analyses of OCs and has been shown to provide reliable photometric completeness limits \citep[e.g.,][]{Koc2022, Akbulut2021, Cakmak2024}.

The sample was subsequently used to construct the cluster's radial density profile (in that annulus RDP). Stellar surface densities were calculated in concentric annuli centered on the adopted cluster coordinates, where the stellar density in each annulus was computed as the ratio of the number of stars in that annulus ($N_i$) to the corresponding annular area ($A_i$). The resulting RDP describes the variation of the projected stellar density with radial distance from the cluster center and forms the basis for determining the structural parameters of the OC. The observed RDP was modeled using the empirical density profile introduced by \citet{King1962}, $\rho(r)=f_{\rm bg}+f_0/[1+(r/r_{\rm c})^2]$, where $r$ is the projected distance from the cluster center, $f_0$ is the central stellar density, $r_{\rm c}$ is the core radius, and $f_{\rm bg}$ is the background stellar density. The optimal model parameters were obtained by minimizing the $\chi^2$ statistic between the observed and model density profiles. The resulting RDP together with the best-fitting King profile is presented in Figure~\ref{fig:ngc7142_rdp}b.

From the best-fitting King profile, we derived a central stellar density of $f_{\rm 0} = 12.87 \pm 0.39$ stars arcmin$^{-2}$, a core radius of $r_{\rm c} = 3.27 \pm 0.21$ arcmin, and a background stellar density of $f_{\rm bg}=9.50 \pm 0.19$. As shown in Figure~\ref{fig:ngc7142_rdp}b, the fitted profile reaches the background level, represented by the horizontal gray band, at $\sim25'$, which was adopted as the cluster limiting radius ($r_{\rm lim}=25'$). Only stars within $r_{\rm lim}$ were retained for the determination of the cluster's fundamental parameters, while those outside this radius were excluded to reduce field-star contamination. The concentration parameter, $C=\log(r_{\rm lim}/r_{\rm c})$ \citep[e.g.,][]{Tasdemir2026, Bilir2026, Canbay2026, Yontan2026}, was found to be $0.86 \pm 0.04$, consistent with a moderately concentrated OC. The derived structural parameters of NGC\,7142 are listed in Table~\ref{tab:NGC7142_combined}.

\begin{figure*}[htbp]
    \centering
    
    \includegraphics[width=\textwidth,keepaspectratio]{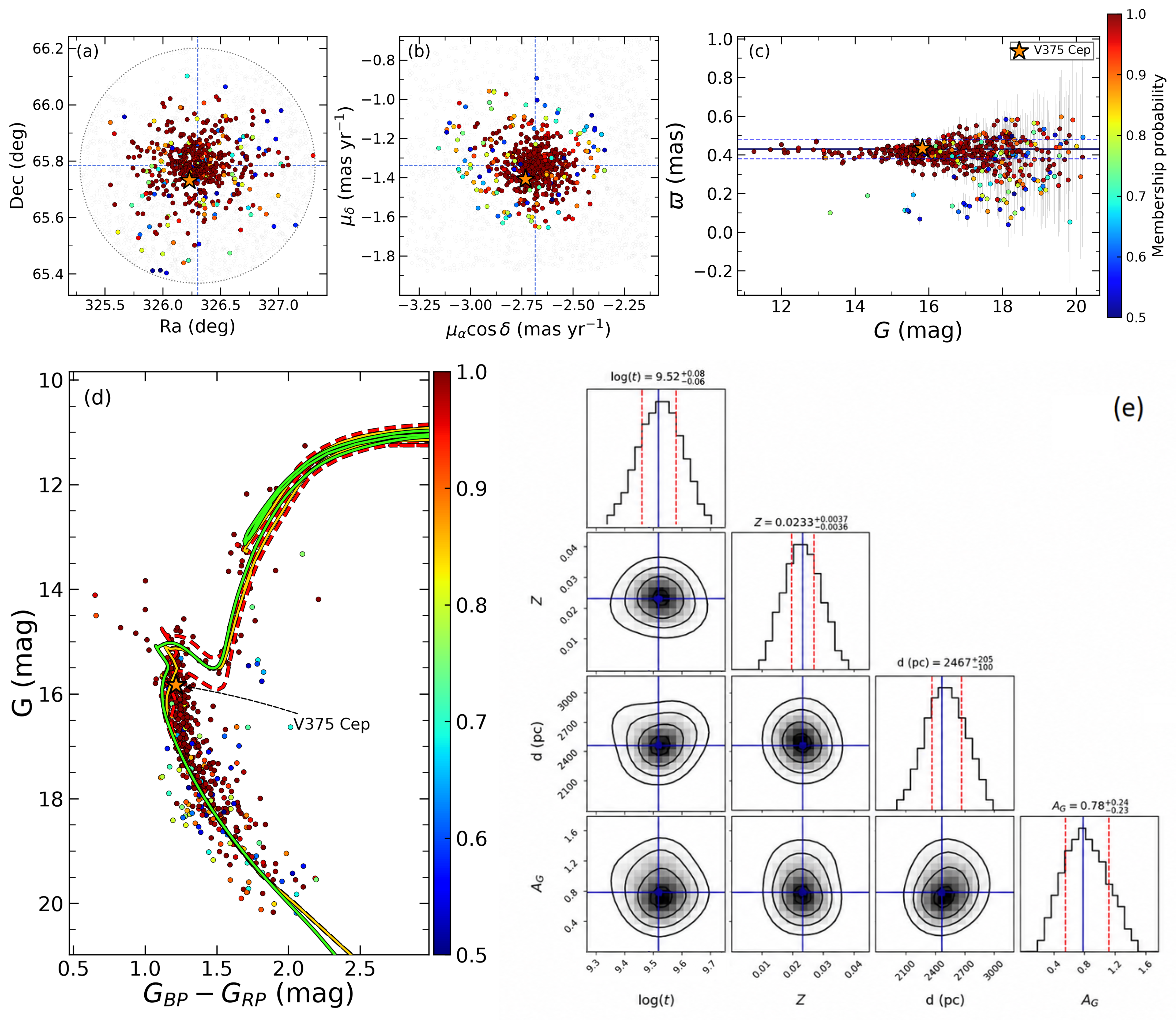}
    \caption{Astrometric (upper panels) and astrophysical (lower panels) properties of NGC\,7142. (a) Distribution of the 568 probable cluster members ($P \geq 0.50$) in equatorial coordinates, where the blue dashed lines indicate the median cluster center. (b) Proper-motion distribution of the same stars in the $(\mu_{\alpha}\cos\delta,\mu_{\delta})$ plane. The blue dashed lines mark the median proper-motion components of the cluster. (c) Distribution of the member stars in the $G$ versus zero-point-corrected parallax plane. The solid black line denotes the median corrected parallax (0.430 mas), while the adjacent blue dashed lines indicate the robust dispersion limits defined by $\pm1.4826\times$MAD ($\pm$0.050 mas). The light-gray error bars represent the individual parallax uncertainties. (d) Gaia CMD of NGC\,7142 for stars with membership probabilities $P \geq 0.50$. The solid curve represents the best-fitting PARSEC isochrone, while the red dashed curves represent the PARSEC isochrones corresponding to the lower and upper age limits. The solid green curve represents the MIST isochrone included for comparison. (e) Marginalized posterior distributions and two-dimensional parameter correlations obtained from the MCMC analysis for $\log t$, metallicity $Z$, distance $d$, and Gaia-band extinction $A_{\rm G}$. The blue solid lines indicate the median parameter values, while the red dashed lines show the corresponding lower and upper credible limits. The color scales on the right side of the panels indicate the cluster membership probabilities of the stars. In the first four panels, the V375\,Cep system is marked with an orange star symbol.}
    \label{fig:ngc7142_cmd_mcmc}
\end{figure*}

\subsubsection{Membership Determination and Mean Astrometric Parameters}

We estimated membership probabilities for stars in the NGC\,7142 field using the \texttt{UPMASK} algorithm \citep{Krone-Martins2014}. The analysis used the Gaia DR3 \citep{Gaia2023} catalog and a five-dimensional parameter space of positional and astrometric information. The input data included the equatorial coordinates ($\alpha$, $\delta$), trigonometric parallaxes ($\varpi$), proper-motion components ($\mu_{\alpha}\cos\delta$, $\mu_\delta$), together with their corresponding uncertainties for each source. The \texttt{UPMASK} procedure was performed using $k$-means values between 5 and 30 with 25 iterations. The optimal number of $k$-means groups was identified as the configuration that most effectively recovered the cluster structure from the resulting membership probabilities. Accordingly, the adopted $k$-means value for NGC\,7142 was 12.

The \texttt{UPMASK} algorithm assigned a membership probability ($P$) to each star in the NGC\,7142 field. The final cluster-member sample was defined by applying three selection criteria: stars were required to lie within the adopted limiting radius ($r_{\rm lim}=25^\prime$), to be brighter than the photometric completeness limit ($G \leq 20.5$ mag), and to satisfy $P \geq 0.50$. These thresholds were adopted to maximize the reliability of the member sample while minimizing contamination from field stars and biases introduced by photometric incompleteness. Applying these criteria resulted in a final sample of 568 probable cluster members, which was used in all subsequent analyses.

To assess the consistency of our membership selection with previous studies, we cross-matched our sample of 568 probable cluster members with those of \citet{CantatGaudin2018,CantatGaudin2020} and \citet{Hunt2023}. \citet{CantatGaudin2018,CantatGaudin2020} employed the \texttt{UPMASK} algorithm on Gaia DR2 astrometric data, whereas \citet{Hunt2023} applied the \texttt{HDBSCAN} clustering algorithm to Gaia DR3 astrometric data. These studies therefore provide a useful basis for assessing the consistency of our membership selection across different Gaia data releases and clustering methods. Adopting a common membership probability threshold of $P\geq0.50$, we recovered 380 of 417 (91.1\%), 357 of 375 (95.2\%), and 377 of 386 (97.7\%) members reported in these studies, respectively. Restricting our sample to $G\leq18$ mag, consistent with the magnitude limit adopted by \citet{CantatGaudin2018,CantatGaudin2020}, yields 439 stars, of which 86.6\% and 81.3\% are common to their respective samples. Of our 568 probable members, 434 (76.4\%) are also identified as members with $P\geq0.50$ in at least one of the three catalogs. The stars absent from all three published member lists are generally fainter and located farther from the cluster center.  Overall, the high recovery rates demonstrate substantial agreement between our membership selection and previous studies, despite differences in the Gaia data releases, clustering algorithms, and selection criteria.

The astrometric properties of NGC\,7142 were determined from the final sample of 568 probable cluster members selected according to the criteria described above. Figure~\ref{fig:ngc7142_cmd_mcmc} shows the spatial distribution of these stars in equatorial coordinates ($\alpha$, $\delta$), where the median position of the member sample was adopted as the cluster center. The resulting cluster center was determined to be at $(\alpha,\delta)=(21^{\rm h}45^{\rm m}12^{\rm s}.20,+65^{\circ}47\arcmin01\arcsec.32)$ in J2000. In addition, the position of the V375\,Cep system, which is examined in detail in this study, is indicated by an orange star symbol in the first four panels of Figure~\ref{fig:ngc7142_cmd_mcmc}. The most probable stars were then projected onto the proper-motion plane ($\mu_{\alpha}\cos\delta$, $\mu_{\delta}$), from which the median proper-motion components of the cluster were derived. Prior to determining the cluster parallax, individual Gaia DR3 trigonometric parallaxes were corrected for the zero-point bias following \citet{Lindegren2021}, taking into account the $G$-band magnitude, effective wavenumber, and ecliptic latitude of each star. The median parallax zero-point bias was -0.0254 mas. The individual zero-point biases range from -0.0477 to -0.0038 mas. Applying these corrections to the 568 member stars increases the median trigonometric parallax from 0.4048 to 0.4300 mas, reducing the corresponding astrometric distance from 2470 to 2326 pc. The member stars were then displayed in the $G\times\varpi_{\rm corr}$ plane. To characterize the observed dispersion of the astrometric parameters in a statistically consistent and robust manner, we adopted the median absolute deviation (MAD), defined as $\mathrm{MAD}=\mathrm{median}(|x_i-\widetilde{x}|)$, where $\widetilde{x}$ is the median of the corresponding astrometric parameter. The MAD was scaled by a factor of 1.4826 to obtain a robust dispersion estimator comparable to the standard deviation of a Gaussian distribution. The resulting median proper-motion components and zero-point-corrected trigonometric parallax are $\mu_{\alpha}\cos\delta=-2.685$ mas yr$^{-1}$, $\mu_{\delta}=-1.340$ mas yr$^{-1}$, and $\varpi_{\rm corr}=0.430$ mas, with corresponding robust dispersions of 0.102 mas yr$^{-1}$, 0.090 mas yr$^{-1}$, and 0.050 mas, respectively. The solid black line in Figure~\ref{fig:ngc7142_cmd_mcmc}c indicates the median corrected parallax of 0.430 mas, while the adjacent dashed lines represent the robust dispersion limits of $\pm0.050$ mas, defined by $\pm1.4826\times\mathrm{MAD}$. This dispersion characterizes the spread of the individual stellar parallaxes rather than the uncertainty in the cluster median parallax. To estimate the statistical uncertainties of the median astrometric parameters, we performed a bootstrap analysis with 20 000 resamples, yielding uncertainties of 0.0044 mas yr$^{-1}$, 0.0043 mas yr$^{-1}$, and 0.0020 mas, respectively. Using the zero-point-corrected median trigonometric parallax, we obtained a trigonometric distance of 2326 pc. The bootstrap uncertainties represent only the statistical contribution and do not include spatially correlated systematic uncertainties in the Gaia DR3 astrometry. To account for spatially correlated systematic uncertainties in Gaia DR3 trigonometric parallaxes, we adopted a systematic uncertainty floor of 0.0103 mas following \citet{MaizApellaniz2021}. Combining the statistical and systematic contributions in quadrature, $\sigma_{\varpi,\rm tot}=(\sigma_{\varpi,\rm stat}^{2}+\sigma_{\varpi,\rm sys}^{2})^{1/2}$, yields a total parallax uncertainty of 0.0105 mas. Propagating this uncertainty through the inverse-parallax relation, we obtain an astrometric distance of $2326\pm 57$ pc. The derived astrometric parameters are listed in Table~\ref{tab:NGC7142_combined}.

\begin{table*}[ht]
\centering
\caption{Structural, astrometric, and astrophysical parameters derived for NGC\,7142. The astrophysical parameters are based on the MCMC analysis. The proper-motion components and trigonometric parallax are given as median values. The observed dispersions of the proper-motion components are quantified by the normalized median absolute deviation ($\sigma_{\rm MAD}$). The trigonometric parallax and the corresponding astrometric distance are corrected for the Gaia DR3 trigonometric parallax zero-point bias. The quoted parallax uncertainty combines the statistical and systematic contributions in quadrature.}
\label{tab:NGC7142_combined}
\footnotesize
\setlength{\tabcolsep}{2 pt}
\renewcommand{\arraystretch}{1.15}
\begin{tabular}{ccccccccc}
\toprule
\multicolumn{9}{c}{\textbf{Structural Parameters}} \\
\cmidrule(lr){1-9}

$\alpha_{\rm J2000}$ & $\delta_{\rm J2000}$ & $l$ & $b$ & $r_{\rm lim}$ & $r_{\rm c}$ & $f_{0}$ & $f_{\rm bg}$ & $C$ \\
(hh:mm:ss.ss) & (dd:mm:ss.ss) & ($^\circ$) & ($^\circ$) & (arcmin) & (arcmin) & (stars arcmin$^{-2}$) & (stars arcmin$^{-2}$) &\\
\hline
21:45:12.20 & +65:47:01.32 & 105.351 & +9.488 & $24.51\pm1.39$ & $3.27\pm0.21$ & $12.87\pm0.39$ & $9.50\pm0.19$ & $0.86\pm0.04$ \\
\addlinespace[3pt]
\midrule
\addlinespace[2pt]
\multicolumn{9}{c}{\textbf{Astrometric Parameters}} \\
\cmidrule(lr){1-9}
$N$ & $\langle {\mu}_{\alpha}\cos \delta \rangle$ & $\sigma_{{\mu}_{\alpha}\cos \delta}$ & $\langle{\mu}_{\delta}\rangle$ & $\sigma_{\mu_{\delta}}$ & $\langle\varpi_{\rm corr}\rangle $ & $\sigma_{\varpi,{\rm tot}}$ & $\sigma_{\varpi,{\rm tot}}/\varpi$
& $d_{\varpi}$ \\
    & (mas yr$^{-1}$) & (mas yr$^{-1}$) & (mas yr$^{-1}$) & (mas yr$^{-1}$) & (mas) & (mas) & & (pc) \\
    \hline
568 & -2.685 & 0.102 & -1.340 & 0.090 & 0.430 & 0.0105 & 0.0244 & $2326\pm 57$\\
\addlinespace[3pt]
\midrule
\addlinespace[2pt]
\multicolumn{9}{c}{\textbf{Astrophysical Parameters}} \\
\cmidrule(lr){1-9}

$t$ & $Z$ & $\mathrm{[Fe/H]}$ & $d_{\rm MCMC}$ & $A_{\rm G}$ & $E(G_{\rm BP}-G_{\rm RP})$ & $A_{\rm V}$ & $E(B-V)$ \\
(Gyr) & & (dex) & (pc) & (mag) & (mag) & (mag) & (mag) \\ 
\hline
$3.3^{+0.7}_{-0.4}$ & $0.0233^{+0.0037}_{-0.0036}$ & $+0.19^{+0.06}_{-0.07}$ & $2467^{+205}_{-100}$ & $0.78^{+0.24}_{-0.23}$ & $0.42^{+0.13}_{-0.12}$ & $0.92^{+0.28}_{-0.27}$ & {$0.30^{+0.09}_{-0.09}$} \\
\bottomrule
\end{tabular}%
\end{table*}
\subsubsection{Fundamental Astrophysical Parameters}
The color-magnitude diagram (CMD) remains one of the most powerful tools for deriving the fundamental properties of OCs. By matching the observed stellar sequence with theoretical isochrones, the age, distance, metallicity, and interstellar extinction can be determined simultaneously despite their intrinsic degeneracies \citep[e.g.][]{Yontan2015, Ak2016,  Bostanci2015, Bostanci2018}. A detailed description of the adopted methodology is presented in our previous studies \citep[e.g.,][]{Bilir2006b, Bilir2016, Karaali2011, Yontan2019, Banks2020, Yontan2021, Yontan2022}.

The fundamental astrophysical parameters of NGC\,7142 were determined using a Bayesian MCMC approach together with the PARSEC stellar evolution models \citep{Bressan2012}. The posterior probability distributions were sampled with the \texttt{emcee} algorithm \citep{Foreman-Mackey2013}, considering only stars with high membership probabilities in order to minimize contamination from field stars. The likelihood function adopted in the analysis is given by \citet{Tanik2025} and \citet{Karagoz2025}

\begin{equation}
\ln \mathcal{L}(\boldsymbol{\theta}) = - \frac{1}{2} \sum_{i=1}^{N_{\mathrm{stars}}} \sum_{X} \left[ \frac{(m_{X,i} - m^{\mathrm{mod}}_{X,i})^2}{\sigma_{X,i}^2} + \ln(2\pi \sigma_{X,i}^2) \right]
\end{equation}
where $m_{X,i}$ and $\sigma_{X,i}$ are the observed magnitude and its uncertainty in passband $X$, while $m^{\mathrm{mod}}_{X,i}$ is the corresponding model magnitude interpolated from the theoretical isochrones. The parameter vector $\boldsymbol{\theta}$ consists of $\log(t/\mathrm{yr})$, metallicity ($Z$), heliocentric distance ($d$), and $G$-band extinction ($A_{\rm G}$). The distance was treated as a free parameter to obtain a photometric distance estimate independent of the trigonometric parallaxes and to account for its correlations with age, metallicity, and extinction. This approach enables a direct comparison between the independently derived astrometric and photometric distances.

The resulting posterior distributions together with the best-fitting PARSEC isochrone are shown in Figure~\ref{fig:ngc7142_cmd_mcmc}. The relatively compact posterior distributions indicate that the age, metallicity, distance, and extinction of NGC\,7142 are well constrained despite the intrinsic correlations among these parameters. The MCMC analysis yields a $G$-band extinction of $A_{\rm G}=0.78^{+0.24}_{-0.23}$ mag, which corresponds to a visual extinction of $A_{\rm V}=0.92^{+0.28}_{-0.27}$ mag and a color excess of $E(B-V)=0.30^{+0.09}_{-0.09}$ mag, using the transformation relations presented in this study, which are consistent with a standard total-to-selective extinction ratio of $R_{\rm V}\simeq3.1$ \citep[see also,][]{Canbay2023}. The MCMC analysis also yields a distance of $2467^{+205}_{-100}$ pc, a heavy-element mass fraction of $Z=0.0233^{+0.0037}_{-0.0036}$, and an age of $\log t=9.52^{+0.08}_{-0.06}$. This logarithmic value corresponds to a cluster age of $t=3.3^{+0.7}_{-0.4}$ Gyr. The fitted heavy-element mass fraction was converted into iron abundance using the following relations:
\begin{equation}
Z_{\rm x}=\frac{Z}{0.7515-2.78\times Z},
\label{eqn:Z1}
\end{equation}
and
\begin{equation}
\mathrm{[Fe/H]}=\log(Z_{\rm x})-
\log\left(\frac{Z_\odot}{1-0.248-2.78\times Z_\odot}\right),
\label{eqn:Z2}
\end{equation}
where the solar metallicity was adopted as $Z_\odot=0.0152$ \citep[see also][]{Gokmen2023, Cakmak2024}. The corresponding metallicity, derived from $Z$ using Equations~(\ref{eqn:Z1}) and (\ref{eqn:Z2}), is $[{\rm Fe/H}]=0.19^{+0.06}_{-0.07}$ dex. Table~\ref{tab:NGC7142_combined} also lists the derived astrophysical parameters.

To assess the consistency between the stellar evolution models used in the cluster and binary analyses, we also compared the Gaia CMD of NGC\,7142 with non-rotating MESA Isochrones and Stellar Tracks (MIST; \citealt{Choi2016, Dotter2016}). For this comparison, we adopted $\log(t/{\rm yr})=9.52$ ($t\simeq3.3$ Gyr), $[{\rm Fe/H}]=+0.18$ dex, $E(B-V)=0.31$ mag, and a heliocentric distance of $d=2200$ pc. The corresponding MIST isochrone is shown as a solid green curve in Figure~\ref{fig:ngc7142_cmd_mcmc}d. Both sets of isochrones reproduce the main evolutionary features of the observed CMD reasonably well. The age, metallicity, and reddening adopted for the MIST comparison are in very good agreement with the PARSEC-based results, although the adopted MIST distance is approximately 11\% smaller. This comparison supports the overall consistency of the stellar evolution models employed in the cluster and binary analyses.

\begin{figure}[ht!]
    \centering
    \includegraphics[width=\columnwidth]{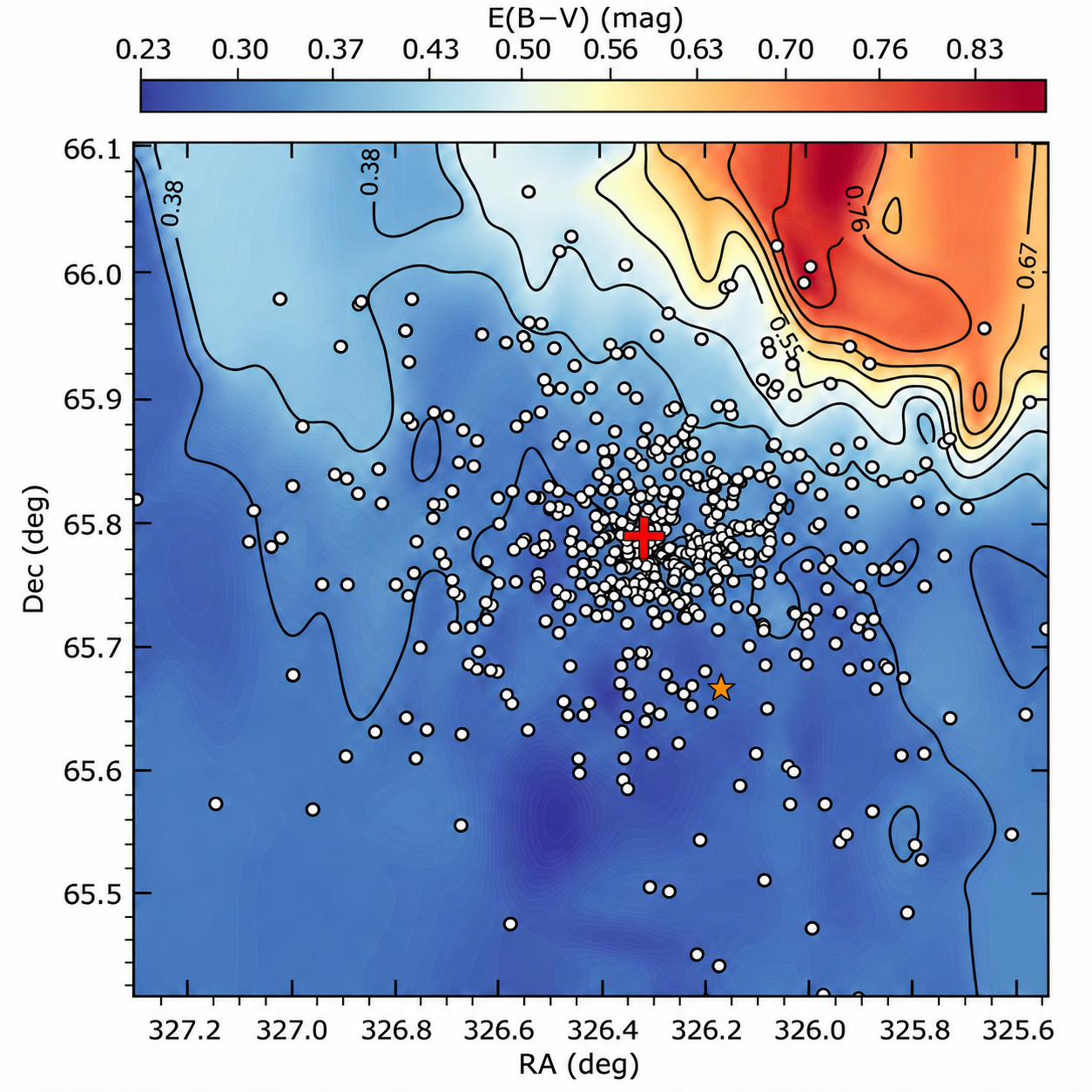}
    \caption{Spatial distribution of the $E(B-V)$ color excesses toward the 568 member stars of NGC\,7142 in equatorial coordinates. White circles indicate the positions of the cluster members, while the red plus sign marks the cluster center and the orange star symbol denotes V375\,Cep. The color-coded surface was constructed by interpolating the color excesses at the stellar positions, while the black contours trace regions of equal reddening. The horizontal color bar at the top indicates $E(B-V)$ in magnitudes.}
    \label{fig:reddening}
\end{figure}

To investigate the possible effects of differential reddening on the width of the main sequence in the CMD and on the determination of the photometric binary fraction, we examined the reddening toward the 568 member stars of NGC\,7142. The total line-of-sight color excesses were retrieved from the reddening maps of \citet{Schlafly2011} through the NASA/IPAC Infrared Science Archive (IRSA)\footnote{https://irsa.ipac.caltech.edu/applications/DUST/} using the equatorial coordinates of the member stars. These values were reduced to the cluster distance following the method of \citet{Bahcall1980}, as adopted in our previous studies \citep[see also,][]{karatas2005, Bilir2008a, Bilir2008b, Bilir2008c}. The corresponding extinction and color excess values in the Gaia photometric system were calculated using the relations given by \citet{Canbay2023}. The median values of the normalized reddening and extinction distributions are 0.309, 0.958, 0.783, and 0.422 mag for $E(B-V)$, $A_{\rm V}$, $A_{\rm G}$, and $E(G_{\rm BP}-G_{\rm RP})$, respectively. These values are in good agreement with the reddening and extinction parameters derived from the PARSEC isochrone fitting using the MCMC method and listed in Table~\ref{tab:NGC7142_combined}. The spatial distribution of $E(B-V)$ in equatorial coordinates is presented in Figure~\ref{fig:reddening}. The reddening across the cluster field is nonuniform, with higher color excesses concentrated in the northern regions, particularly in the northwestern part of the field. This spatial variation provides evidence for differential reddening toward NGC~7142, which may contribute to the observed broadening of the main sequence in the CMD.

\subsubsection{Variable Stars and Binary Fraction}
We investigated the variable-star content of NGC\,7142 by cross-matching our cluster-member sample ($P\geq0.5$) with the Gaia DR3 variability catalog \citep[VizieR I/358/vclassre;][]{Gaia_Variability}, complementing the earlier study of \citet{Sandquist2011}, who identified several eclipsing binaries and other variables in the cluster, particularly near the main-sequence turnoff. This comparison identified 24 variable stars associated with the cluster. Twelve of these occupy the blue/yellow straggler (BSS/YSS), or probable BSS (pBS) regions of the CMD, and \citet{Distefano2023} lists them as variable sources. The remaining sample consists of two RS~CVn-type variables (RS CVn), generally associated with chromospherically active binary systems, and 10 eclipsing binaries (ECL). One of the eclipsing systems is the well-known V375\,Cep (ID~16 in Table~\ref{Table:Variables}). In addition, the source labeled ID~15 was classified as an EW-type contact binary by \citet{Chan2022}. In addition, \citet{Sandquist2011} proposed five stars (IDs 20-24) in the direction of NGC\,7142 as EW-type variables. The variables have membership probabilities of $P=0.915$–$0.999$, supporting their physical association with NGC\,7142. Their \texttt{RUWE} values are also below 1.4, indicating that the Gaia astrometric solutions used in the membership analysis are generally reliable. Detailed information on the identified variables, as well as the BSS, pBS, and YSS populations, is provided in Table~\ref{Table:Variables} of Appendix~\ref{AppC}.

Eight stars were identified as BSS candidates in the CMD shown in Figure~\ref{fig:ngc7142_cmd_mcmc}. All lie at $G_{\rm BP}-G_{\rm RP}<1.1$ mag and within the magnitude range $13.8<G~({\rm mag})<15.2$. We compared these sources with the seven BSSs and four pBSs previously reported for NGC\,7142 and listed in Table~\ref{tab:straggler_variable}. Five of the known BSSs (IDs~1, 3, 4, 5, and 6) and three of the pBSs (IDs~9, 10, and 11) coincide with our BSS selection. Seven of these eight sources are located within $r<2'.9$ of the cluster center. Their concentration toward the central region is consistent with the expected mass segregation of relatively massive stellar systems \citep{Cinar2026c}.

Unresolved binary systems can produce a sequence displaced from the single-star main sequence in the CMD and therefore provide a photometric way to estimate the binary content of OCs \citep[e.g.,][]{Milone2012, Donada2023, Cinar2026a, Cinar2026b, Cinar2026d, Bisht2026}. We applied this approach to NGC\,7142 using extinction-corrected Gaia photometry. To account for the effects of differential reddening, rather than adopting a single mean reddening and extinction for all cluster members, we corrected the Gaia photometry of each star using its individually derived $E(G_{\rm BP}-G_{\rm RP})$ color excess and $A_{\rm G}$ extinction (see Figure~\ref{fig:reddening}). The photometric binary analysis was subsequently performed using the individually corrected absolute magnitudes and intrinsic colors. We considered main-sequence stars between the cluster turnoff, $G_{\rm MSTO}\approx 15$ mag, and four magnitudes below it. We fitted a fourth-order polynomial to 32 points representing the 75th percentile (P75) of the absolute magnitude distribution in successive color bins in the CMD and adopted it as the reference sequence for single stars. The 75th percentile was preferred over the median (P50) to reduce the influence of unresolved binaries, which preferentially populate the brighter side of the main sequence. We calculated the expected photometric displacement for an unresolved binary as $\Delta m=-2.5\log_{10}(1+q^{\alpha})$, where $q=M_2/M_1$ and $\alpha=3.5$ represents the main-sequence mass--luminosity relation \citep{Eker2015, Eker2018, Eker2024}. The values $q=0.5$ and $q=1$ correspond to $\Delta m\simeq-0.092$ and $-0.75$ mag, respectively. Stars with magnitude offsets in the interval $-0.75\leq\Delta G~({\rm mag})\leq-0.092$ were therefore classified as photometric binary candidates.

\begin{figure*}[htbp]
    \centering
    \includegraphics[width=\textwidth,keepaspectratio]{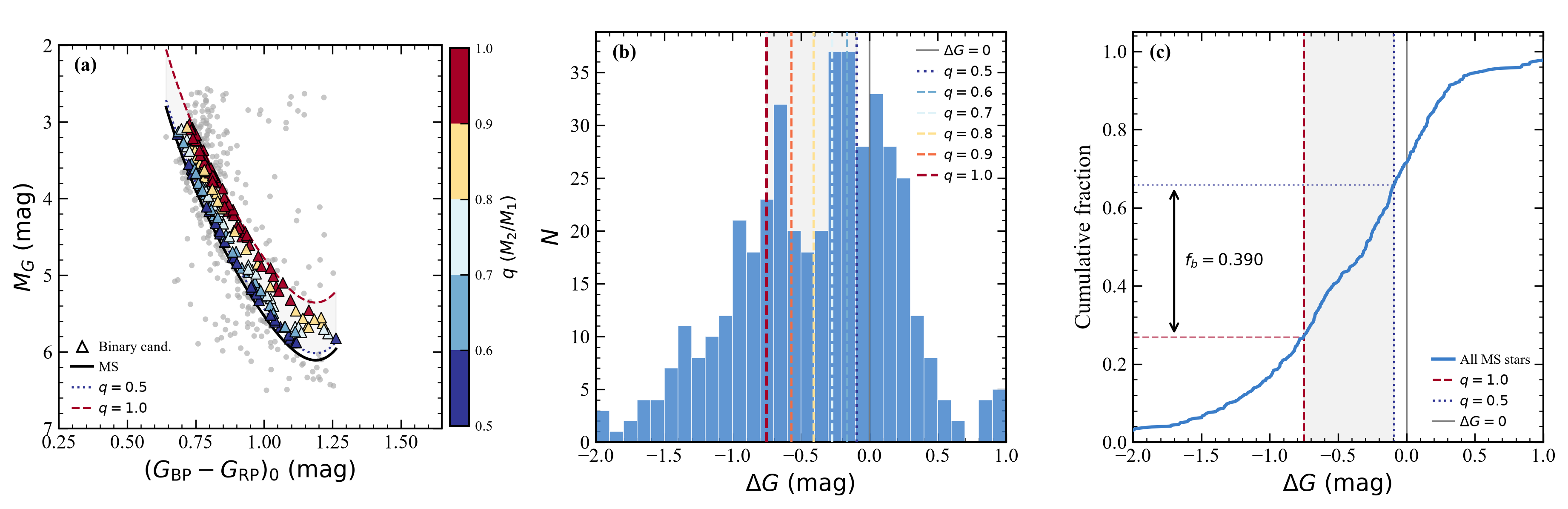}
    \caption{Photometric binary analysis for NGC\,7142. Panel (a) presents the CMD of the selected main-sequence members, with the solid curve representing the fitted single-star ridge line. The dashed and dotted curves correspond to $q=1$ and $q=0.5$, respectively, while the triangles mark the photometric binary candidates, color-coded according to their mass ratios. Panel (b) shows the distribution of the $\Delta G$ offsets from the single-star ridge line. The vertical lines indicate the photometric offsets corresponding to different mass ratios, while the shaded region defines the adopted binary-selection interval ($0.5\leq q\leq1$). Panel (c) displays the cumulative $\Delta G$ distribution, where the vertical arrow between the adopted selection boundaries illustrates the fraction of stars classified as photometric binaries.}  
    \label{fig:cluster_binary}
\end{figure*}

After accounting for differential reddening, 462 main-sequence members ($N_{\rm MS}$) were retained, of which 180 ($N_{\rm bin}$) satisfy the adopted binary-selection criterion. The resulting photometric binary fraction for systems with $q\geq0.5$ is $f_{\rm b}=0.390\pm0.023$, with a 68.27\% Wilson confidence interval of $[0.367,\,0.413]$. For the supplementary correlation analysis, we independently selected a common sample of 452 member stars whose intrinsic colors under both reddening correction schemes remained within the adopted color range of the fixed main-sequence reference locus, thereby avoiding polynomial extrapolation. The application of individual reddening and extinction corrections reduced the normalized MAD of the $\Delta G$ distribution from 0.611 to 0.570 mag. The absolute values of the Pearson and Spearman correlation coefficients between $\Delta G$ and $A_{\rm G}$ also decreased from 0.211 to 0.120 and from 0.196 to 0.118, respectively. These results suggest that differential reddening contributes to the observed main-sequence broadening but has a relatively modest effect on the estimated photometric binary fraction, which decreased from 0.438 to 0.390 after applying individual corrections.

Figure~\ref{fig:cluster_binary} shows the CMD selection together with the corresponding distribution of $\Delta G$. The binary candidates preferentially populate the region above the single-star ridge line, forming the expected approximately parallel sequence. The $N\times\Delta G$ distribution shows a prominent concentration of binary candidates toward smaller magnitude offsets within the adopted binary-selection interval. In addition, a population of sources is found above the $q=1$ equal-mass binary sequence. These 126 sources account for 27.3\% of the selected main-sequence sample and may represent higher-order multiple systems, such as triples, whose combined luminosities place them above the equal-mass binary locus in the CMD. However, residual differential reddening and other photometric effects may also contribute to their displacement. Because photometry alone cannot unambiguously establish their multiplicity, we regard these objects as candidate multiple systems. The observed distribution of photometric binary candidates may reflect both the intrinsic properties of the cluster binary population and the effects of its dynamical evolution, although observational uncertainties and selection effects should also be considered. Finally, binaries with $q<0.5$ cannot be reliably distinguished from single stars using photometry alone; therefore, the derived $f_{\rm b}$ is expected to underestimate the total binary fraction, provided that contamination from misclassified sources is small.

\subsection{V375\,Cep}

\subsubsection{Analysis of RV and LC}\label{analysis}

Before analysing the LC and RV data, the updated ephemeris of the system has been determined from the TESS data.  A total of 92 times of minimum (48 primary, 44 secondary) have been measured from four, 16, 17, 18, and 24 sectors. O--C analysis yielded the following updated ephemeris for the system:

\begin{equation*}
    {\rm Min I} (HJD) = 2458742.52177(29) + E\times1.909681119(43)
\end{equation*}

The RVs of the components of V375\,Cep have been well established by \citetalias{Sandquist2013a}. Therefore, we did not re-measure the RVs for this study. We have employed the Physics Of Eclipsing Binaries \citep[\texttt{PHOEBE},][]{phoebe2_2016, phoebe2_2018, phoebe2_2020, phoebe2_2020b} v2.4.23 code to analyze the RV and LC data and derive the parameters of the components of V375\,Cep. Although the fundamental parameters of the components of V375\,Cep were previously obtained by \citetalias{Sandquist2013a}, the spectral disentanglement procedure (see \S ~\ref{spec_disent}) requires the light contribution of each component as a function of orbital phase. Thus, a re-analysis of the available photometric data is necessary to obtain the light contributions consistently with the adopted RV solution.

As part of this re-analysis, we also investigated the available TESS photometric data. The TESS LCs show substantial variations in amplitude among different sectors, particularly in the measured eclipse depths. Because the eclipse depths are not expected to vary with sector or cadence, these discrepancies are likely associated with systematic effects arising from the data reduction and/or normalization procedures, or, more likely, with contamination from nearby sources within the TESS aperture (20\,arcsec) due to the crowded field \citep[a similar effect can be seen in ET\,Cru,][]{Yucel2026b}. Consequently, the TESS data were excluded from the quantitative modeling. Instead, combining the RV measurements with photometric data obtained in four bands ($B$, $V$, $R_{\rm C}$, and $I_{\rm C}$), we determined the fundamental parameters and light contributions of the individual components. For completeness, the TESS LCs obtained from different sectors and cadences are presented and discussed in the Appendix~\ref{AppA}. 

During the analysis, the ``detached'' configuration has been applied since the previous study of the system, \citetalias{Sandquist2013a}, and the morphology of the LCs indicates that components of the system are still well within their Roche lobes. During the analysis, the orbital period ($P$) and the temperature of the primary component have been fixed. For the temperature of the primary component, 6482 K was selected, as was obtained in \citetalias{Sandquist2013a}. But for the analysis, we have adjusted the ``temperature ratio'' parameter instead of the temperature of the secondary component. The other parameters that were adjusted during analysis were: mass ratio ($q$), eccentricity ($e$), the argument of periapsis ($w$), projected semi-major axis ($a\sin{i}$), systemic velocity ($v_\gamma$), orbital inclination ($i$), the radii of the primary and the secondary components ($R_{1,2}$), and monochromatic luminosity for the primary and possible tertiary component for each photometric band ($L_1$ and $L_3$). The limb darkening coefficients were calculated for the primary and the secondary component internally by \texttt{PHOEBE} using
\citet{Castelli2003} stellar atmosphere models with the assumption of the logarithmic law. Considering the mass and temperature values for the primary and the secondary components from the previous studies, the gravity-darkening coefficients and bolometric albedos were selected as 0.32 and 0.5 for the primary and the secondary components, respectively \citep{Lucy1967, Rucinski1969}. The initial analysis was performed using \citet{Nelder} optimization.

\begin{figure}
    \centering
    \includegraphics[width=1\linewidth]{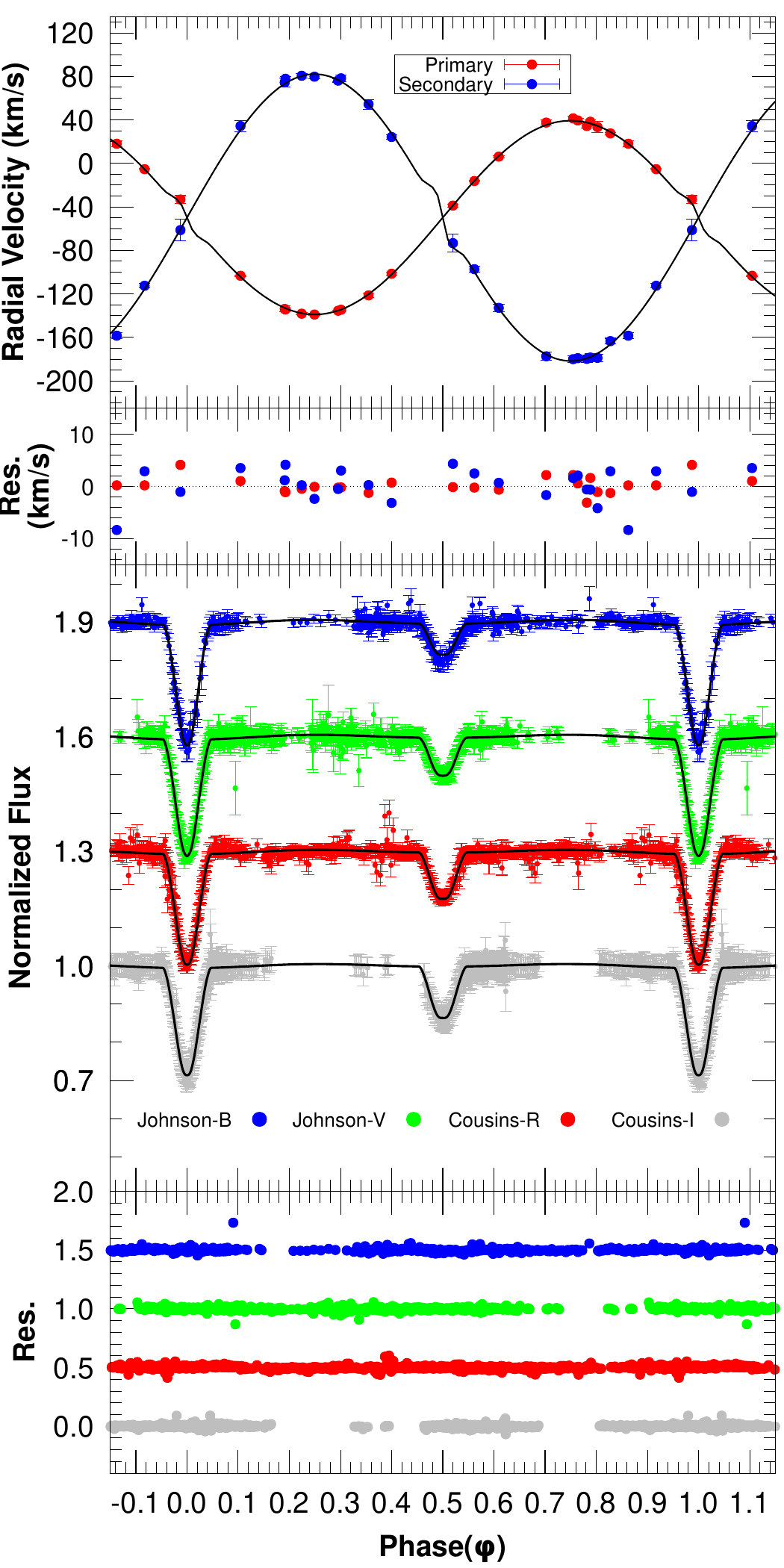}
    \caption{Observed RVs with best-ﬁtting RV curves and photometric data with LC modeling. Red and blue filled circles represent the RVs of the primary and secondary components of V375\,Cep, respectively. In the LC panel, blue, green, red, and gray dots represent the Johnson-$B$, Johnson-$V$, Cousins-$R$, Cousins-$I$ data, respectively, and the black curves are the best LC model for each photometric data set. Each LC was shifted on the y-axis to increase visibility.}
    \label{fig:rvlc}
\end{figure}

\begin{figure}
    \centering
    \includegraphics[width=1\linewidth]{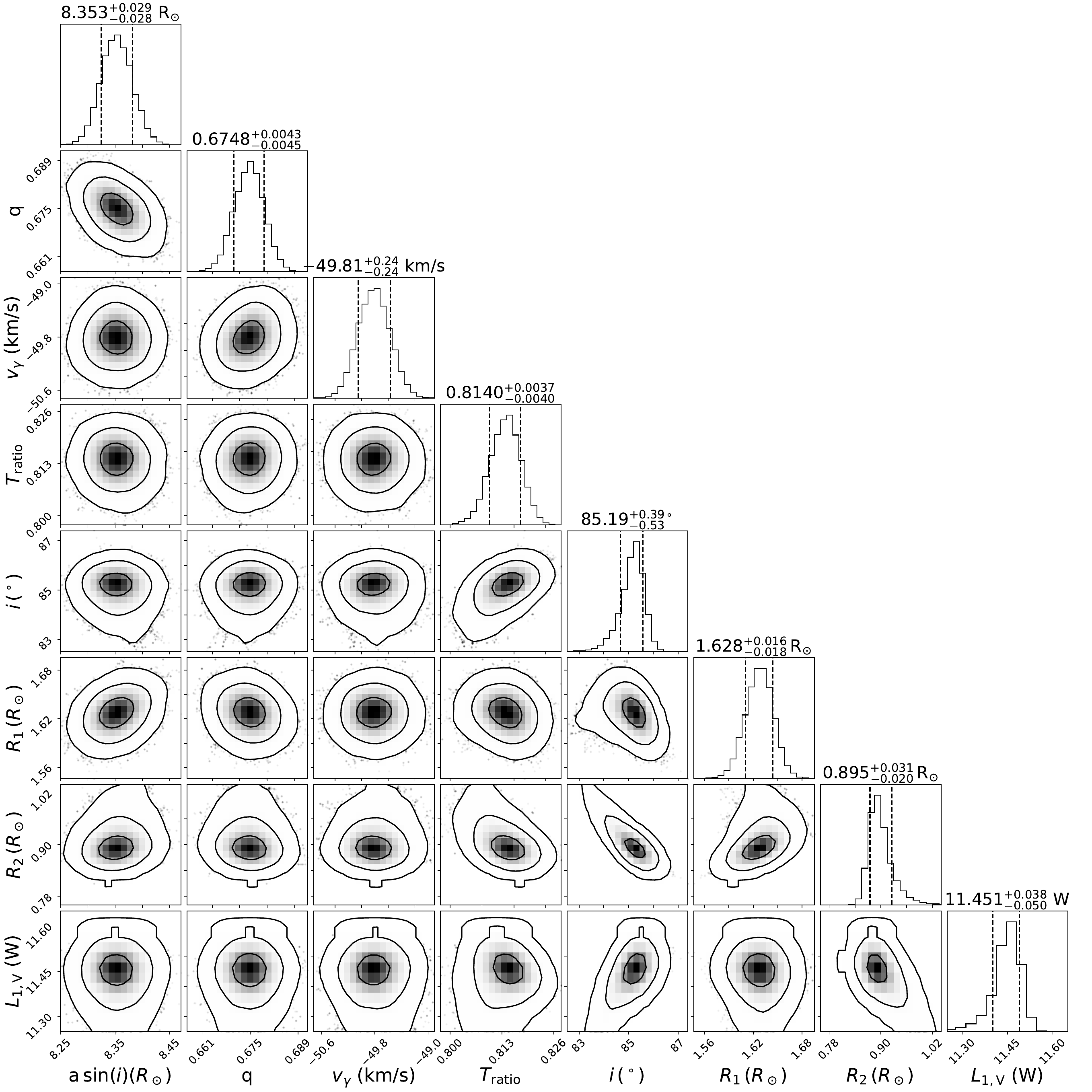}
    \caption{The corner plot of the posteriors for the fundamental parameters of V375\,Cep for the $V$ filter.}
    \label{fig:mcm_rvlc}
\end{figure}

The initial analysis yielded the eccentricity of the system, and the third light from any other external sources, such as a third body in the system or light from other sources, was negligible ($< 0.0001$). Thus, we have fixed the eccentricity and the third-light contribution to 0 for the final analysis. As a next step, to refine parameters and obtain heuristic errors, we performed a Markov Chain Monte Carlo \citep[MCMC,][]{Foreman-Mackey2013} optimization with 128 walkers and 1000 iterations. The LC and spectroscopic orbit models are presented in Figure~\ref{fig:rvlc}, and the fundamental parameters and heuristic errors for the close binary system of V375\,Cep are presented in Figure~\ref{fig:mcm_rvlc} and listed in Table~\ref{tab:rvlc}, respectively. It should be noted that \texttt{PHOEBE} allows only one photometric dataset for MCMC analysis. Thus, we have chosen Johnson-$V$ photometric data, considering the fact that spectral disentangling will be done in the wavelength range of the visual band.

\begin{table}
	\setlength{\tabcolsep}{1.8pt}
	\centering
\caption{Parameters determined for V375\,Cep from the analysis of RV and LC data.} 
\label{tab:absolutepar}
\begin{tabular}{lccc}\hline
Parameter                       & Symbol                                & Primary                         & Secondary  \\
\hline
Separation ($R_\odot$)          & $a\sin i$                             & \multicolumn{2}{c}{$8.353^{+0.029}_{-0.028}$} \\
Mass ratio                      & \emph{q}                              & \multicolumn{2}{c}{$0.6748^{+0.0043}_{-0.0045}$} \\
Systemic Velocity              & \emph{$v_\gamma$}                              & \multicolumn{2}{c}{$-49.81^{+0.024}_{-0.024}$} \\
Eccentricity                    & \emph{e}                              & \multicolumn{2}{c}{$0$ (fixed)} \\
Temperature ratio               & $T_\mathrm{eff,sec}/T_\mathrm{eff,pri}$   & \multicolumn{2}{c}{$0.8140^{+0.0037}_{-0.0040}$} \\
Orbital inclination ($^\circ$)  & \emph{i}                              & \multicolumn{2}{c}{$85.19^{+0.39}_{-0.53}$} \\
Mass ($M_\odot$)                & \emph{M}                              & $1.294^{+0.020}_{-0.018}$         & $0.873^{+0.015}_{-0.013}$ \\
Radius ($R_\odot$)              & \emph{R}                              & $1.628^{+0.016}_{-0.018}$         & $0.895^{+0.031}_{-0.020}$ \\
Surface gravity (cgs)           & $\log g$                              & $4.127^{+0.016}_{-0.015}$         & $4.476^{+0.026}_{-0.027}$ \\
Light ratio (\textit{B})     & $l/l_\mathrm{total}$                  & $0.949$      & $0.051$ \\
Light ratio (\textit{V})     & $l/l_\mathrm{total}$                  & $0.911^{+0.003}_{-0.004}$      & $0.089^{+0.004}_{-0.003}$ \\
Light ratio ($R_{\rm C}$)     & $l/l_\mathrm{total}$                  & $0.890$      & $0.110$ \\
Light ratio ($I_{\rm C}$)     & $l/l_\mathrm{total}$                  & $0.876$      & $0.124$ \\
\hline
\label{tab:rvlc}
\end{tabular}
\end{table}


\subsubsection{Spectral Disentangling}\label{spec_disent}

Spectral analysis is one of the most powerful techniques in astronomy, providing accurate and reliable information about stellar properties. Analyzing the spectra of star systems with multiple components can be challenging because the observed spectrum contains contributions from each component. Several techniques have therefore been developed to address this issue and obtain reliable stellar parameters. One approach is to construct several synthetic spectra, combine them with different light contributions from the individual components, and compare the resulting composite spectra with the observed spectrum of the system \citep{Frasca2006, Tomasella2008, Yucel2022, Aschenbrenner2024}. This approach was used by \citetalias{Sandquist2013a} to determine the effective temperatures and metallicities of the components of V375\,Cep. Nevertheless, a more sophisticated approach is to separate the spectrum of each component from the composite spectrum, a technique known as spectral disentangling, and then analyze each resulting spectrum as that of a single component. Several methods have been developed for this purpose, including \citetext{\citealp[\texttt{KOREL},][]{Hadrava1995}; \citealp[\texttt{FDBINARY},][]{Ilijic2004}; \citealp[\texttt{Spectangular},][]{Sablowski2019}}, and these methods have been widely used \citep[e.g.][and the references therein]{Hensberge2000, Pavlovski2005, Kolbas2014, Dervisoglu2018, Kovalev2024, Bakis2025, Moharana2026} to determine the effective temperatures and chemical abundances of the individual components of multiple systems.

\begin{figure}
    \centering
    \includegraphics[width=1\linewidth]{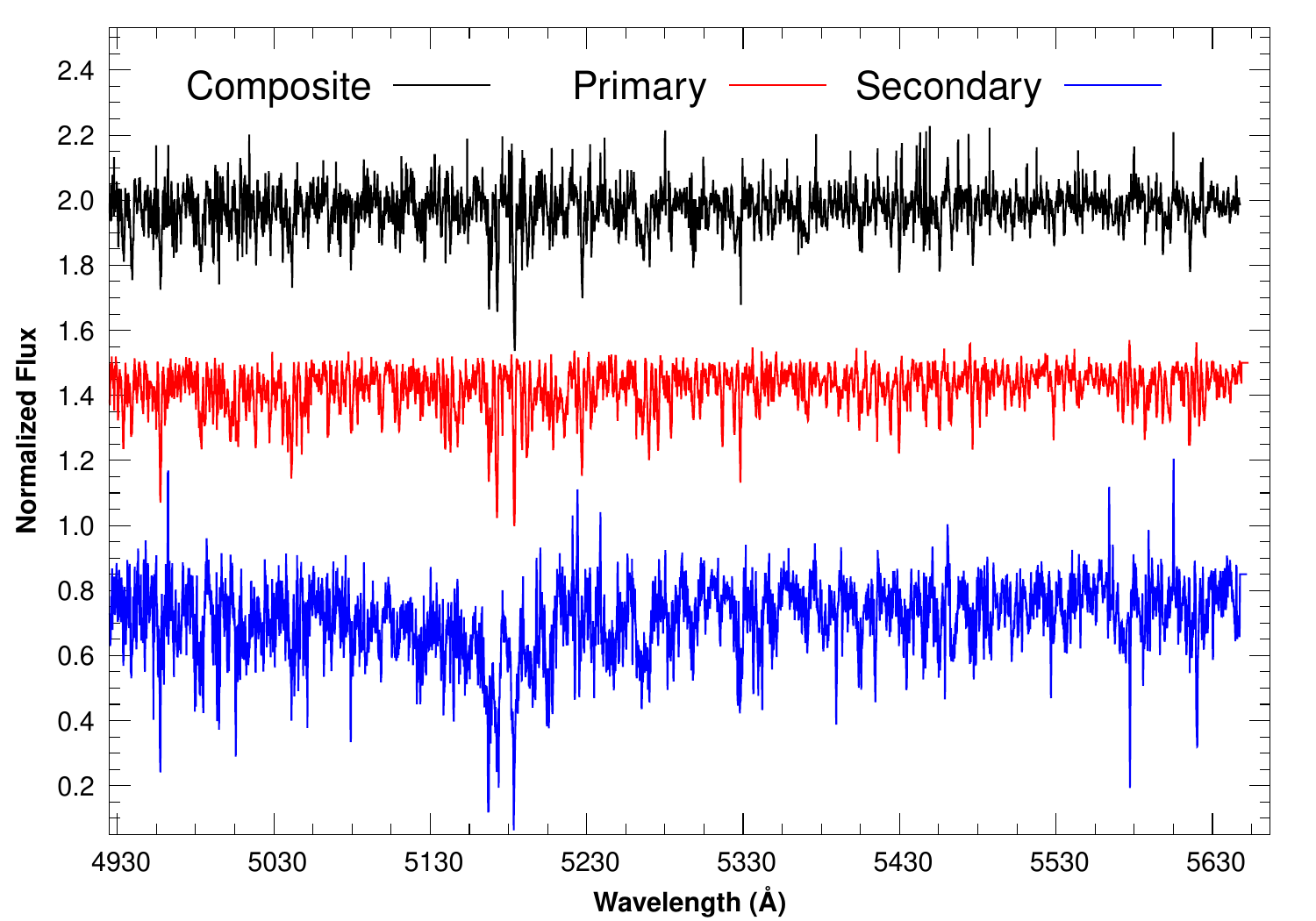}
    \caption{The spectra of the individual components were obtained through spectral disentangling and are shown alongside the observed composite spectrum. Black, red, and blue spectra represent the composite spectrum, the spectrum of the primary component, and the spectrum of the secondary component, respectively.}
    \label{fig:spec_dis}
\end{figure}

In this study, we have used \texttt{FDBINARY}\footnote{\url{http://sail.zpf.fer.hr/fdbinary/}} to perform spectral disentangling. We performed the analysis with 100 runs, each run performed with 1000 iterations. The result of the disentangling procedure is presented in Figure~\ref{fig:spec_dis}.

\subsubsection{Determination of Temperatures and Chemical Abundances from the Disentangled Spectrum}
\label{sec:determine_abundances}
 After successfully disentangling the spectra of the components, we have employed an automated code, \texttt{SP\_Ace} \citep{space1, space2}, to determine the effective temperature and chemical abundances of each component independently. \texttt{SP\_Ace} determines temperature and chemical abundances from spectra via spectral fitting using the General-Curve-of-the-Growth (GCOG) library, which is generated using \texttt{ATLAS} \citep{Castelli2003} stellar atmosphere models and the \texttt{SPECTRUM} \citep{Gray1994} synthetic library. Further details can be found in the original references.

\begin{figure}
    \centering
    \includegraphics[width=1\linewidth]{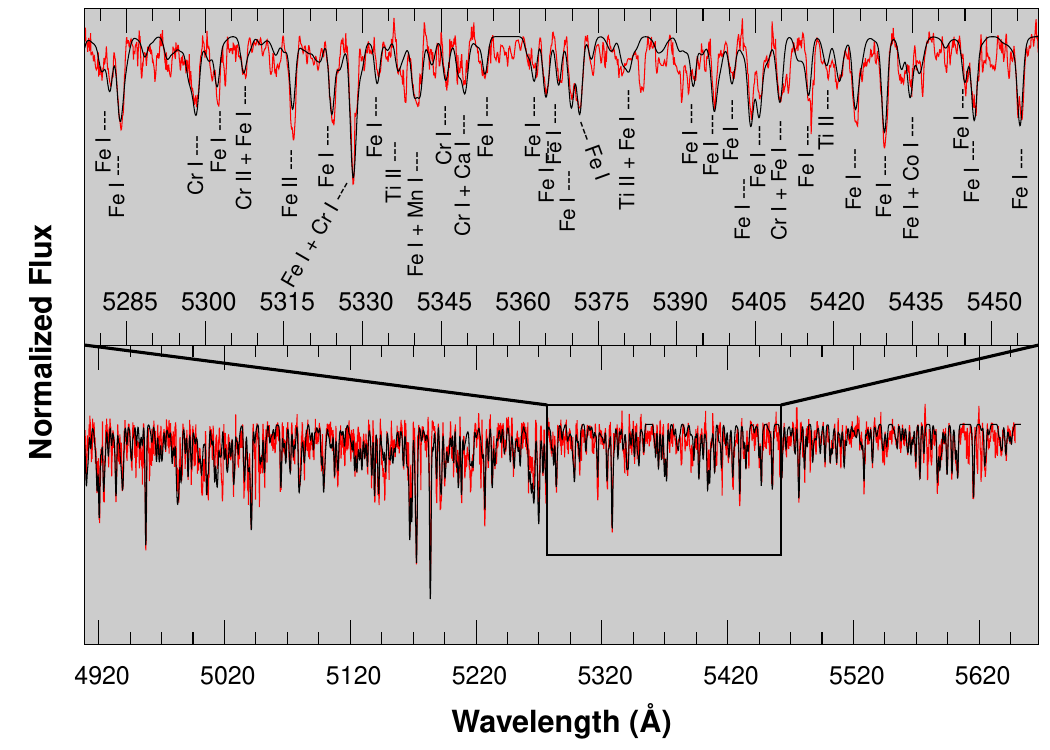}
    \caption{The upper panel presents a selected region from the primary component, highlighting the spectral lines used for chemical abundance analysis. The lower panel represents the disentangled spectrum of the primary component with the SP\_Ace model.}
    \label{fig:spec_lines}
\end{figure}

 During the analysis, the surface gravities, $\log{g}$, were fixed for each component's spectrum, because $\log{g}$ values were well constrained by RV-LC analysis (see \S~\ref{analysis}). Due to the lower signal-to-noise ratio (SNR) of the secondary component, only the effective temperature and [Fe/H] were able to be measured, whereas abundances for 13 elements were derived for the primary component. Our results are summarized in Table~\ref{tab:chem_results}. Figure~\ref{fig:spec_lines} presents a comparison between the disentangled spectra and the best-fitting \texttt{SP\_Ace} models (lower panel), along with a zoomed-in region of the primary component’s spectrum where individual elements are identified (upper panel).


\begin{table}
    \centering
    	\setlength{\tabcolsep}{4pt}
    \caption{\texttt{SP\_Ace} analysis results for each component. The metal abundance ([M/H]) was calculated according to the formula of \cite{Salaris1993}. The letter $N$ represents the number of lines used to calculate the abundance of that element.}
    \footnotesize
    \begin{tabular}{lcrrrr}
    \hline
        Parameter & Symbol & \multicolumn{2}{c}{Primary} & \multicolumn{2}{c}{Secondary} \\
        \hline
        Temperature & $T_\mathrm{eff}$ (K)& \multicolumn{2}{c}{$6060^{+157}_{-62}$} & \multicolumn{2}{c}{$5072^{+197}_{-43}$} \\
        Signal/Noise & S/N & \multicolumn{2}{c}{71} & \multicolumn{2}{c}{30} \\
        Chi-square & $\chi^2$ & \multicolumn{2}{c}{1.90} & \multicolumn{2}{c}{1.52}  \\
           \hline
\multicolumn{2}{l}{Abundance (dex)} & $N$ & Primary & $N$ & Secondary  \\
        \hline
 \multicolumn{2}{l}{[M/H]}               & 630 & $0.25^{+0.07}_{-0.04}$  & 534 & $0.18^{+0.10}_{-0.08}$  \\
 \multicolumn{2}{l}{[Fe/H]}              &  621 & $0.19^{+0.11}_{-0.02}$  & 534  & $0.22^{+0.08}_{-0.06}$  \\
 \multicolumn{2}{l}{[C/H]}     &   12 & $0.27^{+0.32}_{-0.30}$  & -- & --  \\
 \multicolumn{2}{l}{[Mg/H]}    &    2 & $0.06^{+0.16}_{-0.16}$  & -- & --  \\
 \multicolumn{2}{l}{[Si/H]}    &    3 & $0.51^{+0.24}_{-0.27}$  & -- & --  \\
 \multicolumn{2}{l}{[Ca/H]}    &    4 & $0.33^{+0.20}_{-0.22}$  & -- & --  \\
 \multicolumn{2}{l}{[Sc/H]}    &   14 & $0.19^{+0.32}_{-0.27}$  & -- & --  \\
 \multicolumn{2}{l}{[V/H]}     &   28 & $0.28^{+0.18}_{-0.20}$  & -- & --  \\
 \multicolumn{2}{l}{[Cr/H]}    &  156 & $-0.05^{+0.17}_{-0.07}$ & -- & -- \\
\multicolumn{2}{l}{[Mn/H]}     &   59 & $-0.15^{+0.21}_{-0.21}$ & -- & -- \\
\multicolumn{2}{l}{[Co/H]}     &   80 & $0.25^{+0.22}_{-0.15}$  & -- & -- \\
\multicolumn{2}{l}{[Ni/H]}     &  121 & $-0.10^{+0.17}_{-0.17}$ & -- & -- \\
\multicolumn{2}{l}{[Y/H]}      &   15 & $0.75^{+0.19}_{-0.19}$  & -- & -- \\
\multicolumn{2}{l}{[La/H]}     &    8 & $-0.02^{+0.74}_{-0.74}$ & -- & --  \\
        \hline
            \end{tabular}
    \label{tab:chem_results}
\end{table}

\subsubsection{SED Analysis}

We analysed the broadband spectral energy distribution (SED) of
V375\,Cep following the approach adopted in our previous studies
\citep{Bakis2022,Eker2023}, in which the component flux
distributions were represented by Planck functions. In the present
study, we extended this approach by additionally constructing a
composite SED from Kurucz model-atmosphere spectra
\citep{Kurucz1979} for the two components and comparing it with the
observed broadband fluxes. The component contributions were scaled
by their respective $(R_i/d)^2$ factors and summed to obtain the
predicted flux at Earth. The distance was fixed at $d=2306.8$~pc,
and the component radii and effective temperatures were held fixed
at $R_1=1.628\,R_\odot$, $R_2=0.895\,R_\odot$,
$T_{\mathrm{eff},1}=6060$~K, and
$T_{\mathrm{eff},2}=5072$~K, respectively. Composite SEDs based on
Planck functions were retained for comparison with the
model-atmosphere results.

The observed flux points comprise broadband photometry and
Gaia-based synthetic photometry retrieved through the VizieR
Photometry Viewer. The service provides flux densities,
$F_\nu$, in Jy, which were converted to
$F_\lambda = F_\nu c/\lambda^2$. Measurements in the same
passband were combined using inverse-variance weighted means.
All surveys and passbands, together with their references,
are listed in Table~\ref{tab:SED_data}. With these parameters fixed, the reddening,
$E\equiv E(B-V)$, was treated as the only free parameter and
determined by minimizing
\begin{equation}
\begin{split}
    \chi^2(E) &= \sum_{i=1}^{N}
    \left[
        \frac{F_{\mathrm{obs},i}-F_{\mathrm{mod},i}(E)}{\sigma_i}
    \right]^2, \\
    \sigma_i &= \max\left(\sigma_{\mathrm{obs},i},\,
    f\,F_{\mathrm{obs},i}\right),
\end{split}
\label{eq:sed_chi2}
\end{equation}
where $\sigma_{\mathrm{obs},i}$ is the flux uncertainty, $f=$
0.05 is the adopted fractional error floor, and $N$ is the
number of passband means retained in the fit. The minimization was
performed with a bounded non-linear least-squares algorithm. The
composite model flux was linearly interpolated to the effective
wavelength of each passband and reddened using the
\citet{Fitzpatrick1999} extinction law with $R_V=3.1$. The WISE W1
point, which lies in the infrared, was modelled with the unreddened
Planck functions. Points deviating by more than $3\sigma$ were
iteratively rejected, and the fit was repeated until no further
points were rejected.

The uncertainty in $E(B-V)$ was estimated from 100
parametric Monte Carlo realizations, keeping the final rejection
mask fixed. We obtain $E(B-V)=0.352^{+0.003}_{-0.005}$~mag, with
$\chi^2=$ 49.628 for $N=$ 31 points. The quoted
interval reflects only the photometric uncertainties and is
conditional on the adopted stellar parameters and model
atmospheres; it does not include uncertainties in the component
temperatures, radii, distance, or extinction law. Our result is
consistent with the value of $E(B-V)=0.36$~mag derived for
V375\,Cep by \citet{Straizys2014} from Vilnius seven-color
photometry, and with their mean value of $0.35$~mag for the host
cluster NGC\,7142.

\begin{figure}
    \centering
    \includegraphics[width=1\linewidth]{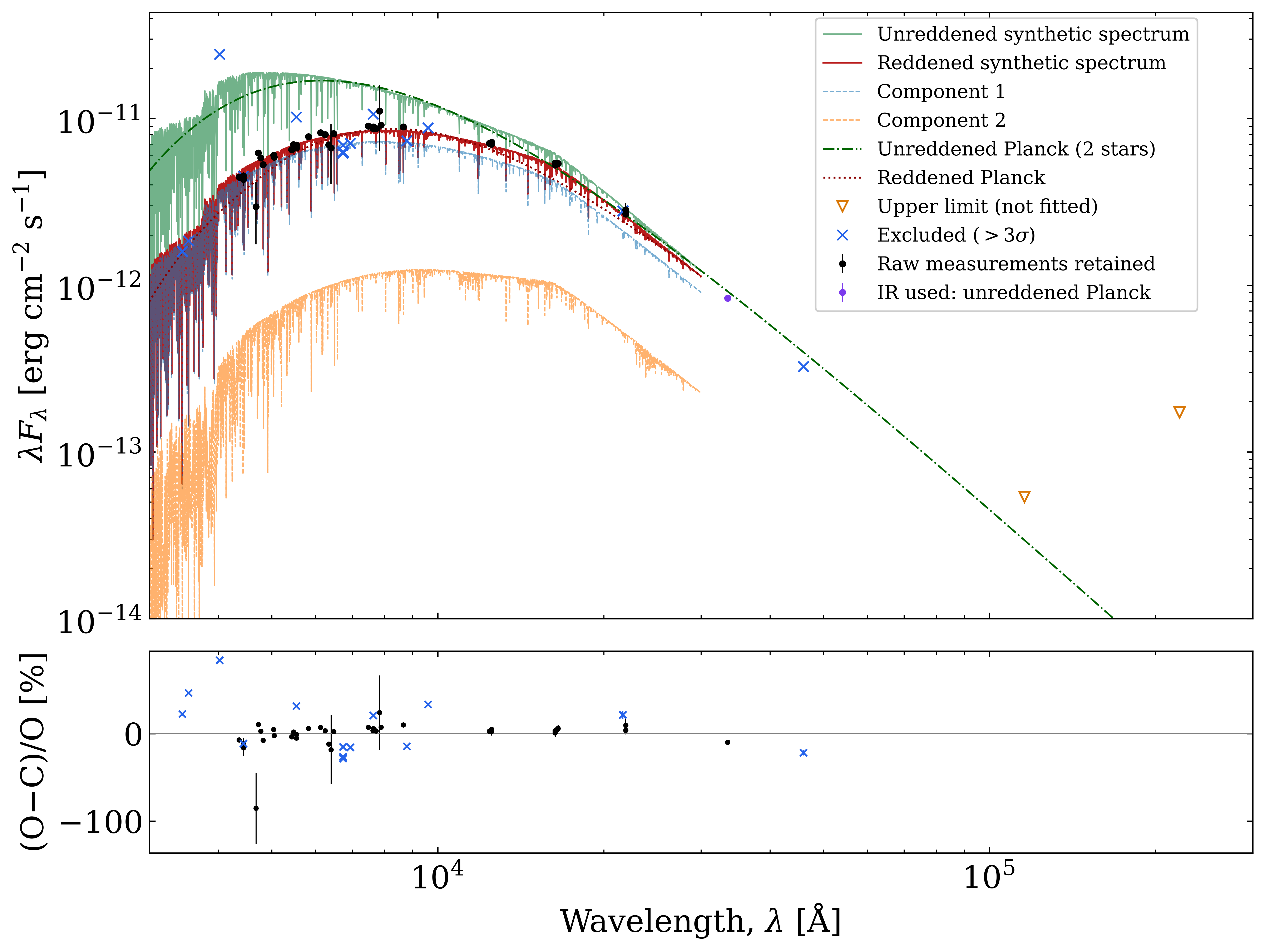}
    \caption{Comparison of the observed broadband SED of V375\,Cep, shown as $\lambda F_\lambda$, with reddened and unreddened Kurucz model-atmosphere spectra and Planck functions. The adopted parameters are $T_{\rm eff,1}=6060$~K, $T_{\rm eff,2}=5072$~K, $R_1=1.628\,R_\odot$, $R_2=0.895\,R_\odot$ and $E(B-V)=0.35$~mag. Black dots are individual catalogue measurements contributing to the retained passband means, the purple dot marks the WISE W1 point, fitted with the unreddened Planck model, and blue crosses indicate measurements excluded by $3\sigma$ clipping. The fit and clipping were applied to the passband means. The lower panel shows the fractional residuals, $(O-C)/O$, with catalogue uncertainties as error bars. The adopted stellar parameters and reddening are listed in the inset.}
    \label{fig:sed_kurucz}
\end{figure}

Figure~\ref{fig:sed_kurucz} compares the observed SED with the unreddened and reddened Kurucz and Planck models. Points identified by the $3\sigma$ clipping procedure are marked separately.

\begin{table*}
	\setlength{\tabcolsep}{15pt}
	\renewcommand{\arraystretch}{1.05}
\centering
\caption{Multi-stellar parameters and heuristic errors of V375\,Cep.} \label{tab:parameters}
\begin{tabular}{lccc}\toprule
Parameter & Symbol  & Primary & Secondary \\
\midrule
Equatorial coordinate (Sexagesimal)             & $(\alpha, \delta)_{\rm J2000}$ & \multicolumn{2}{c}{21:44:54.75, +65:43:55.29} \\
Galactic coordinate (Decimal)                   & $(l, b)_{\rm J2000}$  & \multicolumn{2}{c}{105.299637, 09.468544} \\
Ephemerides time (d)                            & \emph{T}$_{\rm 0}$    & \multicolumn{2}{c}{$2458742.52177_{-0.00029}^{+0.00029}$} \\ 
Orbital period (d)                              & \emph{P}              & \multicolumn{2}{c}{$1.909681119_{-0.000000043}^{+0.000000043}$}  \\ 
Separation ($R_\odot$)                          & \emph{a}              & \multicolumn{2}{c}{$8.383^{+0.036}_{-0.033}$} \\ 
Combined magnitude (mag)$^{1,5}$                & $V, G$  & \multicolumn{2}{c}{$16.115_{-0.010}^{+0.010}$, $15.8279\pm0.0028$}   \\
Combined magnitude (mag)$^{5}$                  & $G_{\rm BP}, G_{\rm RP}$  & \multicolumn{2}{c}{$16.3687\pm0.0076$, $15.1523\pm0.0056$}   \\
Combined color index (mag)$^{1}$                & $B-V$                 & \multicolumn{2}{c}{$0.757_{-0.019}^{+0.015}$}          \\
Color excess (SED) (mag)                        & $E(B-V)$              & \multicolumn{2}{c}{$0.352_{-0.005}^{+0.003}$}                \\
Interstellar Extinction (SED) (mag)             & $A_{\rm V, G, G_{BP}, G_{RP}}$    & \multicolumn{2}{c}{$1.085$, $0.955$, $1.168$, $0.659$}     \\
Systemic velocity (km\,s$^{-1}$)                & $v_{\gamma}$          & \multicolumn{2}{c}{$-49.81_{-0.02}^{+0.02}$}        \\
Orbital inclination ($^{\circ}$)                & \emph{i}              & \multicolumn{2}{c}{$85.19_{-0.53}^{+0.39}$}      \\
Mass ratio                                      & \emph{q}              & \multicolumn{2}{c}{$0.6748_{-0.0045}^{+0.0043}$}   \\
Eccentricity                                    & \emph{e}              & \multicolumn{2}{c}{$0$ (fixed)}  \\
Argument of periastron (rad)                    & \emph{w}              & \multicolumn{2}{c}{$0$ (fixed)}    \\
Spectral type                                   & Sp                    & F9V                        & K2V\\
Metallicity (dex)                               & [Fe/H]                & $0.19_{-0.02}^{+0.11}$     & $0.22_{-0.06}^{+0.08}$ \\
Mass ($M_\odot$)                                & \emph{M}              & $1.294_{-0.018}^{+0.020}$  & $0.873_{-0.013}^{+0.015}$ \\
Radius ($R_\odot$)                              & \emph{R}              & $1.628_{-0.018}^{+0.016}$  & $0.895_{-0.020}^{+0.031}$ \\
Surface gravity (cgs)                           & $\log g$              & $4.127_{-0.015}^{+0.016}$  & $4.476_{-0.027}^{+0.026}$ \\
Temperature (K)                                 & $T_{\rm eff}$         & $6060^{+157}_{-62}$        & $5072^{+197}_{-43}$ \\
Light ratio (\textit{B})                        & $l/l_{\rm{total}}$    &  $0.949$                   & $0.051$ \\
Light ratio (\textit{V})                        & $l/l_{\rm{total}}$    &  $0.911_{-0.004}^{+0.003}$ & $0.089_{-0.003}^{+0.004}$ \\
Light ratio ($R_{\rm C}$)                       & $l/l_{\rm{total}}$    &  $0.890$  & $0.110$ \\
Light ratio ($I_{\rm C}$)                       & $l/l_{\rm{total}}$    &  $0.876$  & $0.124$ \\
Luminosity ($L_\odot$)                          & $\log$ \emph{L}       & $0.508_{-0.027}^{+0.053}$     & $-0.321_{-0.037}^{+0.097}$ \\
\emph{V} magnitude (mag)                        & $m_{\rm V\,1,2}$      & $16.216^{+0.015}_{-0.014}$    & $18.744^{+0.028}_{-0.065}$  \\
Bolometric magnitude (mag)                      & $M_{\rm Bol}$         & $3.470_{-0.132}^{+0.068}$     & $5.542_{-0.242}^{+0.192}$ \\
Bolometric correction (mag)$^{2,3}$             & \emph{BC$_{\rm V}$}   & $-0.039^{+0.017}_{-0.007}$    & $-0.259^{+0.064}_{-0.018}$ \\
Bolometric correction (mag)$^{4}$               & \emph{BC$_{\rm G}$}   & $0.024_{-0.003}^{+0.006}$     & $-0.083_{-0.010}^{+0.034}$ \\
Bolometric correction (mag)$^{4}$               & \emph{BC$_{\rm G_{BP}}$} & $-0.231_{-0.011}^{+0.025}$ & $-0.495_{-0.020}^{+0.071}$ \\
Bolometric correction (mag)$^{4}$               & \emph{BC$_{\rm G_{RP}}$} & $0.521_{-0.020}^{+0.007}$  & $0.597_{-0.007}^{+0.001}$ \\
Absolute \emph{V} magnitude (mag)               & $M_{\rm V\,1,2}$         & $3.509_{-0.061}^{+0.115}$     & $5.801_{-0.224}^{+0.128}$  \\
System age (Gyr)                                & $t$                      & \multicolumn{2}{c}{$3.3_{-0.1}^{+0.1}$}         \\
Photometric distance (pc)$^{3}$                 &  \emph{d} & $2111_{-192}^{+154}$    &   $2353_{-365}^{+267}$  \\
{\it Gaia} DR3 distance (pc)$^5$                & $d_{\,\varpi}$    & \multicolumn{2}{c}{$2307_{-148}^{+170}$}         \\
\bottomrule
\multicolumn{4}{l}{\small $^1$\cite{Sandquist2013a}, $^2$\cite{Yucel2026b}, $^3$\cite{Johnson1953}, $^4$\cite{Eker2026}} \\
\multicolumn{4}{l}{$^5$\cite{Gaia2023}} \\
\label{table:fund}
\end{tabular}
\end{table*}

\section{Evolutionary Status of V375\,Cep}
\label{sec:evolutionary_status}

In this study, different stellar evolutionary models were adopted to determine the fundamental astrophysical parameters of NGC\,7142 and to investigate the evolutionary status of V375\,Cep. While PARSEC isochrones modeled the cluster's Gaia CMD, the MESA code enabled a detailed investigation of the internal structure, evolutionary status, and evolutionary history of the binary components. These two complementary approaches serve distinct purposes in characterizing the cluster and its eclipsing binary.

We employed the \texttt{MESA}, version 25.12.1, for the evolutionary calculations of V375\,Cep. Using its \texttt{binary} module, \texttt{MESA} enables the modeling of the simultaneous evolution of both stars in a binary system, including the calculation of orbital parameters that play a critical role in determining the onset of mass transfer.

Evolutionary analysis of EBs, or stellar systems in general, also serves as a test bed for current stellar evolution theories, because fundamental component parameters in EBs can be well established. In this regard, we first attempted to locate the components of V375\,Cep in the Hertzsprung-Russell (HR) diagram. 

\begin{figure}
    \centering
    \includegraphics[width=0.48\linewidth]{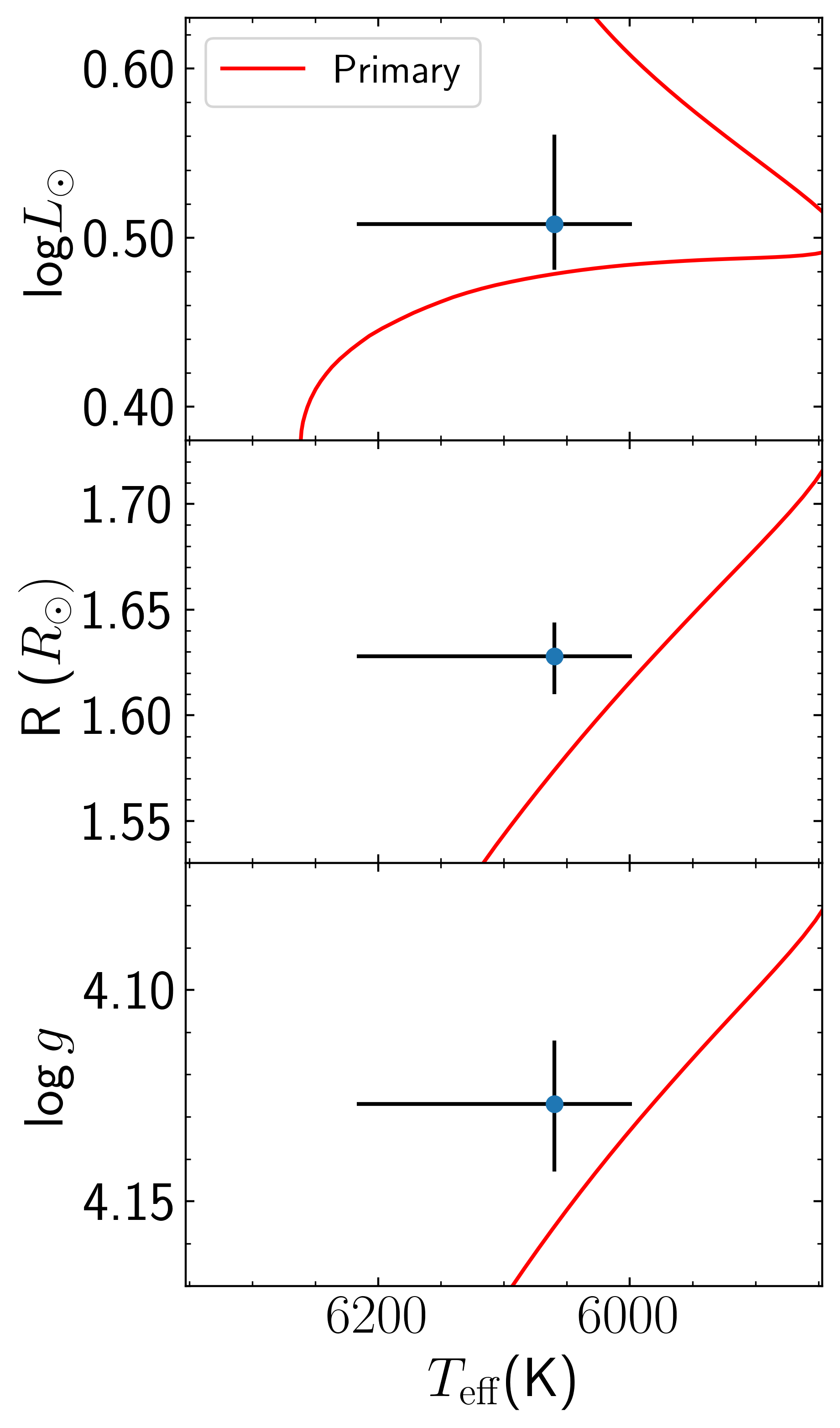}
    \includegraphics[width=0.48\linewidth]{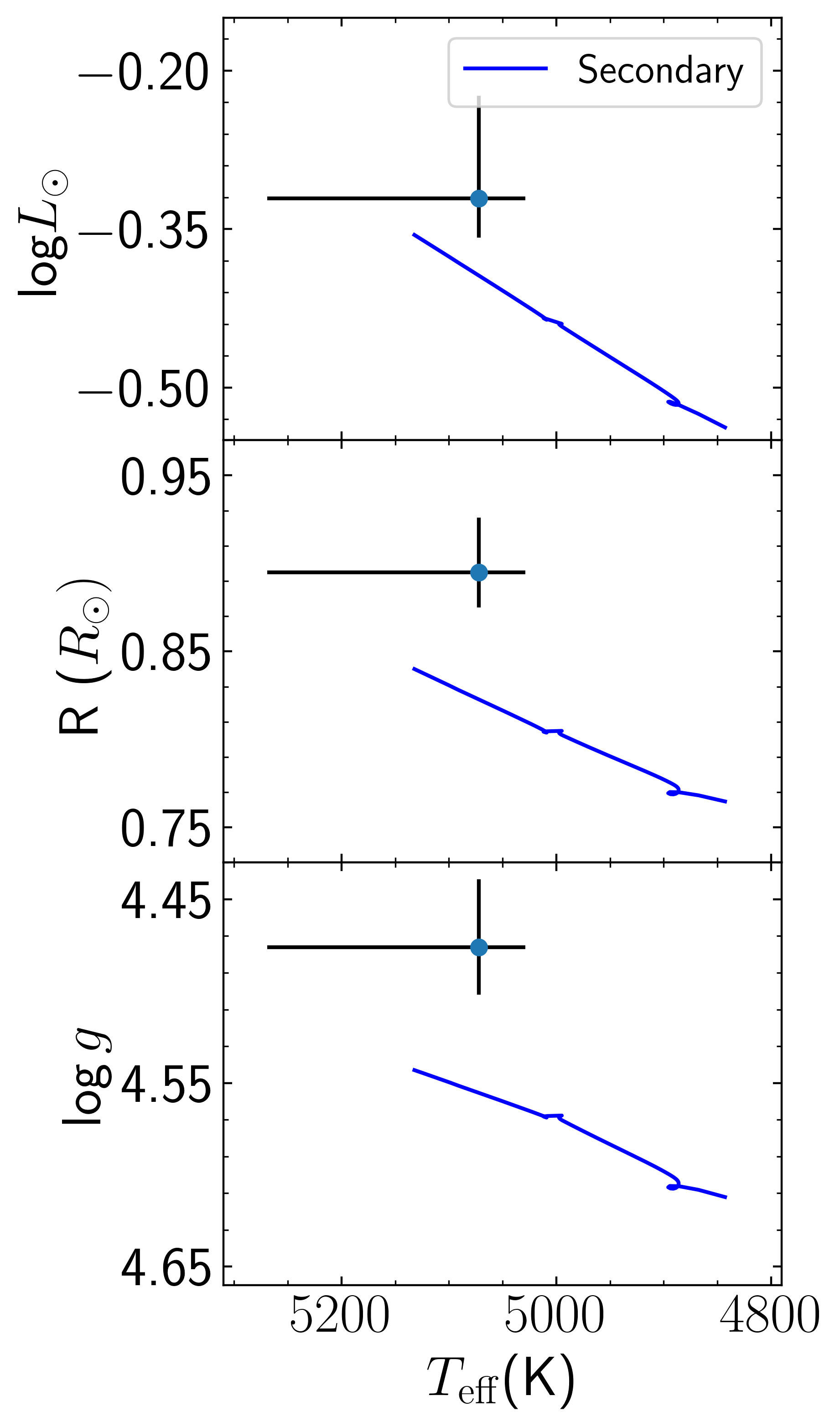}
    \caption{The evolutionary tracks of the primary and secondary components of V375\,Cep are shown in the $\log (L/L_{\odot})$–$T_{\rm eff}$ (upper), $R/R_{\odot}$–$T_{\rm eff}$ (middle), and $\log g$–$T_{\rm eff}$ (lower) diagrams with default \texttt{MESA} values, respectively.}
    \label{fig:hr_default}
\end{figure}

The key elements in evolutionary analysis of stars are mass and metallicity ($Z$), including helium abundance ($Y$). V375\,Cep is a detached binary, which means that the masses of the components have remained the same since its formation. The metallicity we have obtained via \texttt{SP\_Ace} uses the solar composition of \cite{Grevesse1998} as $Z_\odot=0.0169$; we adopted metallicity $0.026175$ and $0.028047$ for the primary and the secondary components, respectively, for the values we have obtained in S~\ref{sec:determine_abundances}. \texttt{MESA}, for default settings, calculates $Y$ as following formula, $Y=0.24+2\times Z$. Thus, adjusted values for $Y$ are, for the default settings, 0.292 and 0.296 for the primary and secondary components, respectively. The results are presented in Figure~\ref{fig:hr_default}.

As can be seen from Figure~\ref{fig:hr_default}, the primary component required a fine-tuning from the default settings, but the secondary component is far outside the evolution track. This phenomenon has also been recognized by \citetalias{Sandquist2013a}, as if the secondary component's radius is inflated by 10\%. This similar effect in low-mass components in close EBs has been well documented in the literature \citetext{\citealp[for individual systems see, FL\,Lyr,][]{Popper1986}; \citealp[V1061\,Cyg,][]{Torres2006}; \citealp[V636\,Cen,][]{Clausen2009}; \citealp[EF\,Aqr,][]{Vos2012}}. \cite{Clausen2009} has also shown that EBs that are short-period ($<3$ days) and have a low-mass companion ($0.8<M_\odot<1.1$), have a tendency to have a large radius and low temperatures on low-mass companions in DEBs. 

\begin{figure}
    \centering
    \includegraphics[width=0.99\linewidth]{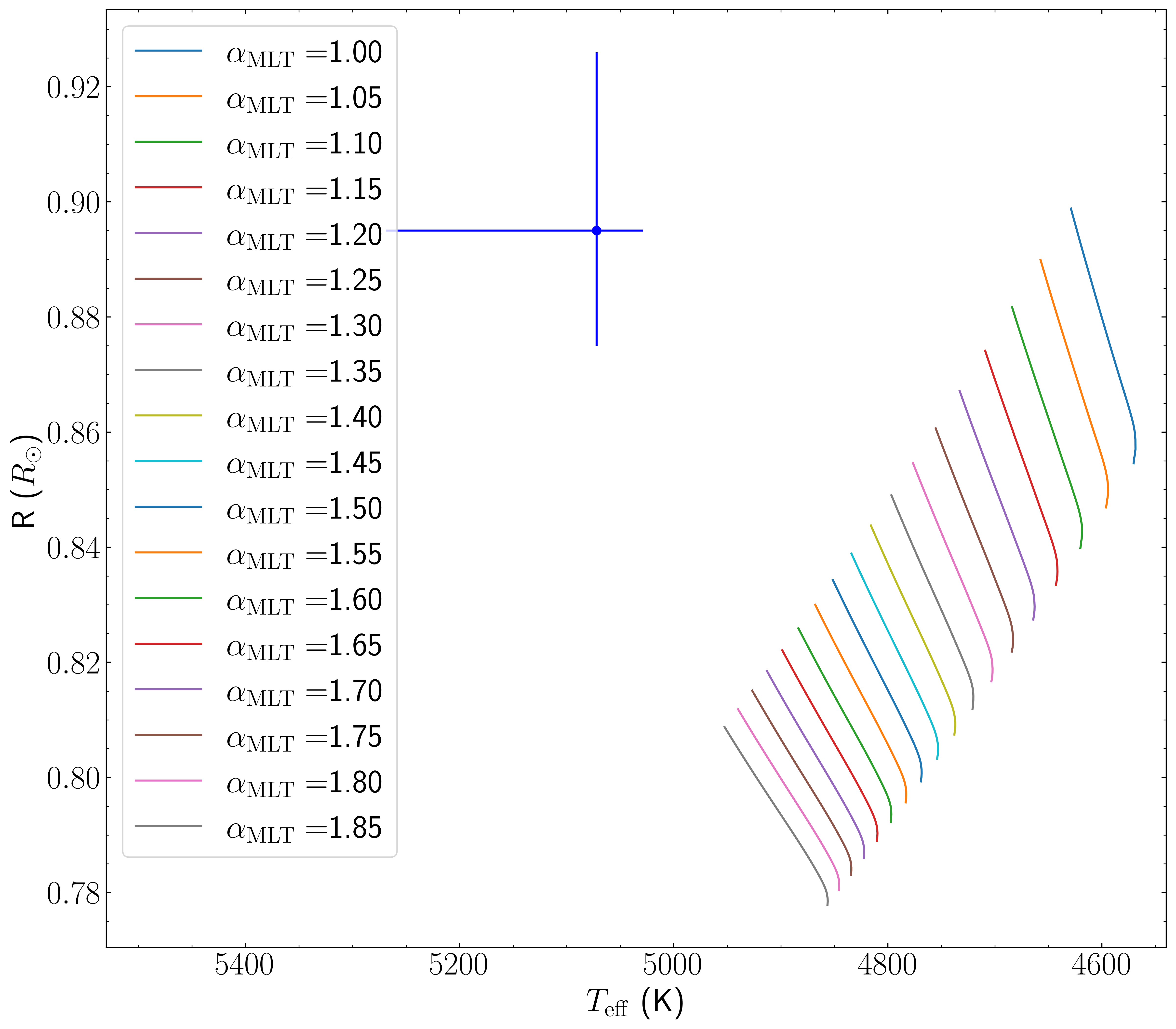}
    \caption{The secondary component of V375\,Cep and different  $\alpha_{\rm MLT}$ values and the default $Y$, $0.296$, with evolution tracks, are shown in the $R/R_{\odot}$–$T_{\rm eff}$ diagram.}
    \label{fig:mlt}
\end{figure}

To address this inflation in radius dilemma, \citet{Chabrier2007} suggested decreasing the mixing-length parameter ($\alpha_{\rm MLT}$), which characterizes the convective energy transport, to extremely low values. $\alpha_{\rm MLT}$, described in units of pressure scale height, is the distance traveled by a convective element before it dissolves \citep{Fernandes2012, VandenBerg2014, Joyce2023}. There is no direct measurement for this parameter; it's model-dependent and changes the position of an evolution track on the HR diagram explicitly.  \citet{Vos2012} attempted this solution on EF\,Aqr, and managed to match the obtained parameters with the evolution track by using an extremely low $\alpha_{\rm MLT}$ value ($\sim1.1$). Recently, the necessity of using extremely low $\alpha_{\rm MLT}$ values on the evolution tracks to match with parameters of the low-mass companions on DEBs was also confirmed by \citet{Woody2026}. In that regard, we have built several evolution tracks with low $\alpha_{\rm MLT}$ values to try to match the secondary component with the evolution tracks. The result is presented in Figure~\ref{fig:mlt}.

Lowering $\alpha_{\rm MLT}$ values was not enough to match the secondary component with the evolution tracks. As a next step, we have built an evolution track grid with $Y$ values changing from 0.295 to 0.350 in 0.005 steps and $\alpha_{\rm MLT}$ values changing from 1.00 to 1.60 in 0.05 steps. The results are given in Figure~\ref{fig:MESA_Y} in Appendix~\ref{MESA_Y}, which shows the degeneracy between $Y$ and $\alpha_{\rm MLT}$ unquestionably. 

\begin{figure}
    \centering
    \includegraphics[width=0.99\linewidth]{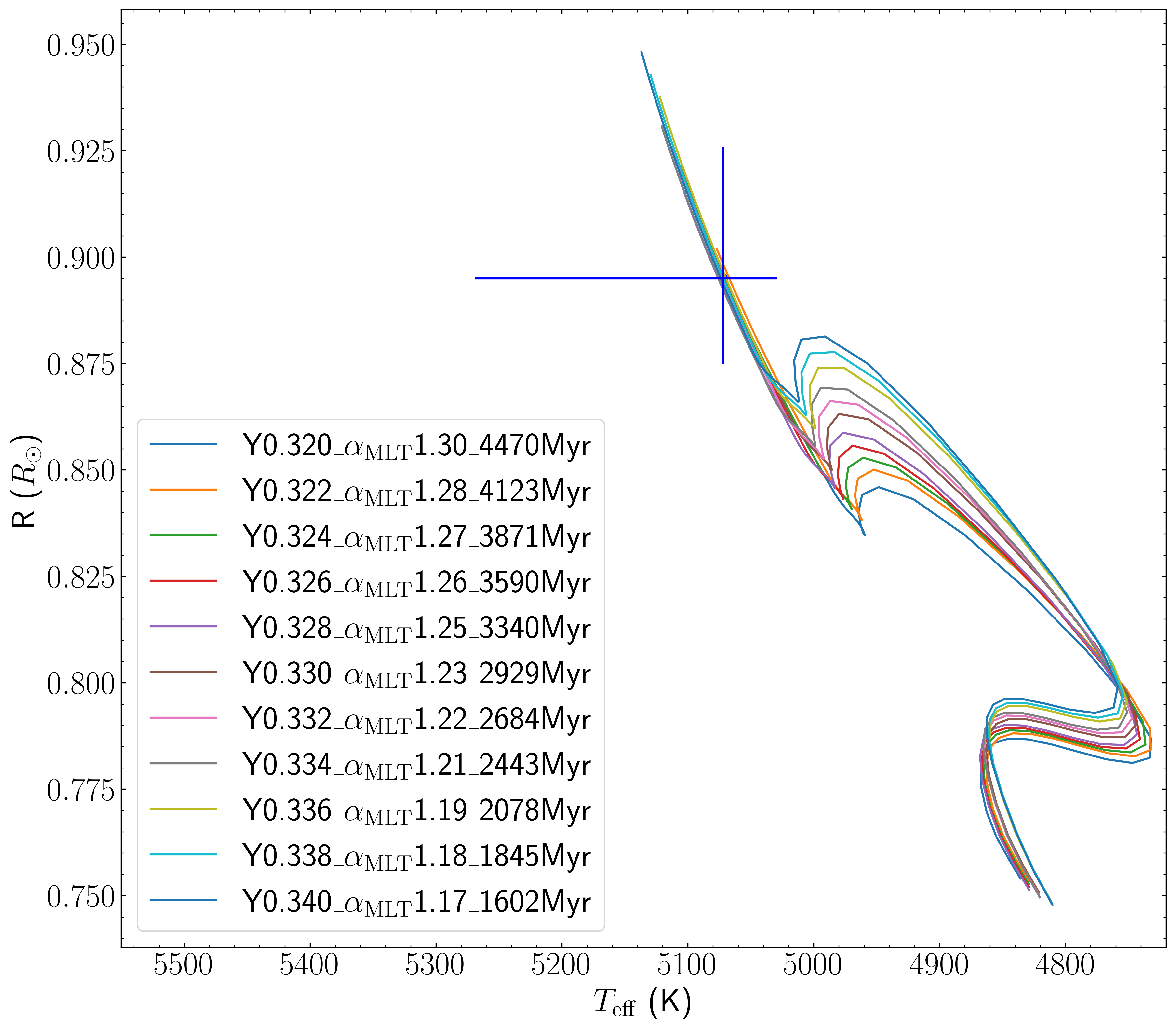}
    \caption{The secondary component of V375\,Cep and the best possible evolution track with each $Y-\alpha_{\rm MLT}$ pair, with the age of the component, are shown in the $R/R_{\odot}$–$T_{\rm eff}$ diagram.}
    \label{fig:best_mlt}
\end{figure}

There are no direct measurements of $Y$ specifically for late-spectral type stars because their photospheres are not hot enough to produce helium absorption lines. Considering the degeneracy between stellar mass and initial helium fraction \citep{Fernandes2012, Valle2014, Verma2022}, the only remaining option to obtain $Y$ values is trial-and-error with models. Thus, we constructed a new evolutionary track grid with finer steps to further constrain the $Y-\alpha_{\rm MLT}$ pair for the secondary component to find the best possible match. The refined grid covers $Y$ values from 0.320 to 0.340 in steps of 0.002 and $\alpha_{\rm MLT}$ values from 1.10 to 1.30 in steps of 0.01. The best result for each $Y-\alpha_{\rm MLT}$ pair is represented in Figure~\ref{fig:best_mlt}. The main problem in this approach is that, because multiple $Y-\alpha_{\rm MLT}$ pairs give the best result, the secondary component's age changes drastically with each $Y-\alpha_{\rm MLT}$ pair. Therefore, we have set the adopted values of $Y-\alpha_{\rm MLT}$, 0.328 and 1.25, respectively, which correspond to the closest ones to the age of the primary component, under the assumption that they have started to form in the same molecular cloud at the same time.

\begin{figure}
    \centering
    \includegraphics[width=0.475\linewidth]{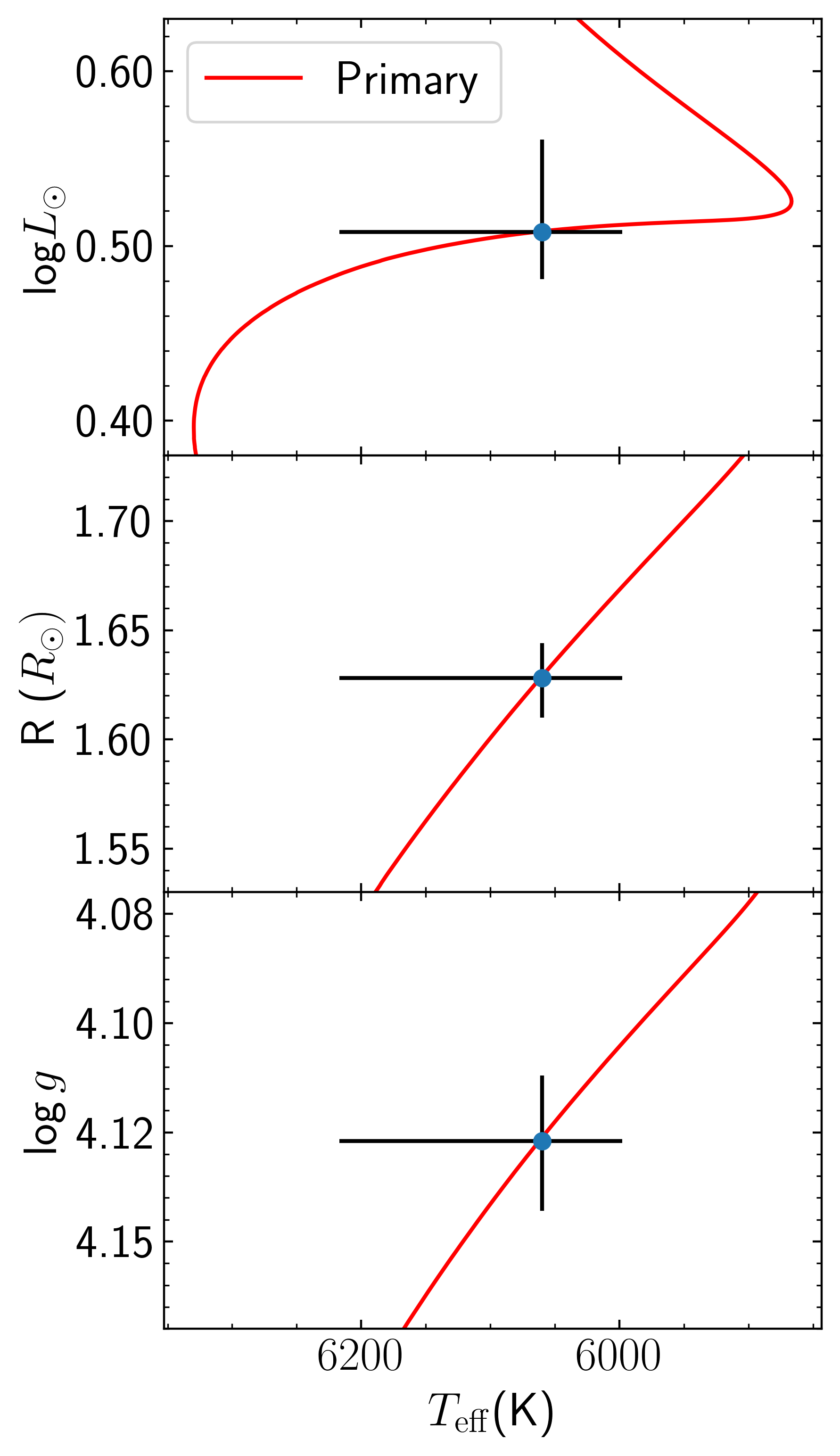}
    \includegraphics[width=0.49\linewidth]{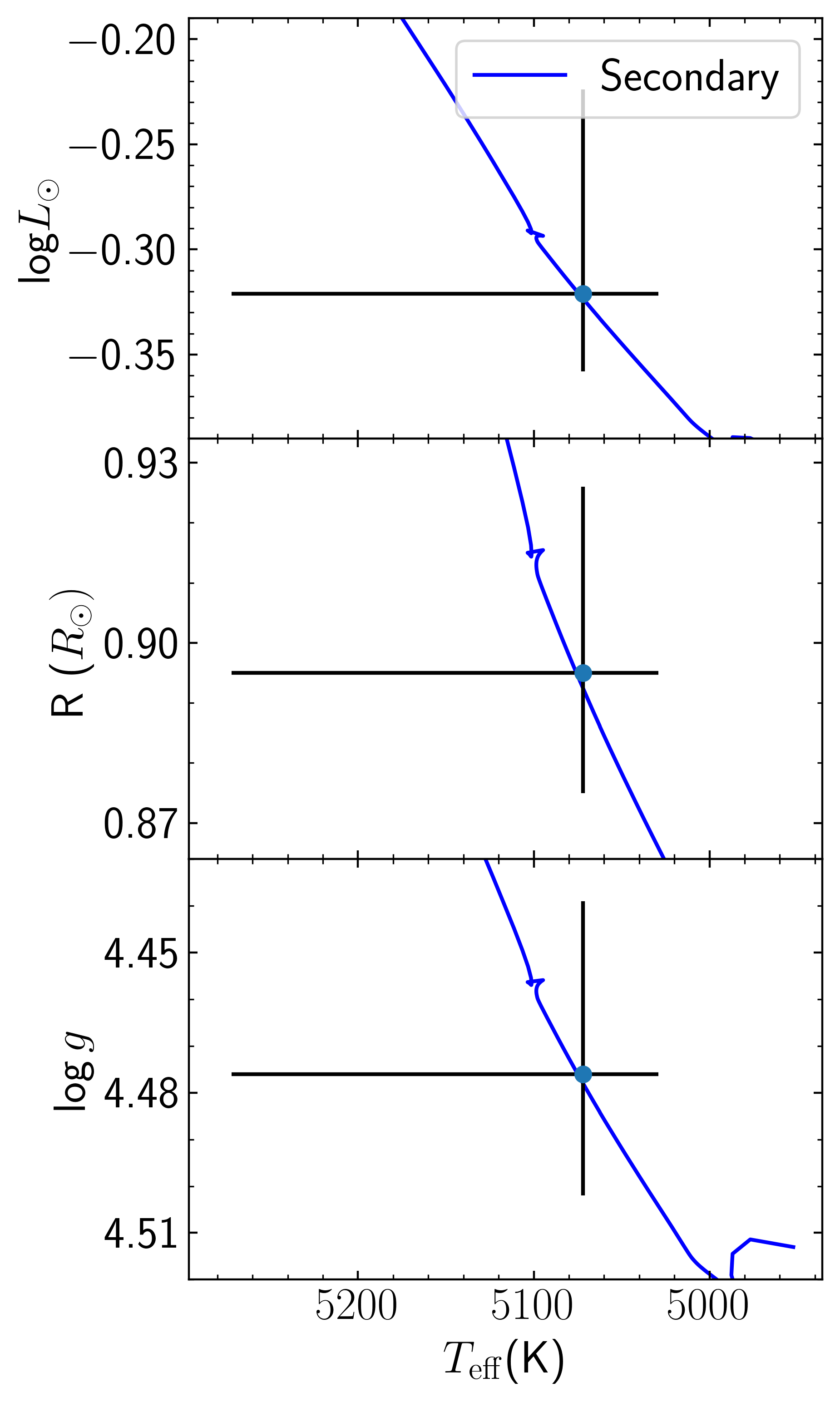}
    \caption{The evolutionary tracks of the primary and secondary components of V375\,Cep are shown in the $\log (L/L_{\odot})$–$T_{\rm eff}$ (upper), $R/R_{\odot}$–$T_{\rm eff}$ (middle), and $\log g$–$T_{\rm eff}$ (lower) diagrams, respectively.}
    \label{fig:hr_single}
\end{figure}

We have performed the same procedure for the primary component of V375\,Cep, but because it's slightly deviated from the default evolution track, we adjusted the parameters, $Y$ and $\alpha_{\rm MLT}$, slightly, which the best fit corresponds to for $Y$ and $\alpha_{\rm MLT}$ are 0.290 and 2.01, respectively. The best match of the evolution tracks on both components, for the respective values, is given in Figure~\ref{fig:hr_single}.


\begin{figure}
    \centering
    \includegraphics[width=\linewidth]{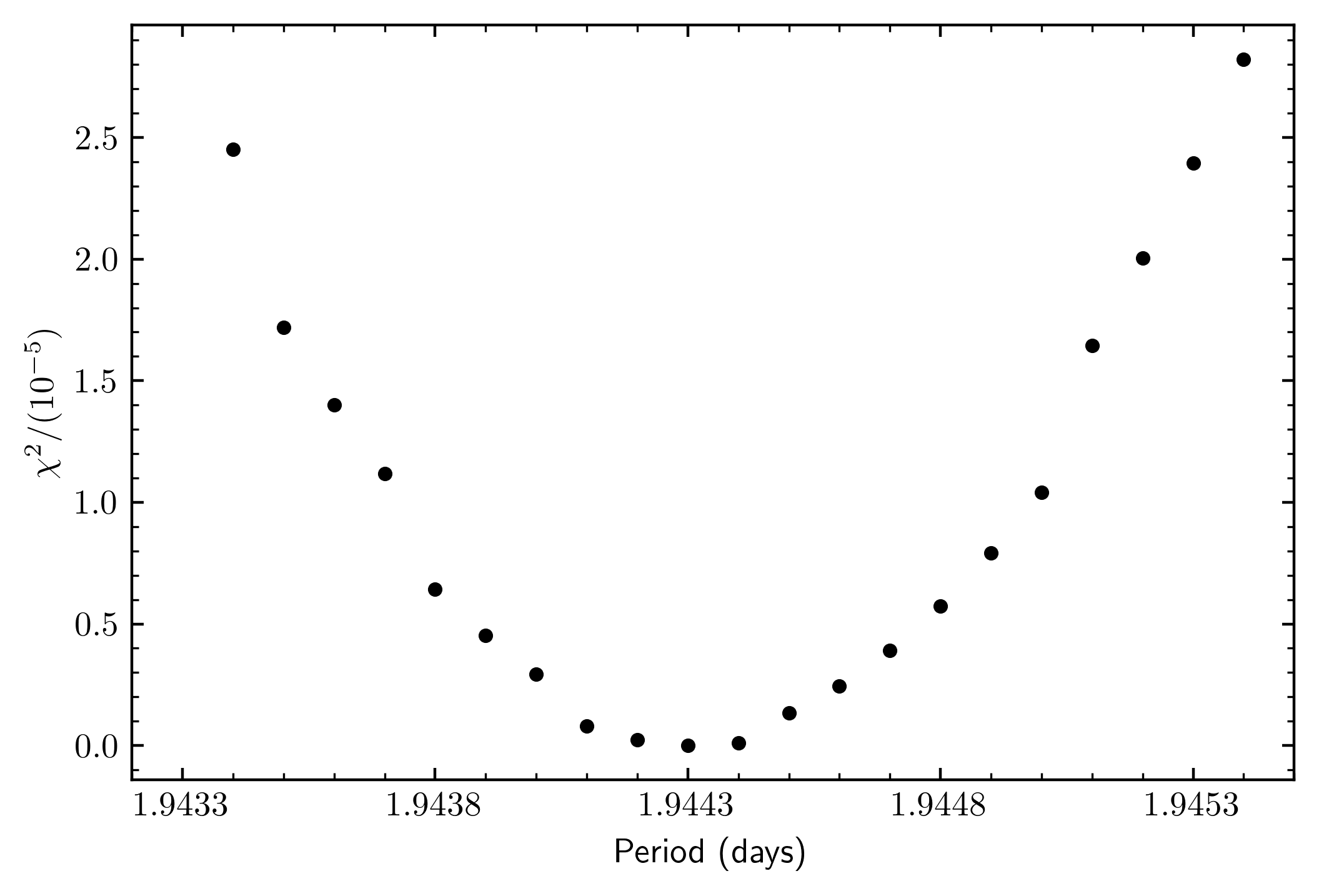}
    \caption{The result of the grid search. The best model is given with an initial period of $P=1.9443\pm0.0001$ days. The models that give bigger $\chi^2$ values are not presented for clarity.}
    \label{fig:period}
\end{figure}

After locating both components of V375\,Cep on the HR diagram, we next focused on finding initial orbital conditions to calculate a full evolutionary scenario for V375\,Cep. RV and LC solutions have yielded that there is no eccentricity in the system, which means that the orbit of V375\,Cep has already been circularized. Thus, it is impossible to know when the orbit of the system is circularized. Therefore, we have performed evolutionary calculations assuming the system formed in a circular orbit. To find initial orbital conditions, we have made a grid search. We have started a bunch of models with different initial orbital period settings, and stopped the calculations when the system has reached the current period, $1.909681119(43)$ days. Then, an $\chi^2$ analysis has been carried out using the current radii and temperatures of the components. The model with the best fit is the one with the initial period of $1.9443(1)$ days (see Figure~\ref{fig:period}).

\begin{figure}
    \centering
    \includegraphics[width=\linewidth]{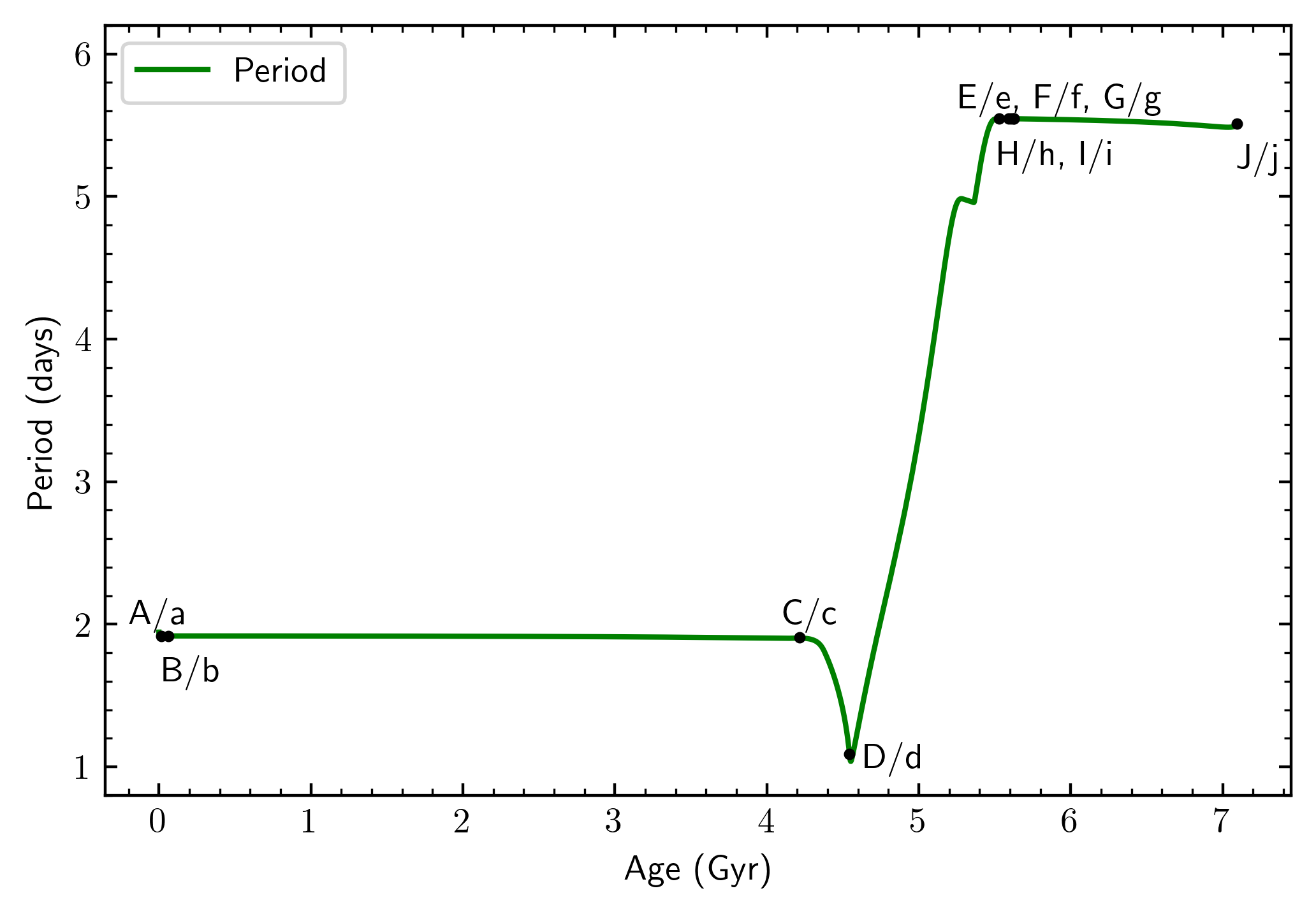}
    \includegraphics[width=\linewidth]{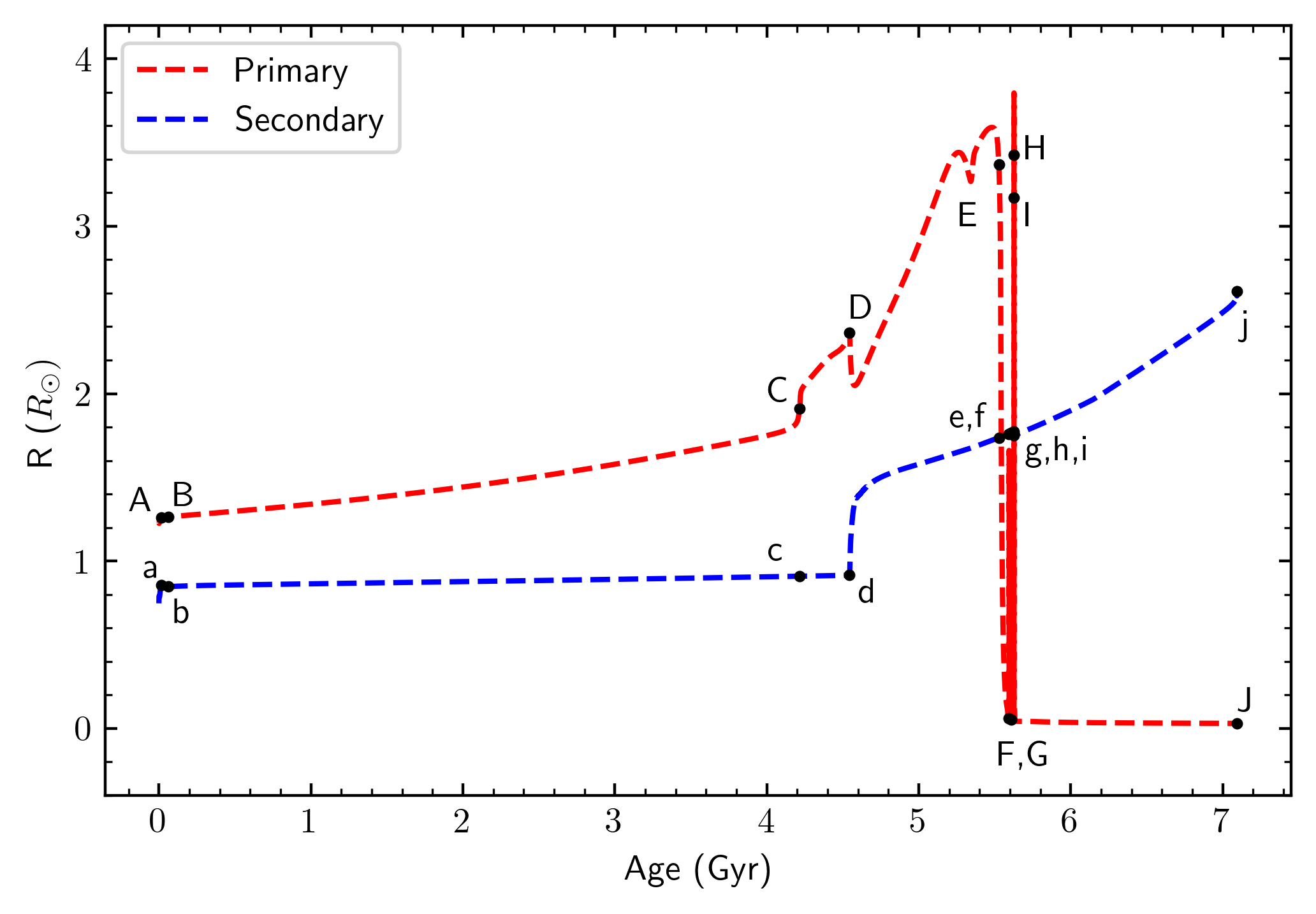}
    \caption{Change in orbital period (the upper panel) and radius of the components of V375\,Cep (the lower panel) with time.}
    \label{fig:age_period_radius}
\end{figure}

\begin{figure}
    \centering
    \includegraphics[width=0.99\linewidth]{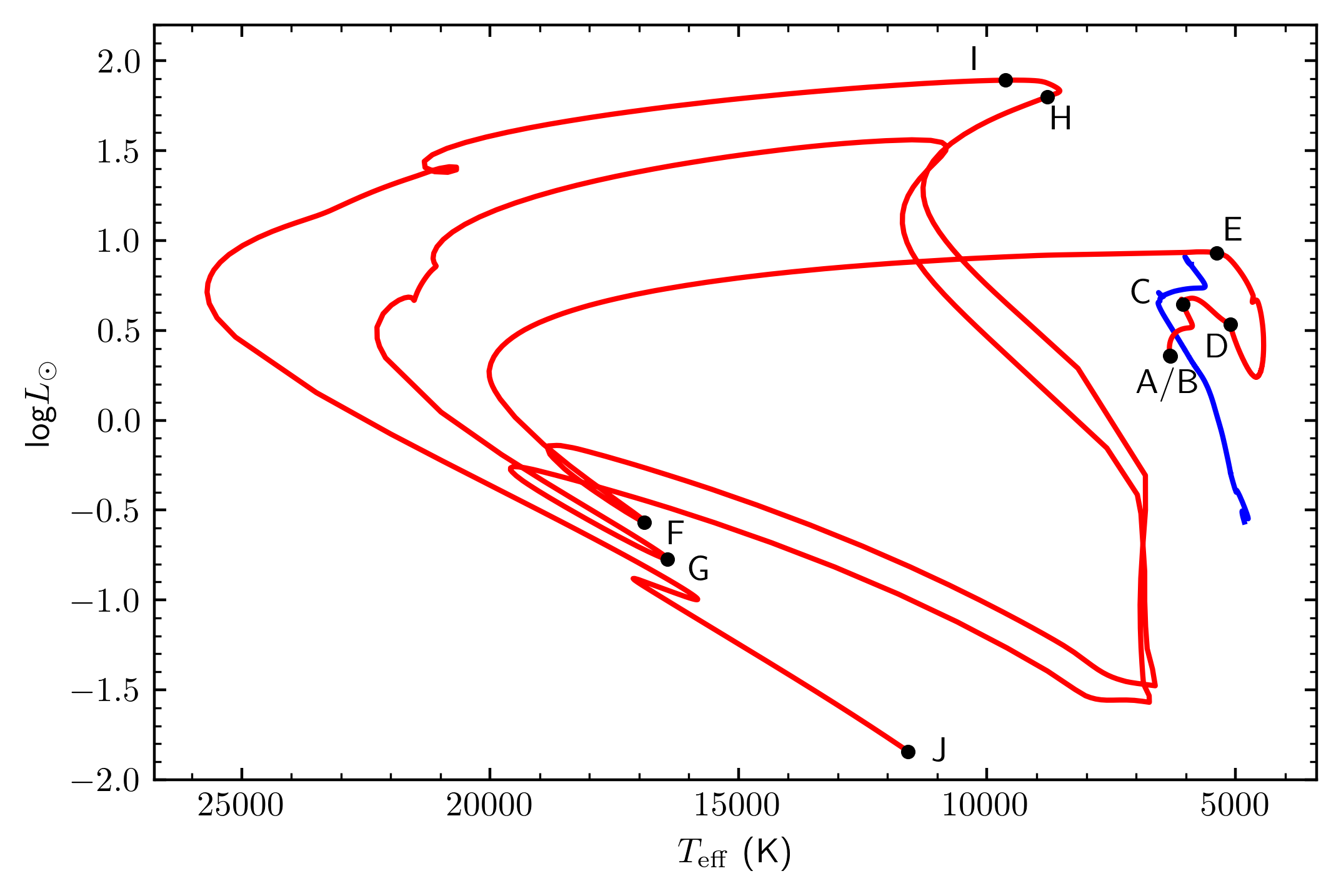}
    \includegraphics[width=0.99\linewidth]{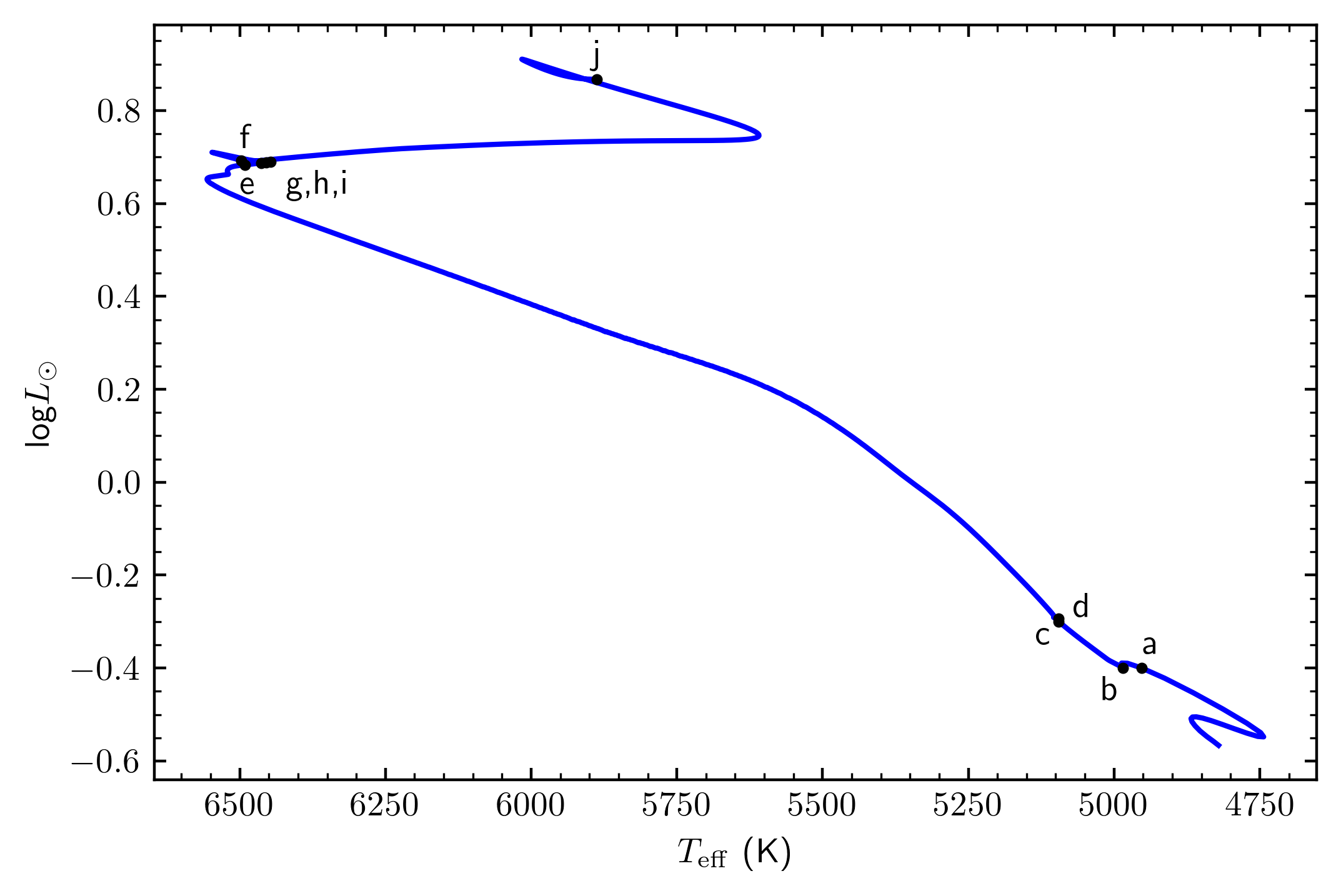}
    \caption{\texttt{MESA} evolutionary tracks for the primary and secondary components of V375\,Cep displayed in the $\log (L/L_{\odot})\times T_{\rm eff}$ diagram, showing their evolutionary stages (see Table~\ref{tab:timestamps}).}
    \label{fig:hr}
\end{figure}

As the last step, we have performed a new calculation using the calculated initial orbital period, $1.9443$ days, and continued until the secondary component has reached the terminal age main-sequence (TAMS). During the analysis, we have included magnetic braking \citep{Rappaport1983}. For tidal synchronization, we have used the ``Orb\_period'' option that synchronizes the orbit relevant to the timescale of the orbital period. Tidal circularization was applied according to \citet{Hurley2002} for both components accordingly. Roche
lobe radii in binary systems are computed using the relation given by \citet{Eggleton1983}. Mass transfer rates in Roche lobe overﬂowing binary systems are determined following the prescription of \citet{Kolb1990}. The mean rates for mass transfer coefficients, $\alpha$, $\beta$, and $\gamma$, were selected as 0.4, 0.1, and 0.1, respectively \citep{Paxton2015, Rosales, Soydugan}. Our analysis yielded that the age of the system is $3.3_{-0.1}^{+0.1}$ Gyr, and the primary component will start the first mass transfer to the secondary component in about 1.2 Gyr (see Table~\ref{tab:timestamps}). Changes in period and radii of the components during evolution are presented in Figure~\ref{fig:age_period_radius}. Detailed evolution of both components with timetables is given in Table~\ref{tab:timestamps} and shown in Figure~\ref{fig:hr}.


\begin{table*}[!ht]
\setlength{\tabcolsep}{5.5pt}
\centering
    \caption{Detailed evolution steps of the components of V375\,Cep with the time-stamps.}
        \begin{tabular}{llcccccccccc}
    \toprule
         &  &  &   & \multicolumn{4}{c}{Primary} & \multicolumn{4}{c}{Secondary} \\
       \cline{5-8} \cline{9-12}
         Mark & \multirow{2}*{Evolutionary Status} & Age & $P$ & $M$ & $T_\mathrm{eff}$ & $\log L$ & $R$ & $M$ & $T_\mathrm{eff}$ & $\log L$ & $R$ \\
         (Pri/Sec) & & (Myr) & (day) & ($M_\odot$) & (K) & ($L_\odot$)  & ($R_\odot$) & ($M_\odot$) & (K) & ($L_\odot$)  &($R_\odot$)\\
        \hline
A/a & Primary ZAMS            & \multicolumn{1}{r}{14\,\,}    & 1.9174 & 1.2940 & 6311 & 0.357 & 1.261 & 0.8732 & 4952 & -0.400 & 0.857\\
B/b & Secondary ZAMS            & \multicolumn{1}{r}{62\,\,}    & 1.9179 & 1.2940 & 6318 & 0.360 & 1.264 & 0.8732 & 4985 & -0.400 & 0.846\\
C/c & Primary TAMS    & 4215 &  1.9070 & 1.2940 & 6053 & 0.645 & 1.910 & 0.8732 & 5095 & -0.300 & 0.909 \\
D/d & Primary MT$^+$  & 4545 & 1.0889 & 1.2940 & 5102 & 0.532 & 2.362 & 0.8732 & 5095 & -0.294 & 0.915 \\
E/e & Primary MT Ends & 5527 & 5.5452 & 0.2242 & 5373 & 0.931 & 3.369 & 1.4080 & 6491 & 0.683 & 1.737\\
F/f & $1^{\rm st}$ Hydrogen Shell Flash & 5591 & 5.5448 & 0.2242 & 16899 & -0.568 & 0.061 & 1.4080 & 6463 & 0.687 & 1.759 \\
G/g & $2^{\rm nd}$ Hydrogen Shell Flash & 5610 & 5.5451 & 0.2242 & 16437 & -0.774 & 0.051 & 1.4080 & 6454 & 0.688 & 1.766 \\
H/h & $2^{\rm nd}$ Primary MT  & 5627 & 5.5442  & 0.2242 & 8787 & 1.799 & 3.425 & 1.4080 & 6447 & 0.689 & 1.773 \\
I/i & $2^{\rm nd}$ Primary MT Ends & 5627 & 5.5451 & 0.2241 & 9635 & 1.892 & 3.170 & 1.4081 & 6498 & 0.693 & 1.752\\
J/j & Secondary TAMS  & 7095 & 5.5101 & 0.2241 & 11585 & -1.843 & 0.030 & 1.4081 & 5888 & 0.868 & 2.609 \\
        \bottomrule
\multicolumn{12}{l}{\small $^+$Mass transfer} \\
    \end{tabular} 
    \label{tab:timestamps}
\end{table*}

\section{Kinematics and Galactic Orbit Parameters} 
\label{sec:kinematics}

The Galactic kinematic and orbital properties of NGC\,7142 and V375\,Cep were investigated using the \textsc{galpy} package \citep{Bovy2015}. The orbital calculations were performed within the axisymmetric \texttt{MWPotential2014} framework, which combines a central bulge component, a Miyamoto--Nagai disk \citep{Miyamoto1975}, and a Navarro--Frenk--White dark-matter halo \citep{Navarro1996}. To transform the data to the Galactocentric reference frame and compute the stellar orbits, we adopted $R_{0}=8.34$~kpc for the Galactocentric distance of the Sun and $V_{0}=240$~km~s$^{-1}$ for the circular velocity, following \citet{Bland2016}.

We derived the Galactic space velocities of NGC\,7142 and the EB V375\,Cep from their Gaia DR3 astrometric data, adopted distances, and systemic radial velocities. For NGC\,7142, we used the median proper-motion components of the identified cluster members to represent the cluster's bulk motion. The determination of the cluster’s mean radial velocity is described in detail in Appendix~\ref{AppB}. The heliocentric $(U,V,W)$ space-velocity components were then computed using \texttt{galpy}, adopting the convention that $U$ is positive toward the Galactic center, $V$ toward the direction of Galactic rotation, and $W$ toward the North Galactic Pole. The resulting heliocentric velocities are $(U,V,W)=(46.37,-40.53,0.28)$ km s$^{-1}$ for NGC\,7142 and $(44.81,-40.04,-0.33)$ km s$^{-1}$ for V375\,Cep. The Galactocentric positions were calculated following the prescription of \citet{Tuncel2019}. The resulting Galactocentric radius and Cartesian Galactic coordinates of V375\,Cep closely agree with the corresponding values obtained for NGC\,7142 (Table~\ref{tab:kinematics}). Together with the similarity of their heliocentric space velocities, this positional agreement provides an initial indication that the binary and the OC share a common Galactic motion.

\begin{table}
\centering
\small
\caption{Galactic kinematic and dynamic orbital parameters of NGC\,7142 and V375\,Cep.}
\label{tab:kinematics}

\begin{tabular}{lcc}
\hline\hline
Parameter & NGC 7142 & V375 Cep \\
\hline
$\alpha$ (deg) & $326.3008$ & $326.2281$ \\
$\delta$ (deg) & $65.7837$ & $65.7320$ \\
$d$ (pc) & $2467 \pm 152$ & $2307 \pm 159$ \\
$\mu_{\alpha}\cos\delta$ (mas yr$^{-1}$) &
$-2.685 \pm 0.102$ & $-2.732 \pm 0.036$ \\
$\mu_{\delta}$ (mas yr$^{-1}$) &
$-1.340 \pm 0.090$ & $-1.408 \pm 0.033$ \\
$V_{\gamma}$ (km s$^{-1}$) &
$-50.61 \pm 0.44$ & $-49.81 \pm 0.02$ \\
\hline
\multicolumn{3}{c}{\textbf{Galactic Positions}} \\
\hline
$X_{\rm GC}$ (kpc) & $8.98 \pm 0.04$ & $8.94 \pm 0.04$ \\
$Y_{\rm GC}$ (kpc) & $2.34 \pm 0.14$ & $2.20 \pm 0.15$ \\
$Z_{\rm GC}$ (kpc) & $0.43 \pm 0.02$ & $0.40 \pm 0.03$ \\
$R_{\rm GC}$ (kpc) & $9.28 \pm 0.08$ & $9.21 \pm 0.08$ \\
\hline
\multicolumn{3}{c}{\textbf{Kinematic Parameters}} \\
\hline
$U_{\rm LSR}$ (km s$^{-1}$) & $-8.95 \pm 9.14$ & $-6.39 \pm 10.14$ \\
$V_{\rm LSR}$ (km s$^{-1}$) & $-25.60 \pm 0.71$ & $-25.22 \pm 0.57$ \\
$W_{\rm LSR}$ (km s$^{-1}$) & $6.77 \pm 1.21$ & $6.16 \pm 0.66$ \\
$S_{\rm LSR}$ (km s$^{-1}$) & $27.95 \pm 3.01$ & $26.74 \pm 2.49$ \\
\hline
\multicolumn{3}{c}{\textbf{Dynamical Orbital Parameters}} \\
\hline
$R_{\rm a}$ (kpc)    & $9.29 \pm 0.08$ & $9.21 \pm 0.08$ \\
$R_{\rm p}$ (kpc)    & $7.94 \pm 0.17$ & $7.86 \pm 0.16$ \\
$R_{\rm birth}$ (kpc)& $7.94 \pm 0.39$ & $7.89 \pm 0.02$ \\
$R_{\rm g}$ (kpc)    & $8.52 \pm 0.12$ & $8.45 \pm 0.12$ \\
$Z_{\rm max}$ (pc)   & $447 \pm 29$    & $416 \pm 28$ \\
$e$                  & $0.08 \pm 0.01$ & $0.08 \pm 0.01$ \\
$P_{\rm orb}$ (Myr)  & $220 \pm 3$     & $218 \pm 4$ \\
\hline\hline
\end{tabular}
\end{table}

To account for the effects of Galactic differential rotation on the in-plane motion, corrections were applied to the $U$ and $V$ space-velocity components following the prescription of \citet{Mihalas1981}. No correction was applied to $W$, since the differential-rotation terms considered here affect only the in-plane velocity components. The resulting differential-rotation corrections are $\Delta U=63.82$ and $\Delta V=-1.55$ km s$^{-1}$ for NGC\,7142, and $\Delta U=59.70$ and $\Delta V=-1.44$ km s$^{-1}$ for V375\,Cep. After applying these corrections, the velocities were transformed to the Local Standard of Rest (LSR) using the solar peculiar motion determined by \citet{Coskunoglu2011}, $(U,V,W)_\odot=(8.50\pm0.29,13.38\pm0.43,6.49\pm0.26)$ km s$^{-1}$. The resulting LSR-corrected velocity components are $(U,V,W)_{\rm LSR}=(-8.95\pm9.14,-25.60\pm0.71,6.77\pm1.21)$ km s$^{-1}$ for NGC\,7142 and $(-6.39\pm10.14,-25.22\pm0.57,6.16\pm0.66)$ km s$^{-1}$ for V375\,Cep. The total space velocity relative to the LSR was then calculated as $S_{\rm LSR}=\sqrt{U_{\rm LSR}^{2}+V_{\rm LSR}^{2}+W_{\rm LSR}^{2}}$. The associated uncertainties were estimated using first-order error propagation, assuming negligible covariances between the LSR-corrected velocity components:
\begin{equation}
\sigma_{S_{\rm LSR}} =
\frac{
\sqrt{
U_{\rm LSR}^{2}\sigma_{U_{\rm LSR}}^{2}
+ V_{\rm LSR}^{2}\sigma_{V_{\rm LSR}}^{2}
+ W_{\rm LSR}^{2}\sigma_{W_{\rm LSR}}^{2}
}
}{S_{\rm LSR}}.
\label{eq:space_velocity_error}
\end{equation}
The resulting total space velocities are $S_{\rm LSR}=27.95\pm3.01$ km s$^{-1}$ for NGC\,7142 and $26.74\pm2.49$ km s$^{-1}$ for V375\,Cep. The close correspondence between the LSR velocity components and total space velocities of NGC\,7142 and V375\,Cep reinforces the kinematic similarity already indicated by their heliocentric motions. Moreover, their relatively modest total space velocities are consistent with the kinematic characteristics of the Galactic thin-disk population, in agreement with the criteria discussed by \citet{Nissen2004}. The resulting kinematic and orbital parameters are listed in Table~\ref{tab:kinematics}.

\begin{figure*}
\centering
\includegraphics[width=0.75\textwidth]{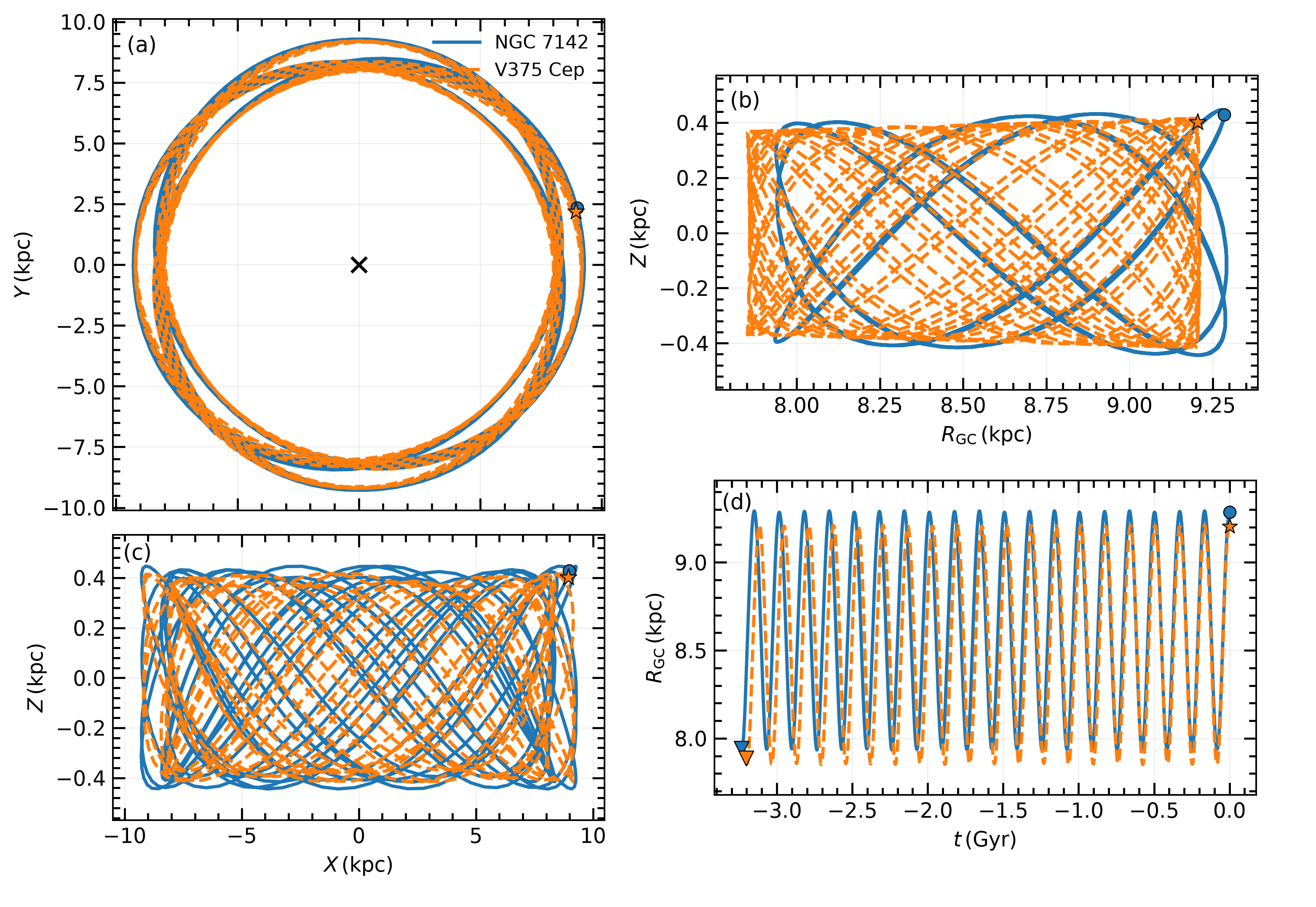}
\caption{Galactic orbital evolution of NGC\,7142 and V375\,Cep calculated with \texttt{MWPotential2014}. Panel (a) shows the orbital trajectories projected onto the Galactic $X$--$Y$ plane, with the Galactic center marked by the black cross. Panels (b) and (c) show the corresponding $R_{\rm GC}$--$Z$ and $X$--$Z$ projections, respectively. Panel (d) shows the evolution of the Galactocentric radius, $R_{\rm GC}$, as a function of look-back time. The present-day locations of the two objects are marked at $t=0$, while the inverted triangles indicate their reconstructed positions at the adopted birth epochs.}
\label{fig:orbits}
\end{figure*}

The Galactic orbits of NGC\,7142 and V375\,Cep were subsequently integrated backward in time within the adopted \texttt{MWPotential2014} potential, and the resulting orbital trajectories are shown in Figure~\ref{fig:orbits}. The adopted ages of the two systems have a mean value of approximately 3.3~Gyr; each orbit was therefore integrated backward over a time interval corresponding to its respective age, using a time step of $1$~Myr. The binary follows a low-eccentricity Galactic disk orbit that closely resembles that of the cluster, with both solutions giving $e\simeq0.08$ and similar perigalactic and apogalactic distances. Their vertical motions are also comparable, with both orbits remaining within about $0.45$~kpc of the Galactic mid-plane. The derived orbital periods are close to $220$~Myr, and their guiding radii are likewise similar. The Galactocentric radii inferred at the adopted formation epoch within the axisymmetric potential also agree within the associated uncertainties. Their low orbital eccentricities and modest vertical excursions are consistent with the thin-disk classification inferred independently from the space velocities. Overall, the orbital parameters show that V375\,Cep follows essentially the same Galactic dynamical behavior as NGC\,7142.

The similarity between the Galactic motions of NGC\,7142 and V375\,Cep is shown in Figure~\ref{fig:orbits}. In the Galactic $X$--$Y$ plane (Figure~\ref{fig:orbits}a), the orbit of V375\,Cep closely traces that of the cluster, with the two trajectories overlapping over much of the integration interval. A similar correspondence is seen in the $R_{\rm GC}$--$Z$ and $X$--$Z$ projections (Figure~\ref{fig:orbits}b,c), which show comparable radial and vertical excursions. The time evolution of $R_{\rm GC}$ (Figure~\ref{fig:orbits}d) further shows that the radial oscillations of V375\,Cep remain closely aligned with those of NGC\,7142 throughout the backward integration. The corresponding birth radii are also remarkably similar, with $R_{\rm b}=7.94\pm0.39$~kpc for NGC\,7142 and $R_{\rm b}=7.89\pm0.02$~kpc for V375\,Cep. This close agreement provides additional evidence that the binary system and the cluster have shared a similar Galactic orbital history. Taken together, the agreement in their present-day space velocities, Galactic positions, orbital parameters, and integrated trajectories provides consistent kinematic and dynamical evidence supporting the association of V375\,Cep with NGC\,7142.

\section{Discussion} \label{sec:discuss}

\subsection{Fundamental and Evolutionary Properties of V375\,Cep}

We derived a detailed and internally consistent set of physical and evolutionary parameters for V375\,Cep by combining photometric, spectroscopic, and astrometric data. A key improvement over previous studies is the spectral disentangling of the two components, which allowed us to determine their atmospheric parameters and metallicities independently. We obtain masses of $1.294^{+0.020}_{-0.018}$ and $0.873^{+0.015}_{-0.013}\,M_\odot$ and radii of $1.628^{+0.016}_{-0.018}$ and $0.895^{+0.031}_{-0.020}\,R_\odot$ for the primary and secondary, respectively. Their effective temperatures are $6060^{+157}_{-62}$ and $5072^{+197}_{-43}$ K, while the corresponding iron abundances are $[{\rm Fe/H}]=+0.19^{+0.11}_{-0.02}$ and $+0.22^{+0.08}_{-0.06}$ dex. The consistency of the metallicities derived independently for the two stars is particularly encouraging. We also obtained detailed elemental abundances for the primary component and compared them with published abundance measurements for NGC\,7142 in the membership analysis presented below.

Our results agree very well with the first comprehensive analysis of V375\,Cep by \citetalias{Sandquist2013a}. They obtained masses of $1.288\pm0.017$ and $0.871\pm0.008\,M_\odot$ and radii of $1.623\pm0.006$ and $0.897\pm0.003\,R_\odot$ for the primary and secondary, respectively, all of which closely match our determinations. Their estimate of $T_{\rm eff}=5050\pm180$ K for the secondary, derived from the $(V-I)$ color, is also consistent with our spectroscopic value. For the primary, however, they reported a somewhat higher temperature of $6230\pm50$ K and a lower metallicity of $[{\rm Fe/H}]=+0.09\pm0.02$ dex. In contrast to that study, where the low light contribution of the secondary prevented an independent spectroscopic metallicity determination, spectral disentangling enabled us to measure the atmospheric properties of both components separately. Despite these differences, the overall agreement in the fundamental parameters is very good and supports a consistent physical picture of the system.

The evolutionary analysis provides an additional perspective on the present state and future evolution of V375\,Cep. Assuming coeval formation of the two components, our \texttt{MESA} models yield an initial orbital period of $1.9443\pm0.0001$ days and a current system age of $3.3\pm0.1$ Gyr. This age agrees with the $3.3$--$3.6$ Gyr range inferred by \citetalias{Sandquist2013a} from isochrone fitting, despite the different evolutionary approach adopted here. The models further indicate that the primary will fill its Roche lobe in approximately 1.2 Gyr and initiate mass transfer to the secondary. During the subsequent evolution, the primary is expected to undergo several hydrogen-shell flashes, while the secondary is predicted to reach the TAMS in approximately 3.8 Gyr from the present epoch. These calculations therefore extend the present-day characterization of V375\,Cep by providing a self-consistent evolutionary scenario for the future interaction of the system. Another important yield from the evolution calculations is the indication of helium enrichment in the secondary component by up to 0.038 in mass fraction. Considering that the component of V375\,Cep formed in the same molecular cloud, the helium abundances should be the same with tiny differences. This is an interesting aspect of our findings, but the causes of this dilemma are outside of the scope of this study.

Considering the short orbital period of the system ($P\sim 1.91$ days) and the mass of the secondary component, another plausible and potentially more natural explanation for the radius inflation in the secondary component is magnetic activity and starspot coverage. In close binary systems, tidal synchronization can sustain rapid rotation and enhanced magnetic activity even at relatively advanced ages, as observed in RS CVn systems. Magnetic activity and extensive starspot coverage can inhibit convective energy transport, potentially leading to radius inflation. Although no clear spot-induced modulation is detected in the observed light curves, this does not rule out substantial coverage by uniformly distributed or polar spots. Therefore, the enhanced helium abundance ($\Delta Y = +0.038$) and the substantially reduced mixing-length parameter adopted for the secondary component in our MESA models should be regarded as formal, ad hoc adjustments rather than physically expected properties of a coeval binary system.

\subsection{Fundamental Parameters and Stellar Populations of NGC\,7142}

Our astrometric results for NGC\,7142, including the proper-motion components of $(\mu_{\alpha}\cos\delta,\mu_{\delta})=(-2.685,-1.340)$ mas yr$^{-1}$ and a zero-point-corrected median trigonometric parallax of 0.430 mas, corresponding to an astrometric distance of 2326 pc, are consistent with previous Gaia-based studies \citep{Dias2021, Carrera2022, Hunt2023}. The zero-point-corrected astrometric distance is in particularly close agreement with the distance of $2308^{+7}_{-8}$ pc reported by \citet{Hunt2024}, differing by only 0.8\%. Our independently determined PARSEC--MCMC distance of 2467 pc is approximately 6\% larger than the revised astrometric distance. Since the distance was treated as a free parameter in the MCMC analysis without imposing a parallax-based constraint, the zero-point correction does not directly affect the photometrically derived age, metallicity, distance, or extinction of the cluster.

At the MCMC distance, the core and limiting radii of NGC\,7142 correspond to 2.35 and 17.6 pc, respectively. Our limiting radius is comparable to the tidal radius of $17.75\pm7.49$ pc reported by \citet{Angelo2023}, whereas our core radius is larger than their estimate of $1.65\pm0.21$ pc, possibly reflecting differences in membership selection and density-profile modeling. The extended distribution of faint main-sequence stars reported by \citet{Carraro2013} may also reflect the dynamical evolution of the cluster and/or a centrally enhanced binary population.

The derived age, $\log(t/{\rm yr})=9.52^{+0.08}_{-0.06}$, corresponding to a central value of $\sim3.3^{+0.7}_{-0.4}$ Gyr, is consistent with previous estimates of 3--4 Gyr \citep{CantatGaudin2020, Dias2021, Carbajo-Hijarrubia2024} and the independent constraint from the primary component of V375\,Cep \citepalias{Sandquist2013a}, although \citet{Hunt2023} reported a substantially younger age. Our reddening of $E(B-V)=0.30\pm0.09$ mag also agrees with previous estimates (\citetalias{Sandquist2013a}; \citealp{Straizys2014}). The presence of differential reddening toward NGC\,7142, previously reported by \citet{Crinklaw1991} and \citet{Straizys2014}, is also supported by our reddening map (Figure~\ref{fig:reddening}). Although higher color excesses are concentrated in the northwestern part of the cluster field, relatively few cluster members are located in this region. The median color excess of $E(B-V)=0.309$ mag agrees closely with that derived from isochrone fitting. The revised photometric binary analysis yields a binary fraction of 0.390, slightly lower than the original estimate of 0.438. Our photometric metallicity of $[{\rm Fe/H}]=+0.19^{+0.06}_{-0.07}$ dex is higher than the near-solar spectroscopic estimate of \citet{Carbajo-Hijarrubia2024}, but closer to previous mildly super-solar estimates (\citetalias{Sandquist2013a}; \citealp{Dias2021}).

The eight BSS candidates identified in NGC\,7142 are broadly consistent with the population reported by \citet{Panthi2024}, who identified 10 candidates and detected hot WD companions in six systems, suggesting that binary evolution accounts for at least 60\% of the cluster's BSS population. Similarly, \citet{Cinar2026c} found UV excesses requiring two-component SED fits in 15 of 35 BSS candidates ($\sim$43$\%$) across nine OCs, with hot companions consistent with WDs and pre-ELM WD candidates. These findings highlight the importance of binary evolution, particularly mass transfer, in the formation of BSSs in NGC\,7142 and other OCs.

Seven of the eight BSS candidates lie within $2'.9$ of the cluster center. This central concentration is consistent with mass segregation in dynamically evolved OCs \citep{Cinar2026c}, although its confirmation in NGC\,7142 requires a comparison with the radial distribution of lower-mass members. The importance of binaries is further reflected in the relatively high photometric binary fraction of $f_{\rm b}=0.390\pm0.023$ for $q\geq0.5$, which represents a lower limit to the total binary fraction.

Our Gaia DR3 cross-match confirms the membership of several eclipsing binaries previously identified by \citet{Sandquist2011}. Among these systems, V375\,Cep provides a particularly valuable independent benchmark for constraining the age, chemical composition, and evolutionary status of NGC\,7142 through its accurately determined stellar properties.

\subsection{Membership of V375\,Cep in NGC\,7142}

V375\,Cep lies only $\sim3'.6$ from the adopted center of NGC\,7142, close to the core radius and well within the limiting radius. Its distance of $2307\pm159$ pc is consistent with that of the cluster within their combined uncertainties, while its proper-motion components of $(\mu_{\alpha}\cos\delta,\mu_{\delta})=(-2.732,-1.408)$ mas yr$^{-1}$ are well within the observed proper-motion distribution of the cluster members. Together, these astrometric properties strongly support the cluster membership of V375\,Cep.

The kinematic properties further support this association. The systemic velocity of V375\,Cep, $V_{\gamma}=-49.81\pm0.02$ km s$^{-1}$, differs by only 0.80 km s$^{-1}$ from the mean cluster velocity. Their Galactic space velocities, present-day Galactic positions, and orbital parameters are consistent within the uncertainties. Both objects follow mildly eccentric Galactic orbits with $e=0.08\pm0.01$ and have similar guiding radii, maximum vertical distances, orbital periods, and inferred birth radii. Since the orbital parameters are derived from the same phase-space information, their agreement provides a dynamical consistency check rather than an independent membership criterion.

The astrophysical properties of V375\,Cep provide an additional consistency test. Its age of $3.3\pm0.1$ Gyr and reddening of $E(B-V)=0.352^{+0.003}_{-0.005}$ mag agree with the corresponding cluster values of $\sim3.3^{+0.7}_{-0.4}$ Gyr and $0.30^{+0.09}_{-0.09}$ mag, respectively. The spectroscopic metallicities of the primary and secondary components, $[{\rm Fe/H}]=+0.19^{+0.11}_{-0.02}$ and $+0.22^{+0.08}_{-0.06}$ dex, respectively, are also consistent with the cluster metallicity of $+0.19^{+0.06}_{-0.07}$ dex derived from the MCMC analysis.

\begin{figure}
    \centering
    \includegraphics[width=1\linewidth]{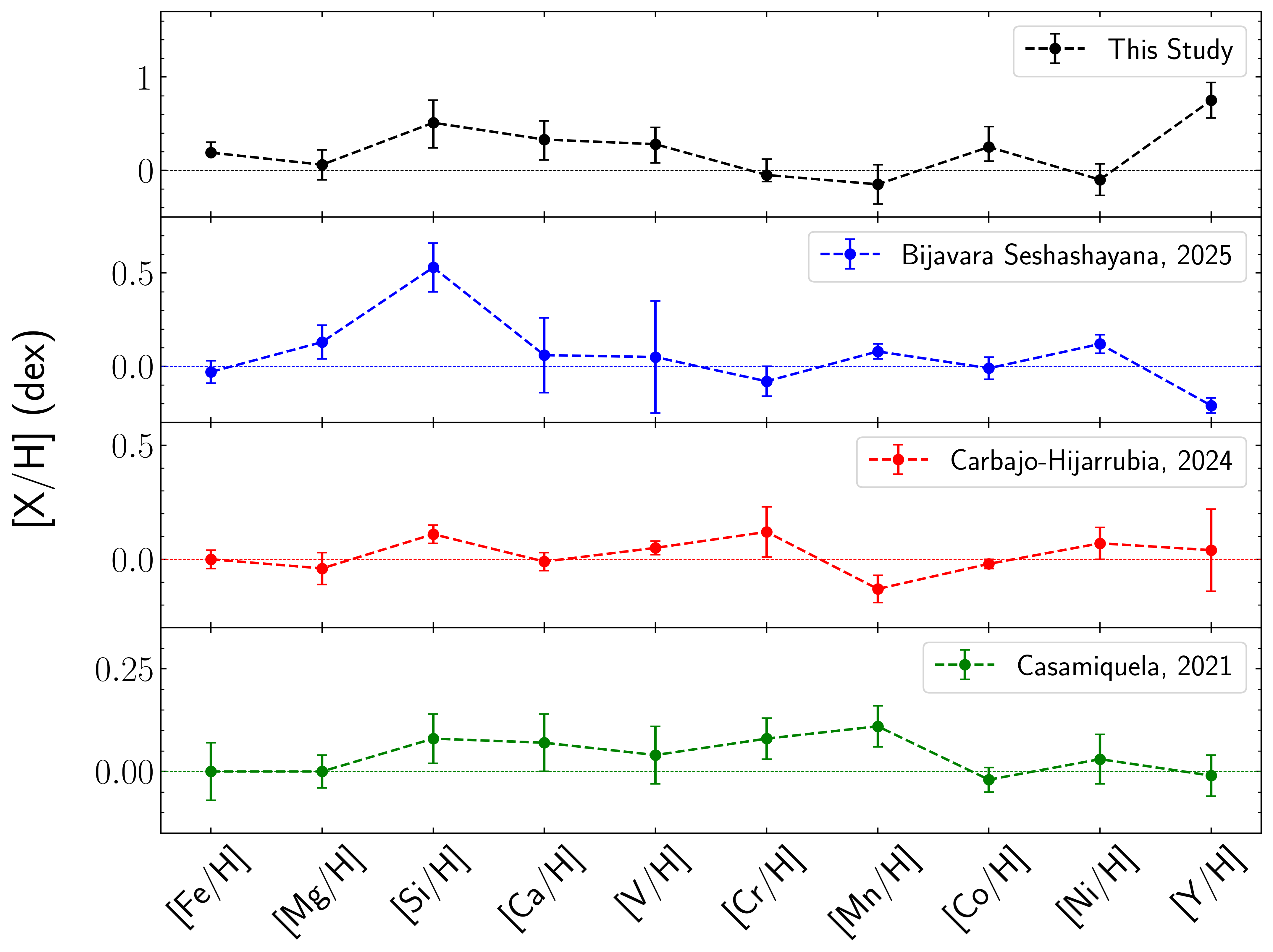}
    \caption{Elemental abundance pattern of the V375\,Cep primary (upper panel), derived using \texttt{SP\_Ace}, compared with the NGC\,7142 abundances reported by \citet{BijavaraSeshashayana2025}, \citet{Carbajo-Hijarrubia2024}, and \citet{Casamiquela2021} (lower three panels, respectively). 10 elements common to all datasets are shown. Error bars indicate abundance uncertainties, and horizontal dotted lines mark the solar abundance level ([X/H]$=0$ dex).}
    \label{fig:abundance_pattern}
\end{figure}

To investigate whether this chemical agreement extends beyond iron, we compared the elemental abundance pattern of the primary component with the cluster abundances reported by \citet{Casamiquela2021}, \citet{Carbajo-Hijarrubia2024}, and \citet{BijavaraSeshashayana2025} (Figure~\ref{fig:abundance_pattern}). The comparison is restricted to the primary because of the lower $S/N$ of the secondary spectrum. The first two studies are based on high-resolution optical spectroscopy of RC members, employing differential line-by-line analysis with \texttt{iSpec} \citep{Blanco-Cuaresma2014} and the OCCASO analysis procedures \citep{Casamiquela2016}, respectively. The third study provides complementary near-infrared abundances of giant members derived using \texttt{PySME} \citep{Wehrhahn2023}, MARCS model atmospheres \citep{Gustafsson2008}, and NLTE corrections for several species. These studies provide complementary abundance scales for evaluating the chemical association of V375\,Cep with NGC\,7142.

The abundance comparison reveals good agreement for Mg and Cr, while the Si and Mn abundances are consistent with individual literature studies. Larger offsets are found for Ca, V, Co, and, to a lesser extent, Ni. The most pronounced discrepancy occurs for Y, with $[{\rm Y/H}]=+0.75\pm0.19$ dex, substantially above the published cluster abundances. These differences should be interpreted with caution because several elemental abundances are based on only a few spectral lines and because our analysis of an F9 V star is compared with those of RC and giant stars using different wavelength ranges and spectroscopic techniques. Whether the enhanced Y abundance reflects systematic effects or a genuine chemical peculiarity remains uncertain.

\section{Conclusion}
In this study, we carried out a comprehensive investigation of the intermediate-age NGC\,7142 and the eclipsing binary V375\,Cep using astrometric, photometric, and spectroscopic data. We determined the structural, fundamental astrophysical, kinematic, and dynamical properties of the cluster and investigated the physical and chemical properties and evolutionary status of the binary components. The combined analysis enabled us to assess the cluster membership of V375\,Cep and provided an independent test of the fundamental astrophysical parameters of NGC\,7142. The main findings of this study are summarized below.

\begin{itemize}

    \item The combined analysis of the RV and multiband LCs of V375\,Cep yielded component masses of $1.294^{+0.020}_{-0.018}$ and $0.873^{+0.015}_{-0.013}\,M_\odot$ and radii of $1.628^{+0.016}_{-0.018}$ and $0.895^{+0.031}_{-0.020}\,R_\odot$, respectively. The analysis confirms that V375\,Cep is a detached EB with a circular orbit and an orbital period of approximately 1.91 days.

    \item The spectra of the two components of V375\,Cep were disentangled and analyzed independently for the first time. The resulting effective temperatures are $6060^{+157}_{-62}$ and $5072^{+197}_{-43}$ K, and the iron abundances are $[{\rm Fe/H}]=+0.19^{+0.11}_{-0.02}$ and $+0.22^{+0.08}_{-0.06}$ dex for the primary and secondary, respectively.

    \item Chemical abundances for 13 elements were determined for the primary component. Although the abundances of several elements agree with published values for NGC\,7142, element-dependent differences remain, with the most pronounced discrepancy found for yttrium.

    \item The \texttt{MESA} evolutionary models yielded a system age of $3.3\pm0.1$ Gyr, consistent with the cluster age. Reproducing the observed physical properties of the secondary required a lower mixing-length parameter and a different helium abundance from that of the primary. Binary evolution calculations predict that the primary will fill its Roche lobe and initiate mass transfer in approximately 1.2 Gyr.

    \item The core and limiting radii of NGC\,7142 were determined to be $3.27\pm0.21$ and $24.51\pm1.39$ arcmin, respectively. The concentration parameter of $C=0.86\pm0.04$ indicates that NGC\,7142 is a moderately concentrated OC.

    \item Applying the \texttt{UPMASK} algorithm to Gaia DR3 data yielded 568 probable cluster members with $P\geq0.50$. The median proper-motion components are $(\mu_{\alpha}\cos\delta,\mu_{\delta})=(-2.685,-1.340)$ mas yr$^{-1}$, and the zero-point-corrected parallax of $0.430\pm0.0105$ mas corresponds to an astrometric distance of $2326\pm57$ pc.

    \item The PARSEC--MCMC analysis yielded an age of $3.3^{+0.7}_{-0.4}$ Gyr, a distance of $2467^{+205}_{-100}$ pc, a metallicity of $[{\rm Fe/H}]=+0.19^{+0.06}_{-0.07}$ dex, and a reddening of $E(B-V)=0.30\pm0.09$ mag, characterizing NGC\,7142 as an intermediate-age, metal-rich OC.

    \item Differential reddening is evident across the cluster field, with enhanced color excesses concentrated primarily in its northwestern region. The median color excess of $E(B-V)=0.309$ mag is in good agreement with that derived from isochrone fitting.

    \item We identified eight BSS candidates and 24 variable stars in NGC\,7142. Seven of the BSS candidates lie within $2'.9$ of the cluster center, suggesting possible mass segregation. The revised photometric binary analysis, incorporating individual reddening and extinction corrections and an updated single-star reference sequence, yielded a binary fraction of $f_{\rm b}=0.390\pm0.023$ for systems with $q\geq0.5$.

    \item The cluster has a systemic radial velocity of $-50.61\pm0.44$ km s$^{-1}$ and a total space velocity relative to the LSR of $27.95\pm3.01$ km s$^{-1}$. Its low orbital eccentricity ($e=0.08\pm0.01$) and modest vertical distance ($Z_{\rm max}=447\pm29$ pc) are consistent with membership in the Galactic thin-disk population.

\end{itemize}

The close agreement between the astrometric, kinematic, orbital, and astrophysical properties of V375\,Cep and NGC\,7142 strongly supports the cluster membership of the binary. Beyond establishing this association, our findings highlight the importance of combining open cluster and eclipsing binary analyses to constrain fundamental stellar and cluster properties and to test stellar evolutionary models. V375\,Cep thus provides a valuable benchmark for investigating stellar evolution in a well-characterized, intermediate-age, metal-rich open cluster.
\section*{Acknowledgments}
We thank the anonymous referee for their insightful and constructive suggestions that significantly improved the paper. This research has made use of the Astrophysics Data System, funded by NASA under Cooperative Agreement 80NSSC25M7105. The VizieR and Simbad databases at CDS, Strasbourg, France were invaluable for the project as were data from the European Space Agency (ESA) mission \emph{Gaia}\footnote{https://www.cosmos.esa.int/gaia}, processed by the \emph{Gaia} Data Processing and Analysis Consortium (DPAC)\footnote{https://www.cosmos.esa.int/web/gaia/dpac/consortium}. Funding for DPAC has been provided by national institutions, in particular, the institutions participating in the \emph{Gaia} Multilateral Agreement. This publication makes use of data products from the Two Micron All Sky Survey, which is a joint project of the University of Massachusetts and the Infrared Processing and Analysis Center/California Institute of Technology, funded by the National Aeronautics and Space Administration and the National Science Foundation. This publication makes use of data products from the Wide-field Infrared Survey Explorer, which is a joint project of the University of California, Los Angeles, and the Jet Propulsion Laboratory/California Institute of Technology, funded by the National Aeronautics and Space Administration. The numerical calculations reported in this paper were fully/partially performed at T\"{U}B{\.I}TAK ULAKB{\.I}M, High Performance and Grid Computing Center (TRUBA resources). This paper includes data collected with the TESS mission, obtained from the MAST data archive at the Space Telescope Science Institute (STScI). Funding for the TESS mission is provided by the NASA Explorer Program. STScI is operated by the Association of Universities for Research in Astronomy, Inc., under NASA contract NAS 5–26555. The data described here may be obtained from the MAST archive at \dataset[doi:10.17909/t9-es7m-vw14]{https://dx.doi.org/10.17909/t9-es7m-vw14}. This research made use of Lightkurve, a Python package for Kepler and TESS data analysis \citep{lk}.

\software{
\texttt{Astropy} \citep{astro1,astro2,astro3},
\texttt{Astroquery} \citep{Astroquery},
\texttt{ATLAS9} \citep{Kurucz1979,Castelli2003}, 
\texttt{corner} \citep{corner}, 
\texttt{galpy} \citep{Bovy2015}, 
\texttt{IRAF} \citep{Tody1986, Tody1993},
\texttt{lightkurve} \citep{lk},
\texttt{Matplotlib} \citep{matplotlib}, 
\texttt{MESA} \citep{Paxton2011, Paxton2013, Paxton2015, Paxton2018, Paxton2019, Jermyn2023},
\texttt{MESA SDK} \citep{SDK},
\texttt{MWPotential2014} \citep{Bovy2015},
\texttt{NumPy} \citep{numpy}, 
\texttt{PHOEBE} \citep{phoebe2_2016, phoebe2_2018, phoebe2_2020, phoebe2_2020b}, 
\texttt{SciPy} \citep{scipy},
\texttt{SP\_Ace} \citep{space1,space2}, and
\texttt{SPECTRUM} \citep{Gray1994}.
} 

\appendix
\renewcommand{\thefigure}{A\arabic{figure}}
\setcounter{figure}{0}

\section{TESS LCs}\label{AppA}

\begin{figure}[h]
    \centering
    \includegraphics[width=0.65\linewidth]{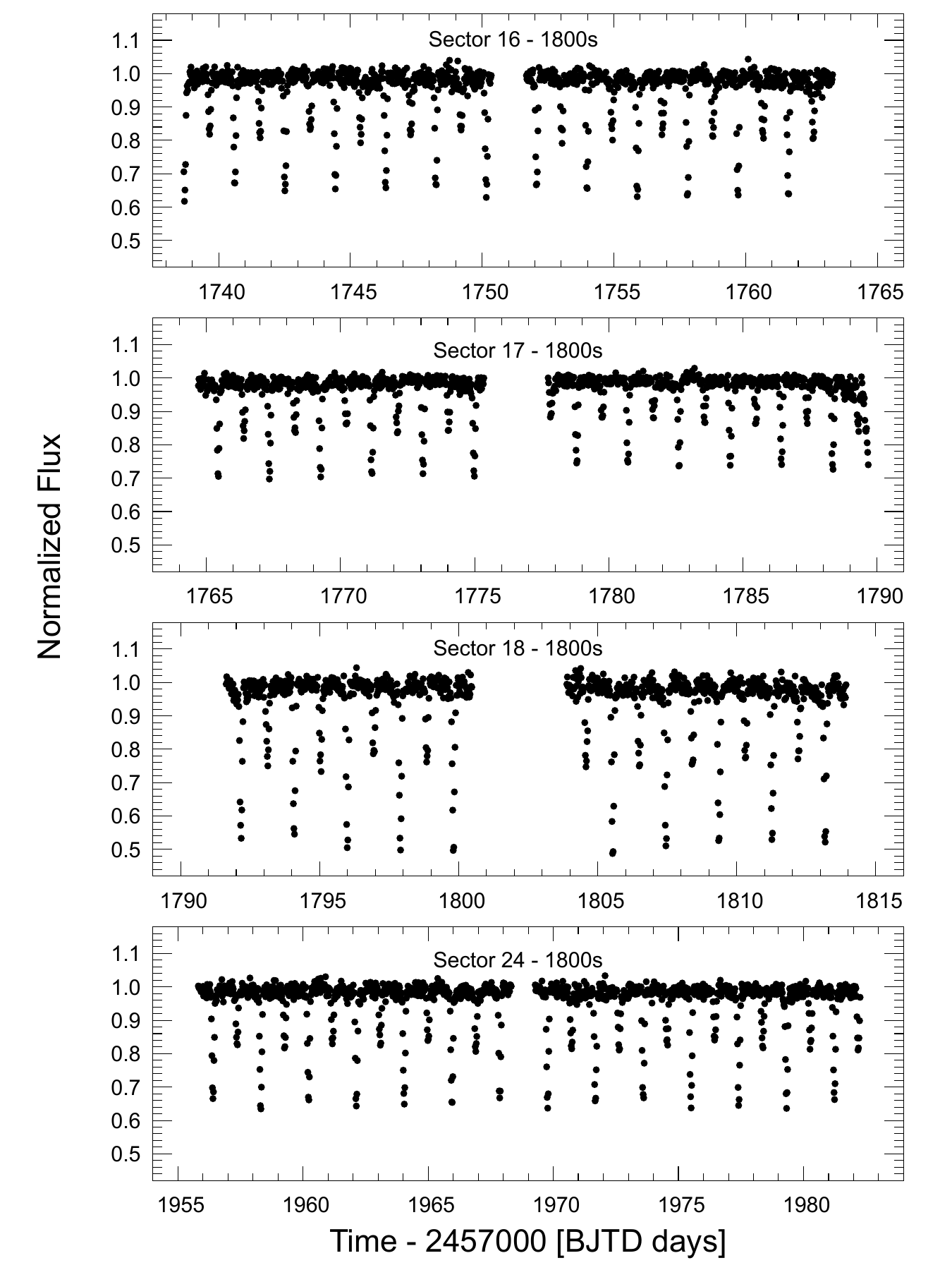}
    \caption{TESS LCs of V375\,Cep obtained in four sectors (16, 17, 18, and 24), with the exposure time of 1800\,s, from top to bottom, respectively. Only data points passing the \texttt{quality\_mask='hard'} criterion are shown. The TESS data exhibit noticeable variations in amplitudes between different sectors and cadences, particularly on eclipse phases, suggesting the presence of systematic effects, or, more likely, contamination from the nearby resources.}
    \label{fig:TESS}
\end{figure}

Figure~\ref{fig:TESS} shows the TESS data of V375\,Cep obtained in four sectors (more details are given in the corresponding caption).

\section{Radial Velocity Determination}\label{AppB}

The systemic radial velocity of NGC 7142 was derived from stars identified as probable cluster members in our astrometric analysis. We considered sources with membership probabilities of $P \geq 0.5$ and selected those for which radial velocity measurements are available in Gaia DR3 \citep{Gaia2023}. This resulted in a final sample of 43 stars, which was used to estimate the mean radial velocity of the cluster. The photometric, astrometric, and radial velocity information for these stars is given in Table~\ref{tab:RV_info}.

The cluster radial velocity ($V_{\gamma}$) was obtained from an uncertainty-weighted mean of individual stellar measurements ($V_{\rm R}$), following the approach commonly adopted in OC kinematic studies \citep{Soubiran2018, Carrera2022}. For the $N=43$ stars, we calculated

\begin{equation}
\langle V_{\gamma}\rangle =
\frac{\sum_{i=1}^{N} w_i V_{{\rm R},i}}
{\sum_{i=1}^{N} w_i},
\end{equation}
where $V_{{\rm R},i}$ is the radial velocity of the $i^{\rm th}$ star and the corresponding weight is defined as

\begin{equation}
w_i = \frac{1}{\sigma_{V_{{\rm R},i}}^{2}}.
\end{equation}
Here, $\sigma_{V_{{\rm R},i}}$ denotes the uncertainty associated with the individual radial velocity of Gaia DR3. Consequently, radial velocities with smaller uncertainties receive greater weight in determining the cluster systemic velocity. The radial velocity dispersion of the sample was estimated from the weighted scatter of the stellar velocities around the mean,

\begin{equation}
\sigma_{w} =
\sqrt{
\frac{\sum_i w_i}
{\left(\sum_i w_i\right)^2-\sum_i w_i^2}
\sum_i w_i
\left(
V_{{\rm R},i}-\langle V_{\gamma}\rangle
\right)^2
}.
\end{equation}
The resulting weighted standard deviation of the radial velocity distribution is 2.95 km s$^{-1}$. The uncertainty in the systemic velocity was evaluated by taking into account both the uncertainties of the individual measurements and the observed scatter in the radial velocity distribution. For this purpose, the formal uncertainty of the weighted mean, $(\sum_i w_i)^{-1/2}$, was scaled by the square root of the reduced chi-square to account for the excess scatter:

\begin{equation}
\sigma_{V_{\gamma}} =
\sqrt{
\frac{
\sum_i w_i
\left(
V_{{\rm R},i}-\langle V_{\gamma}\rangle
\right)^2
}{
(N-1)\sum_i w_i
}
}.
\label{eq:rv_uncertainty}
\end{equation}

The resulting systemic radial velocity of NGC 7142 is $\langle V_{\gamma}\rangle=-50.61\pm0.44~{\rm km\,s^{-1}}$. This value was adopted as the line-of-sight velocity component in the subsequent calculation of the Galactic space velocities and orbital parameters of NGC 7142. The 43 stars included in the radial velocity analysis, together with their equatorial coordinates, $G$-band magnitudes, membership probabilities, Gaia DR3 radial velocities and associated uncertainties, and \texttt{RUWE} values, are listed in Table~\ref{tab:RV_info}.

\begin{table*}
\footnotesize
\centering
\caption{Radial velocity measurements of stars with membership probabilities greater than $P=0.50$ used to determine the systemic velocity of NGC\,7142. Columns list the identification number (ID), equatorial coordinates ($\alpha$, $\delta$), $G$-band magnitude, membership probability ($P$), individual radial velocity ($V_{\rm R}$) and its uncertainty, and \texttt{RUWE} value.}
\label{tab:RV_info}

\begin{tabular}{c c c c c c c}
\hline\hline
ID & $\alpha_{\rm J2000}$ & $\delta_{\rm J2000}$  & 
$G$ (mag) & $P$ & $V_{\rm R}$ (km s$^{-1}$) & \texttt{RUWE}\\
\hline

01 & 21:45:13.49 & +65:47:37.3 & 14.56831 & 0.999 & $-51.99 \pm 5.38$  & 0.986 \\
02 & 21:45:11.28 & +65:47:48.2 & 14.90721 & 0.999 & $-56.95 \pm 4.64$  & 1.018 \\
03 & 21:45:00.74 & +65:45:56.5 & 12.95587 & 0.999 & $-48.84 \pm 0.97$  & 1.175 \\
04 & 21:45:20.98 & +65:47:40.2 & 12.18131 & 0.999 & $-49.34 \pm 0.38$  & 0.990 \\
05 & 21:45:02.54 & +65:45:40.1 & 11.26163 & 0.999 & $-49.71 \pm 0.25$  & 0.976 \\
06 & 21:45:06.38 & +65:48:25.3 & 14.57110 & 0.999 & $-46.13 \pm 3.28$  & 1.032 \\
07 & 21:45:29.47 & +65:46:29.0 & 12.87393 & 0.999 & $-49.57 \pm 0.41$  & 1.294 \\
08 & 21:45:32.95 & +65:47:31.1 & 13.30671 & 0.999 & $-51.22 \pm 1.32$  & 1.213 \\
09 & 21:45:01.82 & +65:49:28.6 & 12.95042 & 0.999 & $-50.54 \pm 0.45$  & 1.262 \\
10 & 21:45:28.03 & +65:45:06.4 & 13.68287 & 0.986 & $-49.59 \pm 1.23$  & 1.180 \\
11 & 21:44:43.82 & +65:46:42.6 & 13.55231 & 0.999 & $-51.02 \pm 1.01$  & 1.099 \\
12 & 21:45:12.98 & +65:49:39.3 & 13.65914 & 0.999 & $-48.87 \pm 1.27$  & 1.196 \\
13 & 21:44:38.81 & +65:46:38.2 & 13.46186 & 0.986 & $-49.06 \pm 0.90$  & 1.018 \\
14 & 21:45:35.66 & +65:44:59.1 & 12.46086 & 0.999 & $-49.77 \pm 0.36$  & 1.087 \\
15 & 21:45:24.19 & +65:49:56.8 & 14.78535 & 0.999 & $-53.73 \pm 12.73$ & 0.982 \\
16 & 21:44:45.00 & +65:49:14.4 & 12.07743 & 0.999 & $-50.06 \pm 0.24$  & 0.989 \\
17 & 21:45:41.76 & +65:45:45.0 & 14.72581 & 0.999 & $-53.62 \pm 2.76$  & 1.033 \\
18 & 21:45:46.08 & +65:46:59.0 & 14.73467 & 0.999 & $-43.94 \pm 9.62$  & 1.102 \\
19 & 21:44:33.84 & +65:47:42.9 & 14.42003 & 0.999 & $-50.09 \pm 2.28$  & 1.033 \\
20 & 21:45:40.51 & +65:44:56.1 & 12.09403 & 0.999 & $-51.26 \pm 0.30$  & 1.005 \\
21 & 21:45:17.40 & +65:50:50.5 & 12.46972 & 0.979 & $-51.19 \pm 0.27$  & 1.139 \\
22 & 21:45:42.31 & +65:49:37.2 & 14.80467 & 0.999 & $-54.49 \pm 4.67$  & 0.963 \\
23 & 21:45:10.01 & +65:51:16.6 & 12.00682 & 0.999 & $-50.73 \pm 0.18$  & 1.060 \\
24 & 21:45:46.61 & +65:49:19.6 & 14.91793 & 0.999 & $-49.30 \pm 3.27$  & 0.968 \\
25 & 21:44:18.96 & +65:47:10.8 & 14.98429 & 0.999 & $-48.39 \pm 3.25$  & 1.026 \\
26 & 21:46:03.05 & +65:47:25.6 & 15.20077 & 0.999 & $-41.67 \pm 5.69$  & 1.014 \\
27 & 21:45:57.02 & +65:44:10.5 & 13.16549 & 0.999 & $-49.39 \pm 0.86$  & 0.977 \\
28 & 21:44:37.20 & +65:53:17.2 & 13.37597 & 0.999 & $-50.03 \pm 0.70$  & 1.024 \\
29 & 21:46:24.12 & +65:48:04.5 & 13.16580 & 0.999 & $-50.42 \pm 0.64$  & 0.991 \\
30 & 21:46:24.12 & +65:45:09.8 & 13.32821 & 0.761 & $-70.87 \pm 0.61$  & 1.219 \\
31 & 21:45:48.07 & +65:54:05.7 & 15.15189 & 0.998 & $-52.61 \pm 5.21$  & 1.166 \\
32 & 21:46:16.08 & +65:52:41.6 & 13.98186 & 0.998 & $-50.71 \pm 1.41$  & 0.892 \\
33 & 21:46:29.90 & +65:43:25.4 & 13.20397 & 0.866 & $-48.69 \pm 0.93$  & 1.284 \\
34 & 21:44:22.25 & +65:54:53.4 & 13.64399 & 0.998 & $-50.95 \pm 0.99$  & 1.015 \\
35 & 21:46:40.30 & +65:47:36.2 & 14.53924 & 0.999 & $-50.95 \pm 2.50$  & 1.071 \\
36 & 21:45:29.95 & +65:56:10.3 & 14.60282 & 0.998 & $-48.94 \pm 2.28$  & 1.008 \\
37 & 21:43:48.29 & +65:51:35.5 & 13.83952 & 0.998 & $-61.07 \pm 10.75$ & 1.038 \\
38 & 21:46:49.32 & +65:46:09.5 & 11.70868 & 0.997 & $-49.93 \pm 0.21$  & 0.901 \\
39 & 21:43:37.73 & +65:51:54.2 & 14.88316 & 0.998 & $-51.60 \pm 3.58$  & 0.995 \\
40 & 21:42:48.91 & +65:48:49.3 & 14.15894 & 0.997 & $-49.70 \pm 2.66$  & 1.073 \\
41 & 21:44:15.29 & +66:01:17.6 & 14.19334 & 0.994 & $-48.29 \pm 1.43$  & 1.091 \\
42 & 21:46:18.98 & +65:28:26.8 & 14.34139 & 0.742 & $-37.56 \pm 2.66$  & 1.072 \\
43 & 21:49:11.86 & +65:49:10.6 & 13.15069 & 0.950 & $-50.58 \pm 1.16$  & 0.978 \\

\hline
\end{tabular}
\end{table*}

\section{Blue/Yellow Stragglers and Variable Stars in NGC 7142}
\label{AppC}

Table~\ref{tab:straggler_variable} presents the catalogue of blue straggler stars (BSSs), probable blue straggler stars (pBSs), yellow straggler stars (YSSs), and variable stars associated with
NGC 7142. For each source, the J2000 equatorial coordinates, Gaia $G$-band magnitude, cluster membership probability ($P$), stellar classification, Gaia source ID, and reference are provided. The variable star classifications include rotational variables (RS), eclipsing binaries (ECL), and eclipsing contact or near-contact binaries (EW). The catalogue combines straggler star candidates reported in previous studies with variable stars identified from the Gaia DR3 variability classifications, restricted to sources satisfying the membership criteria adopted in this work. The reference codes used in Table~\ref{tab:straggler_variable} correspond to (1) \citet{Jadhav2021}, (2) \citet{Rain2021}, (3) \citet{Chan2022}, (4) \citet{Distefano2023}, and (5) \citet{Sandquist2011}.

\begin{table*}[t]
\centering
\caption{Catalog of blue stragglers, probable blue stragglers, yellow stragglers, and variable-star candidates identified in the field of NGC 7142. Coordinates are given for epoch J2000.0. Here, $G$ is the Gaia $G$-band magnitude, $G_{\rm BP}-G_{\rm RP}$ is the color index, \texttt{RUWE} is the renormalized unit weight error, and $P$ is the cluster membership probability. The variability classifications are listed in the Type column, and the reference codes are defined in Appendix~\ref{AppC}.} \label{tab:straggler_variable}

\footnotesize
\setlength{\tabcolsep}{3.8pt}
\renewcommand{\arraystretch}{1.08}
\label{Table:Variables}
\begin{tabular}{cccccccccc}
\hline
Order & Gaia source ID & $\alpha$ & $\delta$ & $G$ & $G_{\rm BP}-G_{\rm RP}$ & \texttt{RUWE} & $P$ & Type & Ref. \\
      &                & (hh:mm:ss.ss) & (dd:mm:ss.ss) & (mag) & (mag) & & & & \\
\hline
01 & 2217942281554373760 & 21:45:18.58 & +65:46:38.57 & 14.841 & 0.936 & 1.049 & 0.999 & BSS & 1,2,4 \\
02 & 2217942586493241728 & 21:44:52.46 & +65:46:18.41 & 14.387 & 0.596 & 1.241 & 0.999 & BSS & 1,2   \\
03 & 2217942590791993984 & 21:44:51.96 & +65:46:21.65 & 14.115 & 0.652 & 1.172 & 0.961 & BSS & 1,2   \\
04 & 2217942865669886592 & 21:44:43.70 & +65:47:20.18 & 14.735 & 0.830 & 1.067 & 0.996 & BSS & 1,2   \\
05 & 2217943037468573184 & 21:44:45.10 & +65:48:22.75 & 14.503 & 0.659 & 1.148 & 0.915 & BSS & 1,2   \\
06 & 2217989766712690432 & 21:43:48.26 & +65:51:35.50 & 13.840 & 1.003 & 1.038 & 0.998 & BSS & 1,2,4 \\
07 & 2217992721650549504 & 21:43:44.21 & +65:52:32.77 & 14.935 & 0.993 & 1.002 & 0.998 & BSS & 1,2   \\
08 & 2217941491280410496 & 21:45:11.42 & +65:43:14.12 & 15.716 & 1.078 & 1.063 & 0.985 & pBS & 1     \\
09 & 2217941800518022144 & 21:44:53.04 & +65:44:50.03 & 14.967 & 1.014 & 0.995 & 0.999 & pBS & 1,2   \\
10 & 2217942384633581056 & 21:45:23.42 & +65:48:15.48 & 14.390 & 1.002 & 1.096 & 0.999 & pBS & 1,2,4 \\
11 & 2217943209267285248 & 21:45:15.14 & +65:49:24.28 & 15.163 & 1.028 & 0.969 & 0.999 & pBS & 1,2,4,5 \\
12 & 2217942350273835776 & 21:45:13.49 & +65:47:37.32 & 14.568 & 1.271 & 0.986 & 0.999 & YSS & 2     \\
13 & 2217942350273840512 & 21:45:12.79 & +65:47:02.87 & 15.193 & 1.535 & 1.017 & 0.999 & RS~CVn  & 4 \\
14 & 2217941869237506944 & 21:45:03.46 & +65:45:19.15 & 16.510 & 1.352 & 0.983 & 0.995 & RS~CVn  & 4 \\
15 & 2217942109755693824 & 21:45:30.53 & +65:46:43.32 & 17.021 & 1.376 & 1.016 & 0.998 & ECL/EW & 3,4     \\
16 & 2217941731798083968*& 21:44:54.74 & +65:43:55.27 & 15.828 & 1.216 & 1.007 & 0.999 & ECL & 4,5   \\
17 & 2217939017380240768 & 21:45:40.70 & +65:44:58.13 & 16.235 & 1.475 & 1.266 & 0.999 & ECL & 4     \\
18 & 2217990179029581056 & 21:44:17.90 & +65:50:04.92 & 17.501 & 1.407 & 1.034 & 0.999 & ECL & 4,5   \\
19 & 2217945885027066752 & 21:47:18.58 & +65:49:01.70 & 18.487 & 1.771 & 0.979 & 0.989 & ECL & 4     \\
20 & 2217943209267285248 & 21:45:15.16 & +65:49:24.30 & 15.163 & 1.028 & 0.969 & 0.999 & ECL/EW  & 5 \\
21 & 2217942109755693440 & 21:45:30.03 & +65:46:42.30 & 15.376 & 1.560 & 1.022 & 0.999 & ECL/EW  & 5 \\
22 & 2217941663079090304 & 21:45:10.77 & +65:44:41.30 & 15.633 & 1.231 & 1.120 & 0.999 & ECL/EW  & 5 \\
23 & 2217941422560867072 & 21:44:28.44 & +65:46:36.60 & 17.322 & 1.468 & 1.041 & 0.994 & ECL/EW  & 5 \\
24 & 2217990694421552256 & 21:44:55.46 & +65:52:59.00 & 18.013 & 1.470 & 1.033 & 0.984 & ECL/EW? & 5 \\
\hline
\end{tabular}\\
(*): V375\,Cep, (1) \citet{Jadhav2021}, (2) \citet{Rain2021}, (3) \citet{Chan2022}, (4) \citet{Distefano2023} and (5) \citet{Sandquist2011}
\end{table*}

\section{The SED Data}\label{SED_data}

Table~\ref{tab:SED_data} presents the weighted passband-mean flux densities used in the SED analysis in this study and references therein.

\begin{table*}[htbp!]
\scriptsize
\centering
\caption{Inverse-variance weighted passband-mean flux densities used in the SED analysis of V375 Cep. Errors are the larger of the propagated effective measurement uncertainties and the standard error from the within-band scatter. The adopted fractional error floor is also retained for each mean during fitting. $N$ counts contributing raw entries, not necessarily independent observations.}

\begin{tabular}{ccccccc}
\hline
No & Wavelength & Mean flux & Error & Bandpass & $N$ & Reference \\
 & ($\mu$m) & (Jy) & (Jy) & & & \\
\hline
1 & 0.4363 & 0.0006 & $3.235\times 10^{-5}$ & Cousins:B & 1 & \cite{Gaia2022yCat.1360....0G} \\
2 & 0.4445 & 0.0007 & $3.475\times 10^{-5}$ & Johnson:B & 2 & \cite{Lasker2021yCat.1353....0L, Paegert2022yCat.4039....0P} \\
3 & 0.4683 & 0.0005 & 0.0002 & POSS-II:J & 1 & \cite{Lasker2021yCat.1353....0L} \\
4 & 0.4726 & 0.0010 & $4.900\times 10^{-5}$ & Palomar/ZTF:g & 1 & \cite{Chen2020yCat..22490018C} \\
5 & 0.4776 & 0.0009 & $4.620\times 10^{-5}$ & PAN-STARRS/PS1:g & 1 & \cite{Magnier2025yCat.2389....0M} \\
6 & 0.4823 & 0.0009 & $4.255\times 10^{-5}$ & SDSS:g & 1 & \cite{Gaia2022yCat.1360....0G} \\
7 & 0.5039 & 0.0010 & $5.050\times 10^{-5}$ & GAIA/GAIA3:Gbp & 1 & \cite{Gaia2022yCat.1355....0G} \\
8 & 0.5050 & 0.0010 & $4.940\times 10^{-5}$ & GAIA/GAIA2:Gbp & 1 & \cite{Bouma2020yCat..22450013B} \\
9 & 0.5434 & 0.0012 & $3.406\times 10^{-5}$ & XMM-OT:V & 3 & \cite{Page2019yCat.2356....0P, Page2021yCat.2370....0P, Page2023yCat.2378....0P} \\
10 & 0.5473 & 0.0013 & $6.350\times 10^{-5}$ & Cousins:V & 1 & \cite{Gaia2022yCat.1360....0G} \\
11 & 0.5541 & 0.0013 & $4.434\times 10^{-5}$ & Johnson:V & 2 & \cite{Paegert2022yCat.4039....0P, Sun2020yCat..51590246S} \\
12 & 0.5826 & 0.0015 & $7.550\times 10^{-5}$ & GAIA/GAIA3:G & 1 & \cite{Gaia2022yCat.1355....0G} \\
13 & 0.6130 & 0.0017 & $8.400\times 10^{-5}$ & PAN-STARRS/PS1:r & 1 & \cite{Magnier2025yCat.2389....0M} \\
14 & 0.6251 & 0.0017 & $8.350\times 10^{-5}$ & SDSS:r & 1 & \cite{Gaia2022yCat.1360....0G} \\
15 & 0.6344 & 0.0015 & $7.350\times 10^{-5}$ & Palomar/ZTF:r & 1 & \cite{Chen2020yCat..22490018C} \\
16 & 0.6404 & 0.0014 & 0.0006 & POSS-II:F & 1 & \cite{Lasker2021yCat.1353....0L} \\
17 & 0.6473 & 0.0018 & $8.750\times 10^{-5}$ & Cousins:R & 1 & \cite{Gaia2022yCat.1360....0G} \\
18 & 0.7485 & 0.0022 & 0.0001 & PAN-STARRS/PS1:i & 1 & \cite{Magnier2025yCat.2389....0M} \\
19 & 0.7626 & 0.0022 & 0.0001 & GAIA/GAIA3:Grp & 1 & \cite{Gaia2022yCat.1355....0G} \\
20 & 0.7640 & 0.0023 & 0.0001 & SDSS:i & 1 & \cite{Gaia2022yCat.1360....0G} \\
21 & 0.7730 & 0.0022 & 0.0001 & GAIA/GAIA2:Grp & 1 & \cite{Bouma2020yCat..22450013B} \\
22 & 0.7842 & 0.0029 & 0.0012 & POSS-II:i & 1 & \cite{Lasker2021yCat.1353....0L} \\
23 & 0.7891 & 0.0024 & 0.0001 & Cousins:I & 1 & \cite{Gaia2022yCat.1360....0G} \\
24 & 0.8658 & 0.0026 & 0.0001 & PAN-STARRS/PS1:z & 1 & \cite{Magnier2025yCat.2389....0M} \\
25 & 0.8786 & 0.0022 & 0.0001 & Johnson:I & 1 & \cite{Sun2020yCat..51590246S} \\
26 & 1.2399 & 0.0029 & $5.537\times 10^{-5}$ & 2MASS:J & 7 & [1], [2], [3], [4], [5], [6], [7] \\
27 & 1.2509 & 0.0030 & $7.448\times 10^{-5}$ & Johnson:J & 4 & \cite{Skrutskie2003yCat.7233....0S, Paegert2022yCat.4039....0P, Dias2021yCat..74785184D} \\
28 & 1.6311 & 0.0029 & $7.280\times 10^{-5}$ & Johnson:H & 4 & \cite{Skrutskie2003yCat.7233....0S, Paegert2022yCat.4039....0P, Dias2021yCat..74785184D} \\
29 & 1.6506 & 0.0030 & $5.575\times 10^{-5}$ & 2MASS:H & 7 & [1], [2], [3], [4], [5], [6], [7] \\
30 & 2.1915 & 0.0020 & $6.550\times 10^{-5}$ & Johnson:K & 3 & \cite{Skrutskie2003yCat.7233....0S, Dias2021yCat..74785184D} \\
31 & 3.3523 & 0.0009 & $2.693\times 10^{-5}$ & WISE:W1 & 3 & [4], [5], \cite{Paegert2022yCat.4039....0P} \\
\hline
\end{tabular}

\par\smallskip
\begin{minipage}{18cm}
[1] \cite{Ishihara2010yCat.2297....0I}; [2] \cite{Roeser2010yCat.1317....0R}; [3] \cite{Zacharias2012yCat.1322....0Z}; [4] \cite{Cutri2014yCat.2328....0C}; [5] \cite{Jayasinghe2020yCat.2366....0J}; [6] \cite{Dias2014yCat..35640079D}; [7] \cite{Sampedro2017yCat..74703937S}\par
\label{tab:SED_data}
\end{minipage}
\end{table*}

\section{\texttt{MESA} Evolution Tracks for the secondary component of V375\,Cep}\label{MESA_Y}

\begin{figure}[h]
    \centering
    \includegraphics[width=0.32\linewidth]{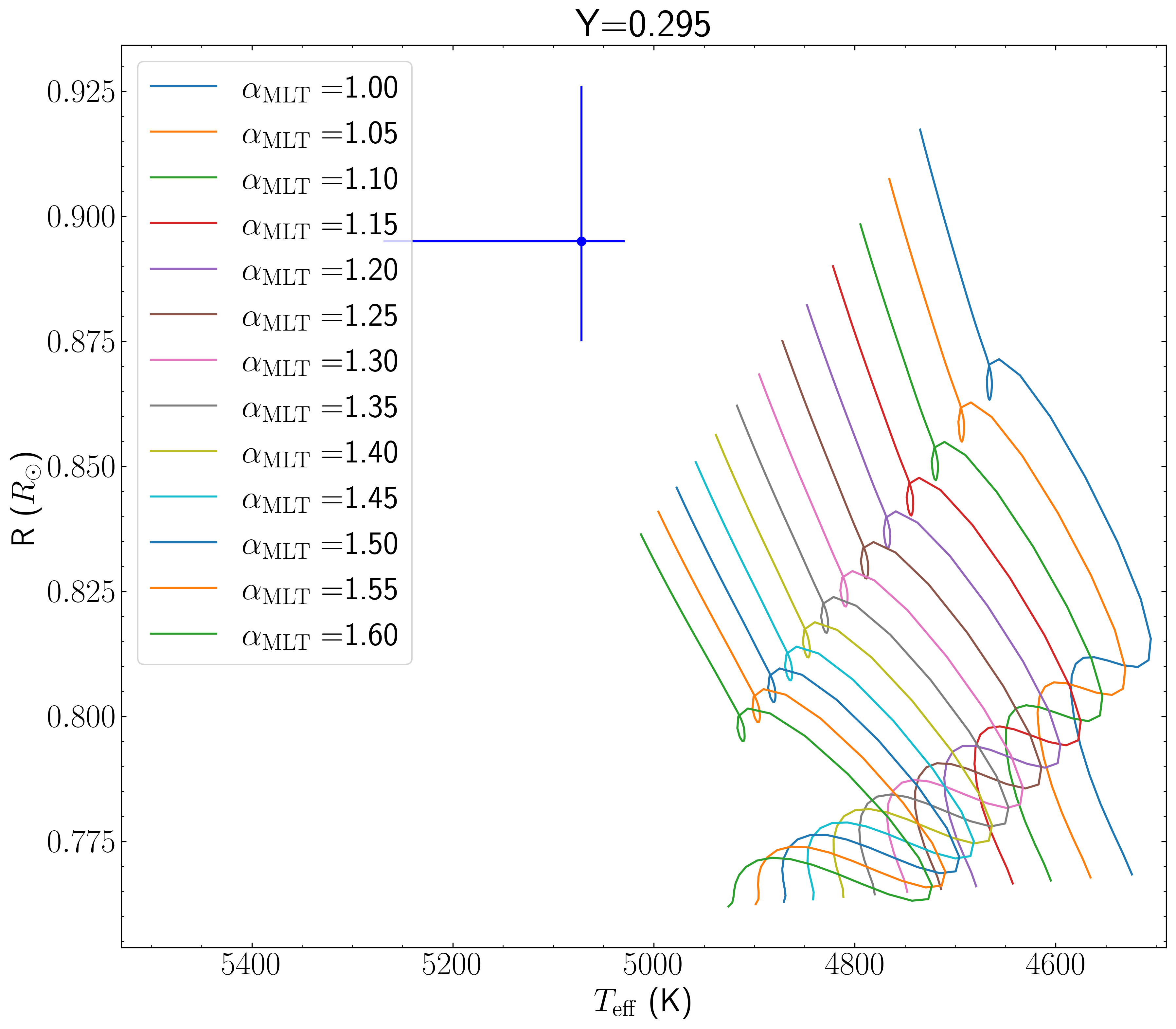}
    \includegraphics[width=0.32\linewidth]{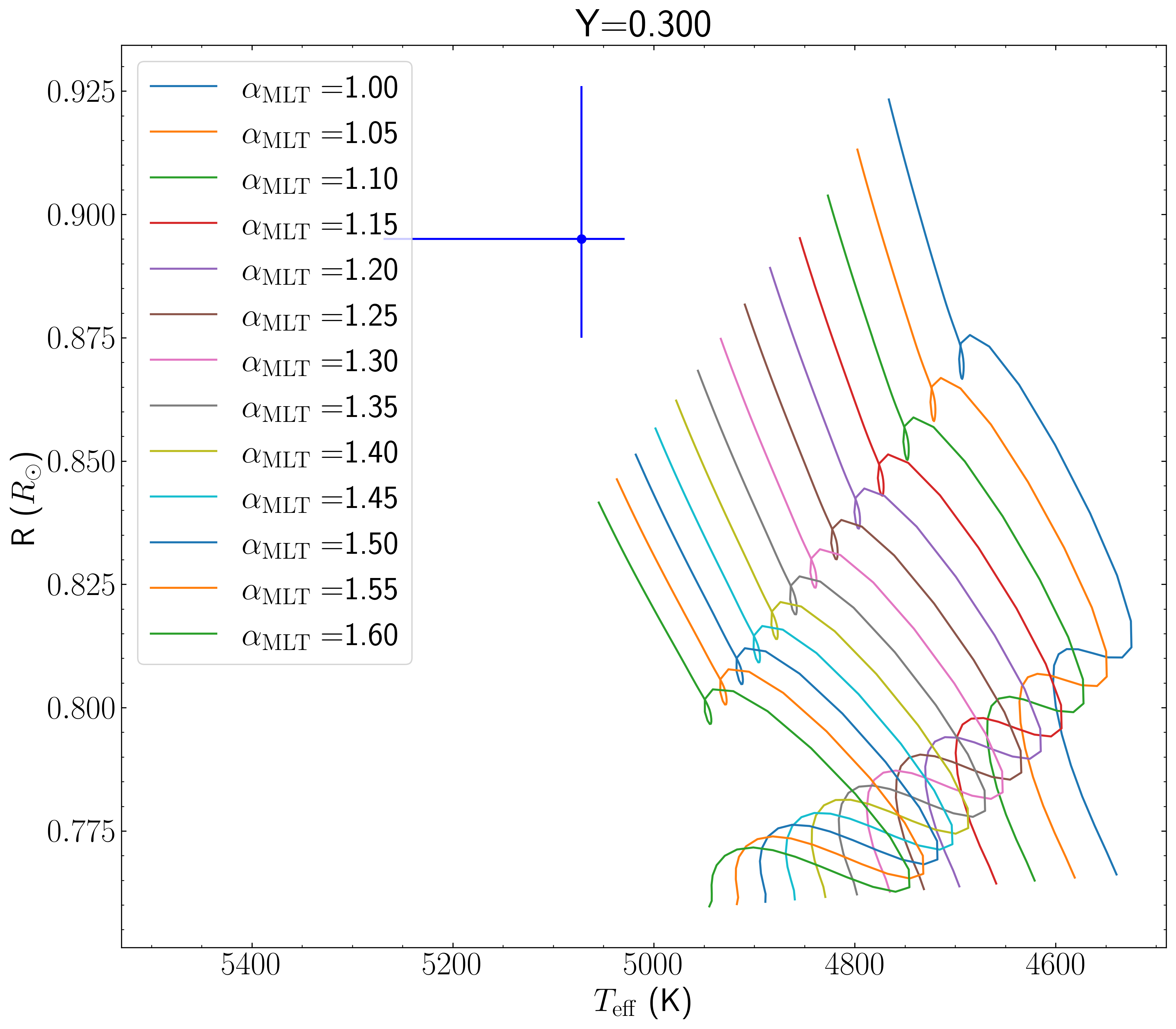}
    \includegraphics[width=0.32\linewidth]{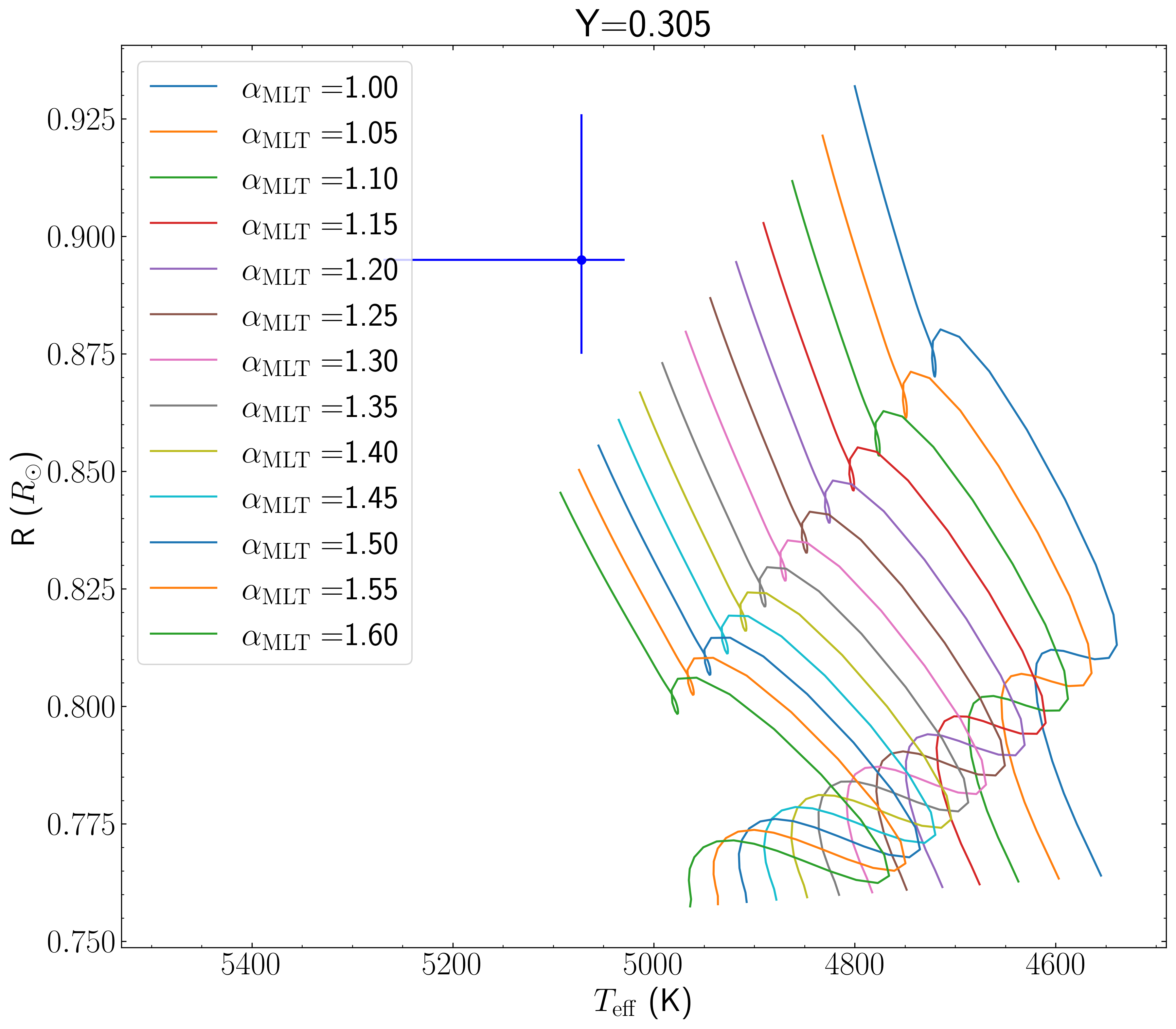}
    \includegraphics[width=0.32\linewidth]{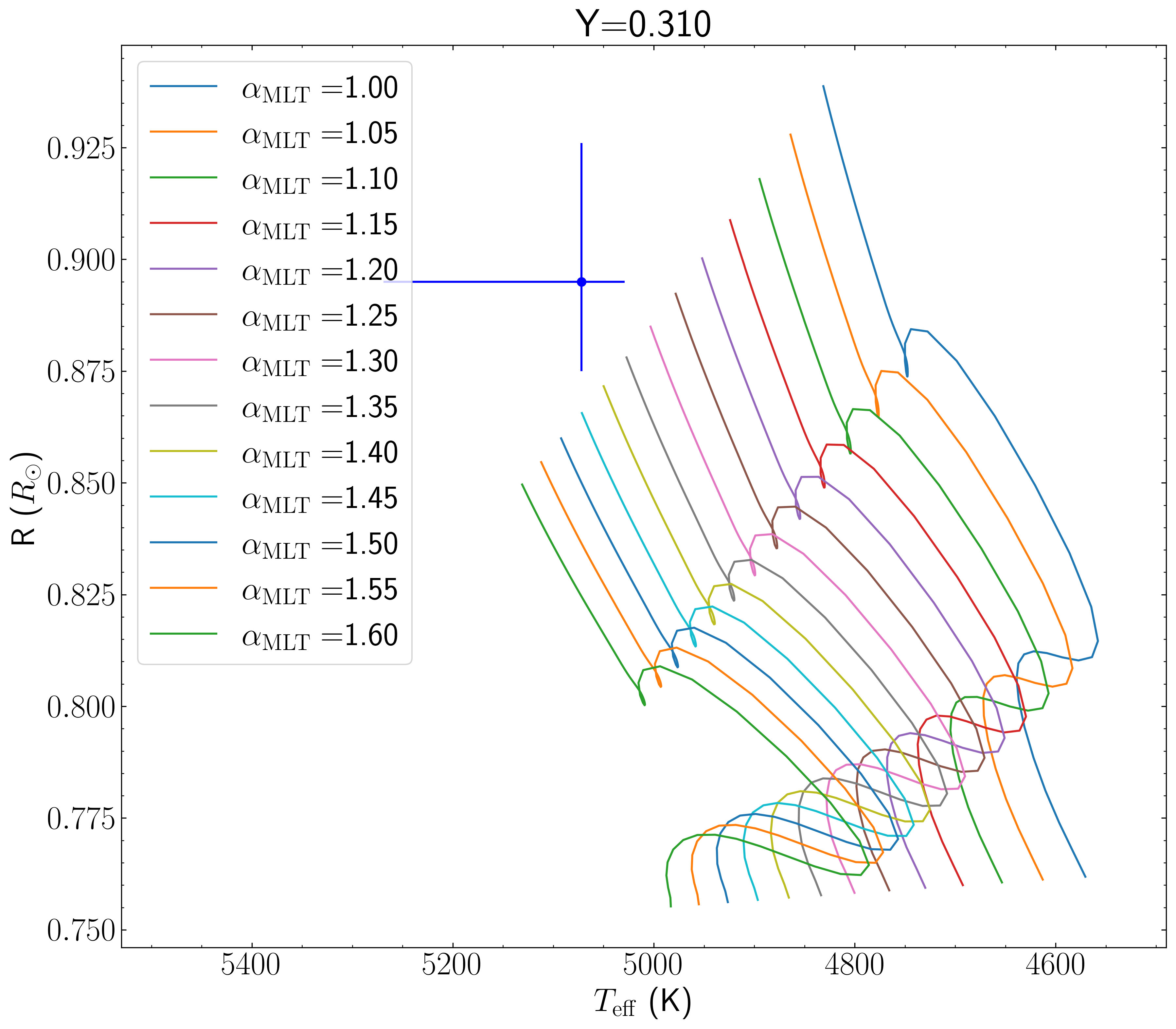}
    \includegraphics[width=0.32\linewidth]{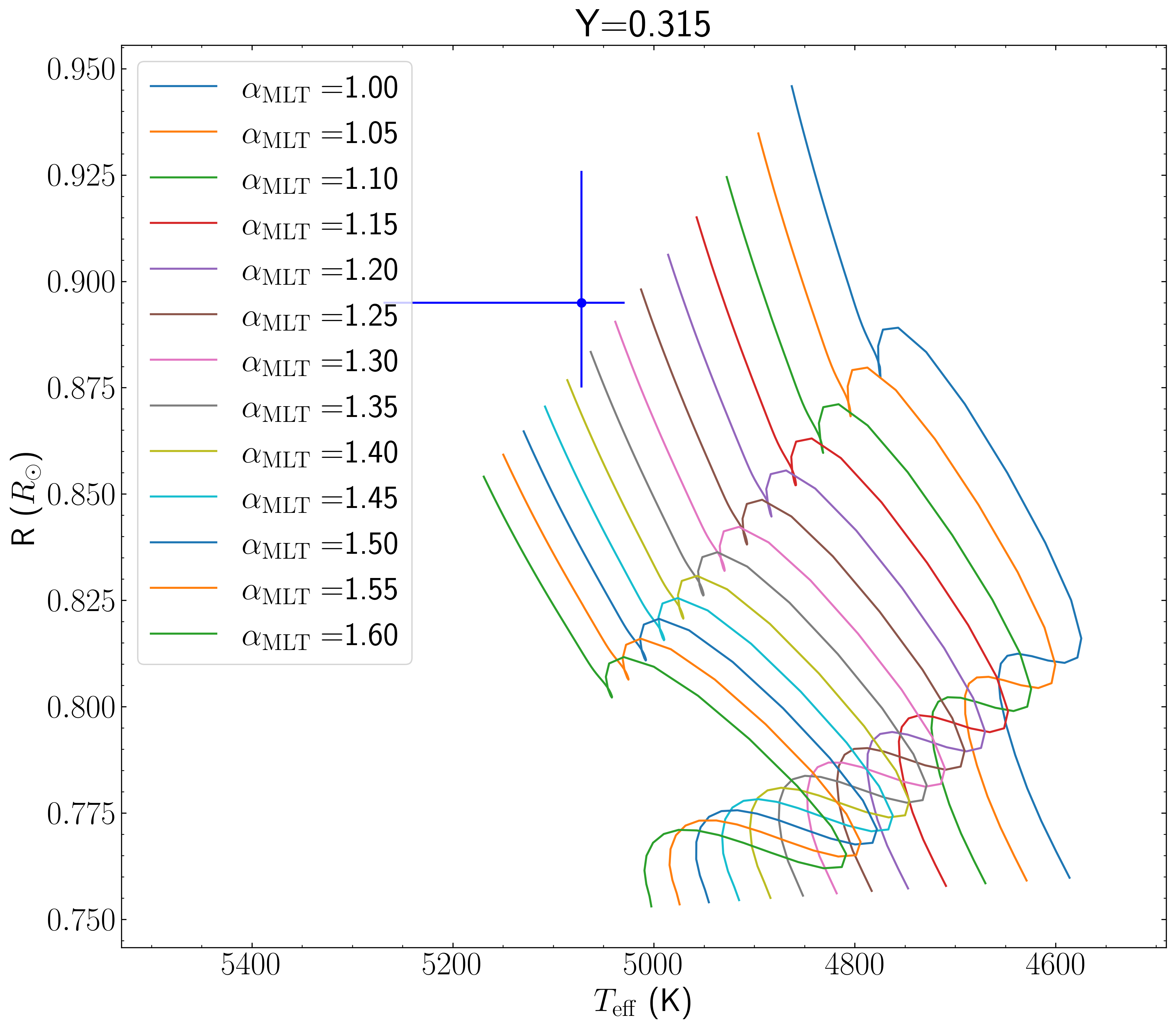}
    \includegraphics[width=0.32\linewidth]{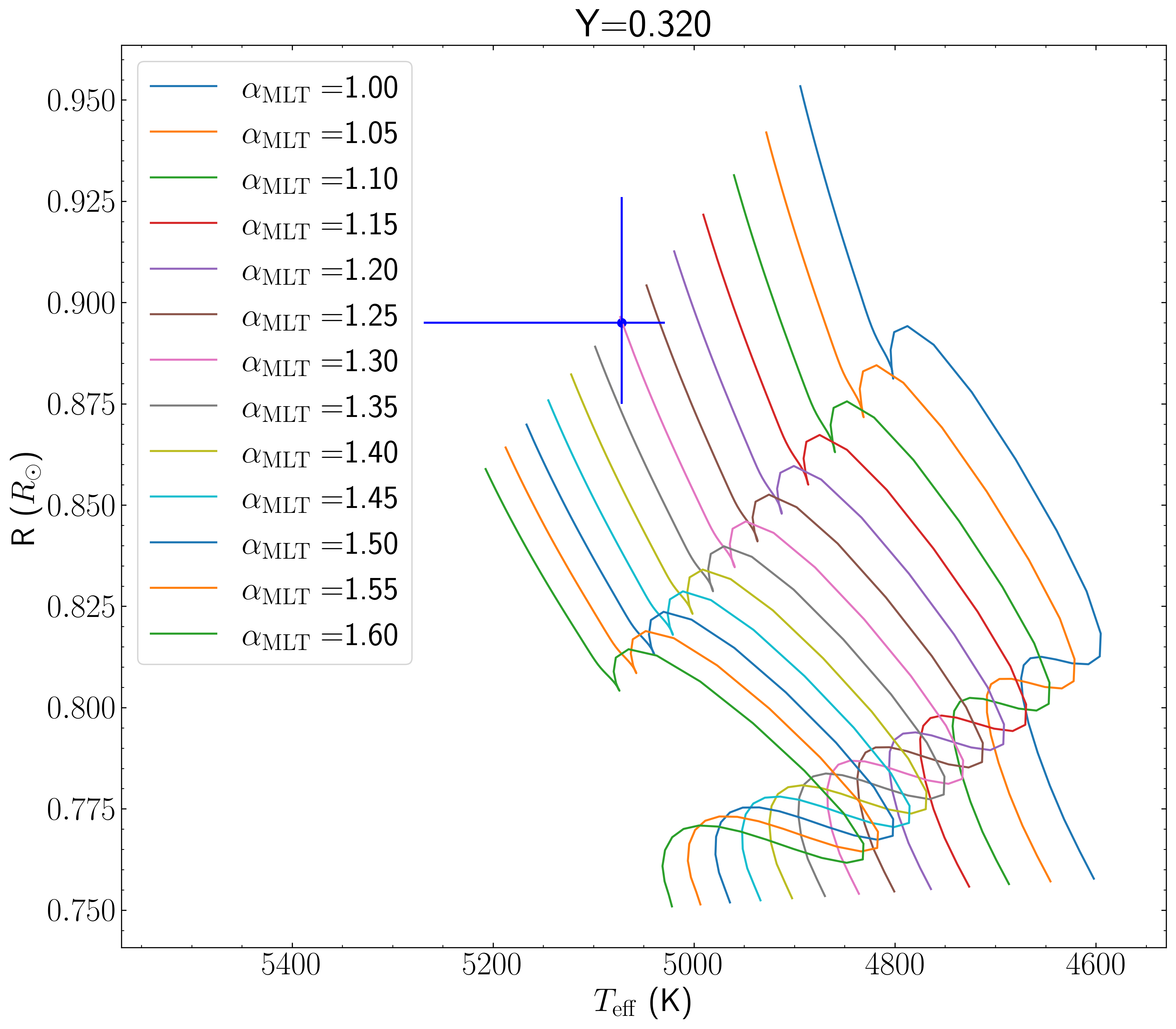}
    \includegraphics[width=0.32\linewidth]{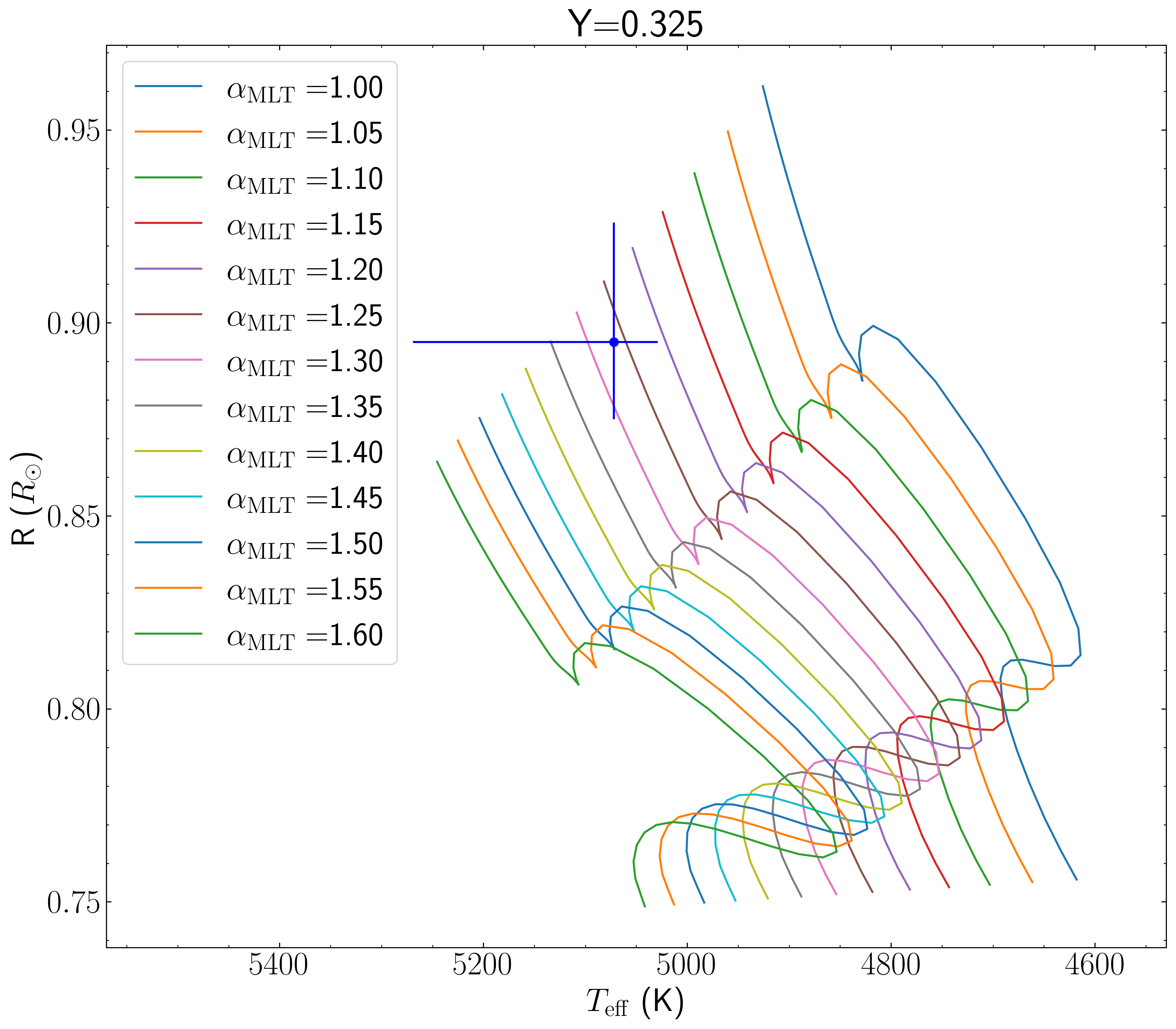}
    \includegraphics[width=0.32\linewidth]{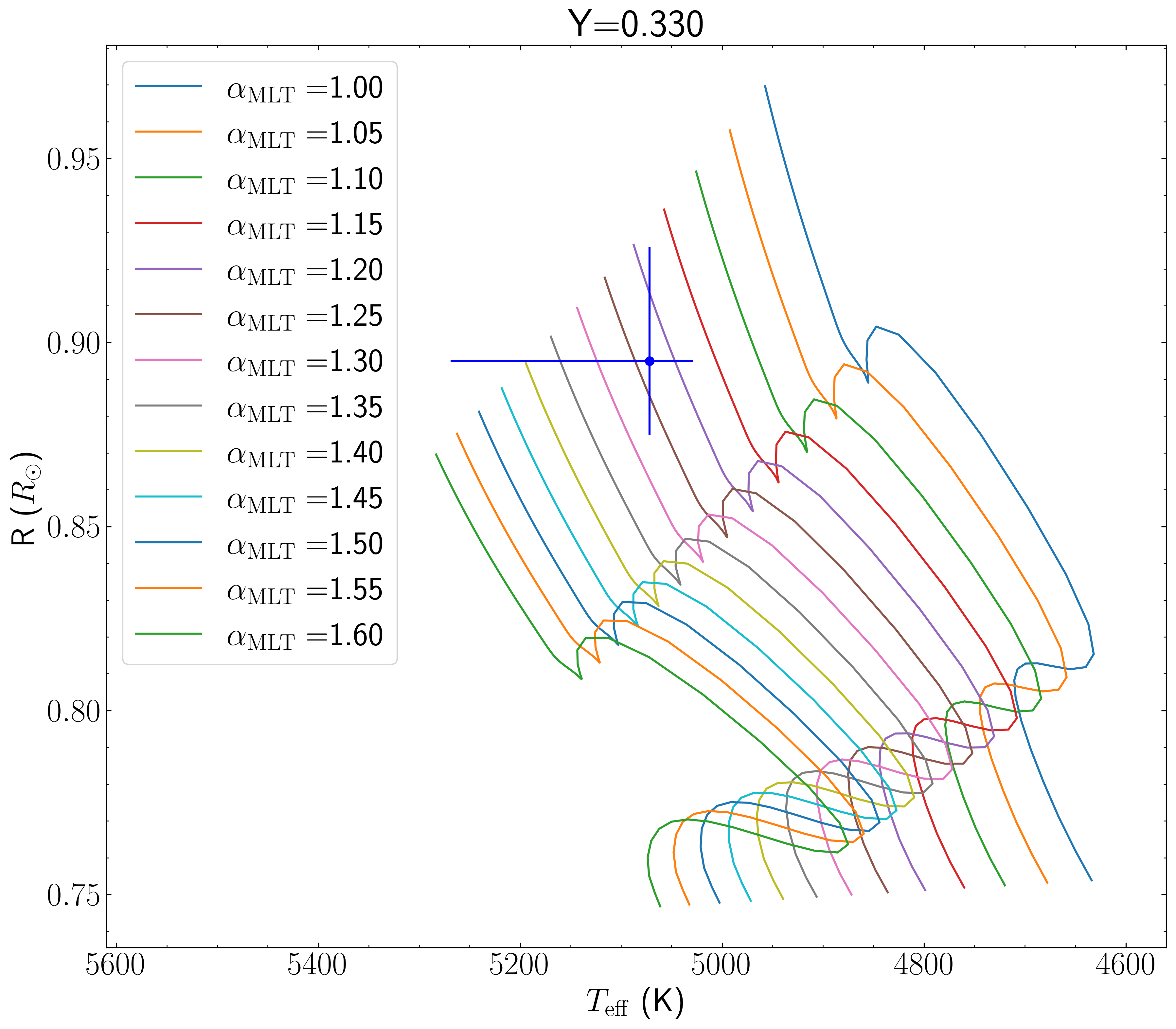}
    \includegraphics[width=0.32\linewidth]{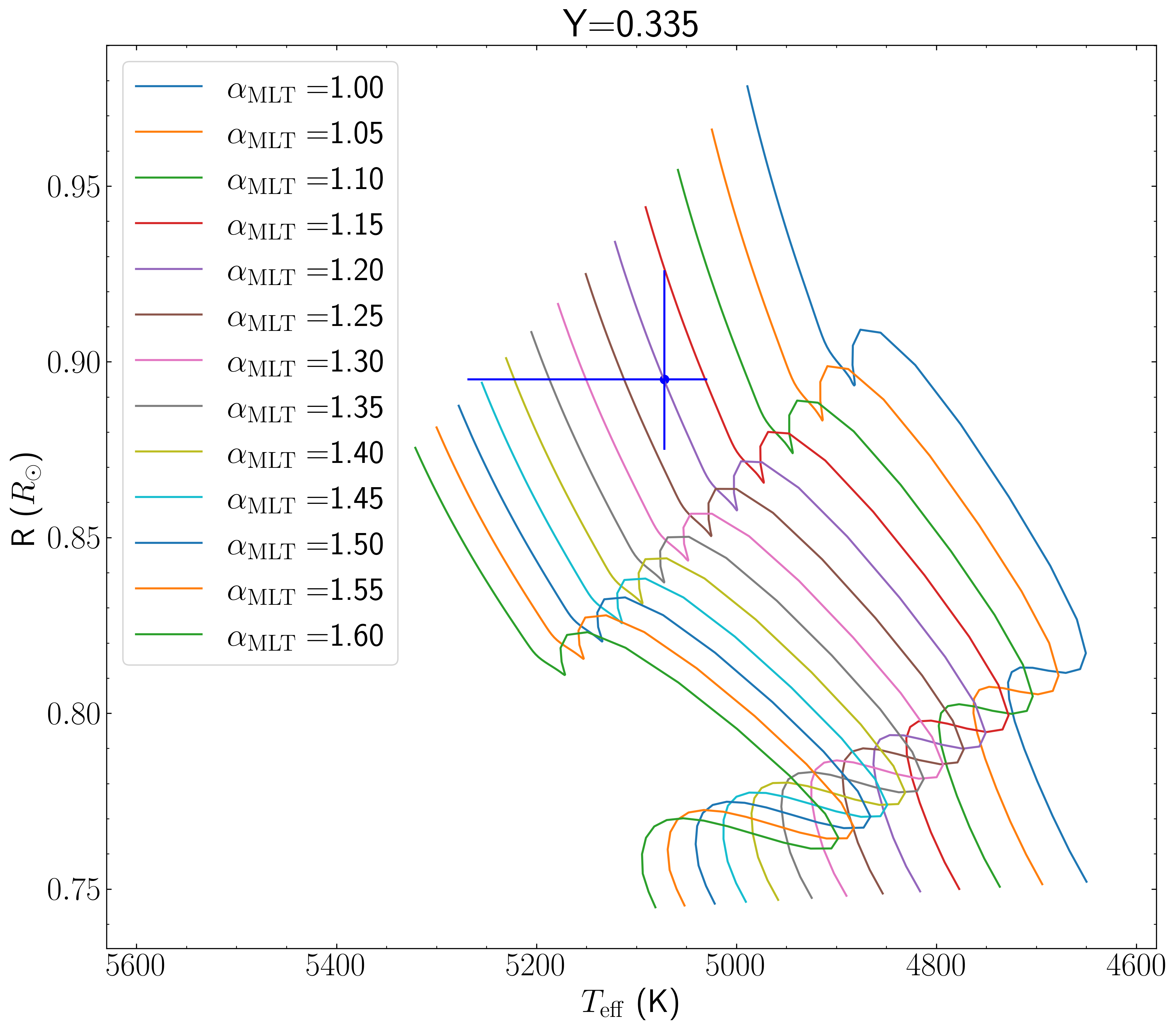}
    \includegraphics[width=0.32\linewidth]{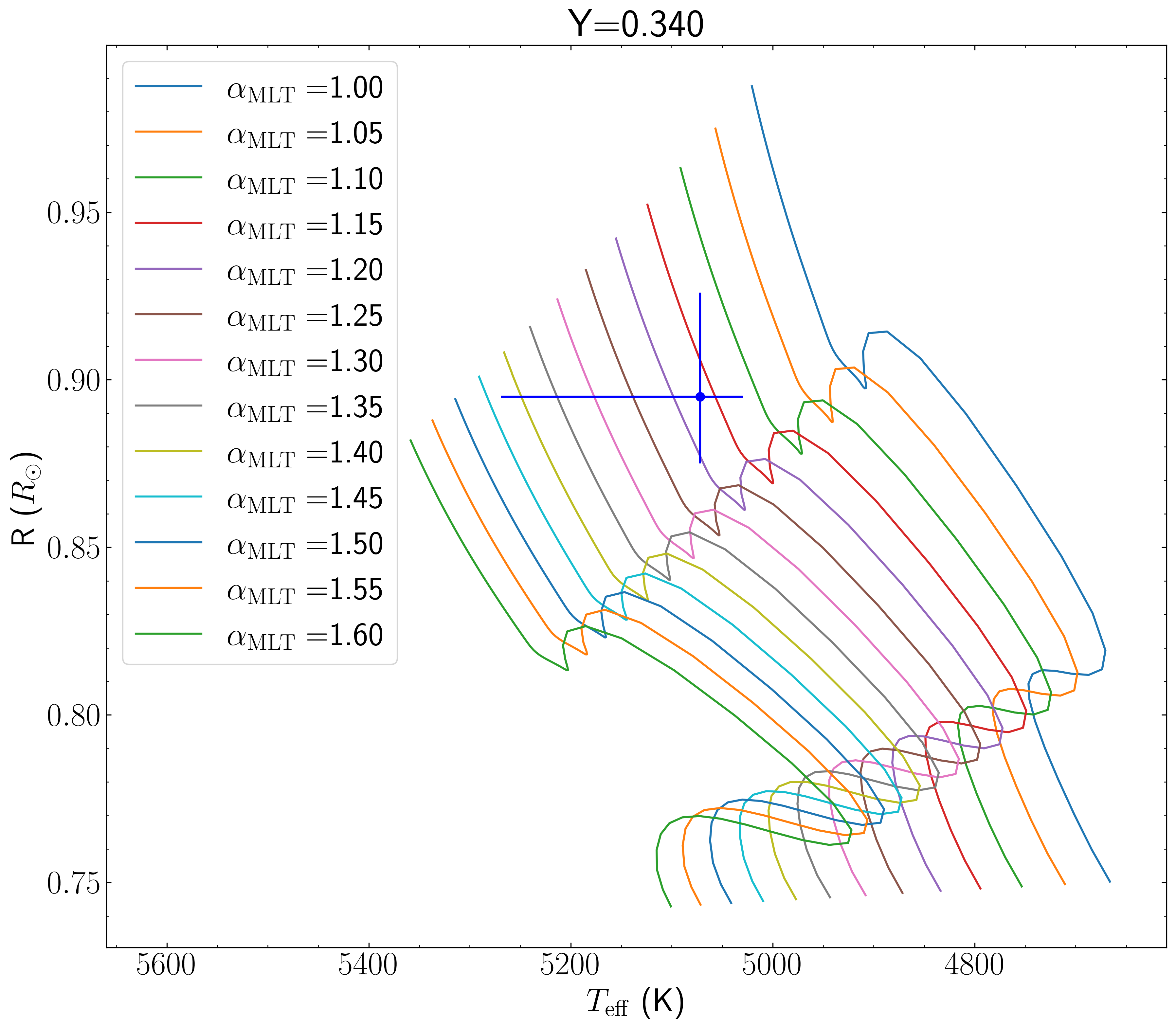}
    \includegraphics[width=0.32\linewidth]{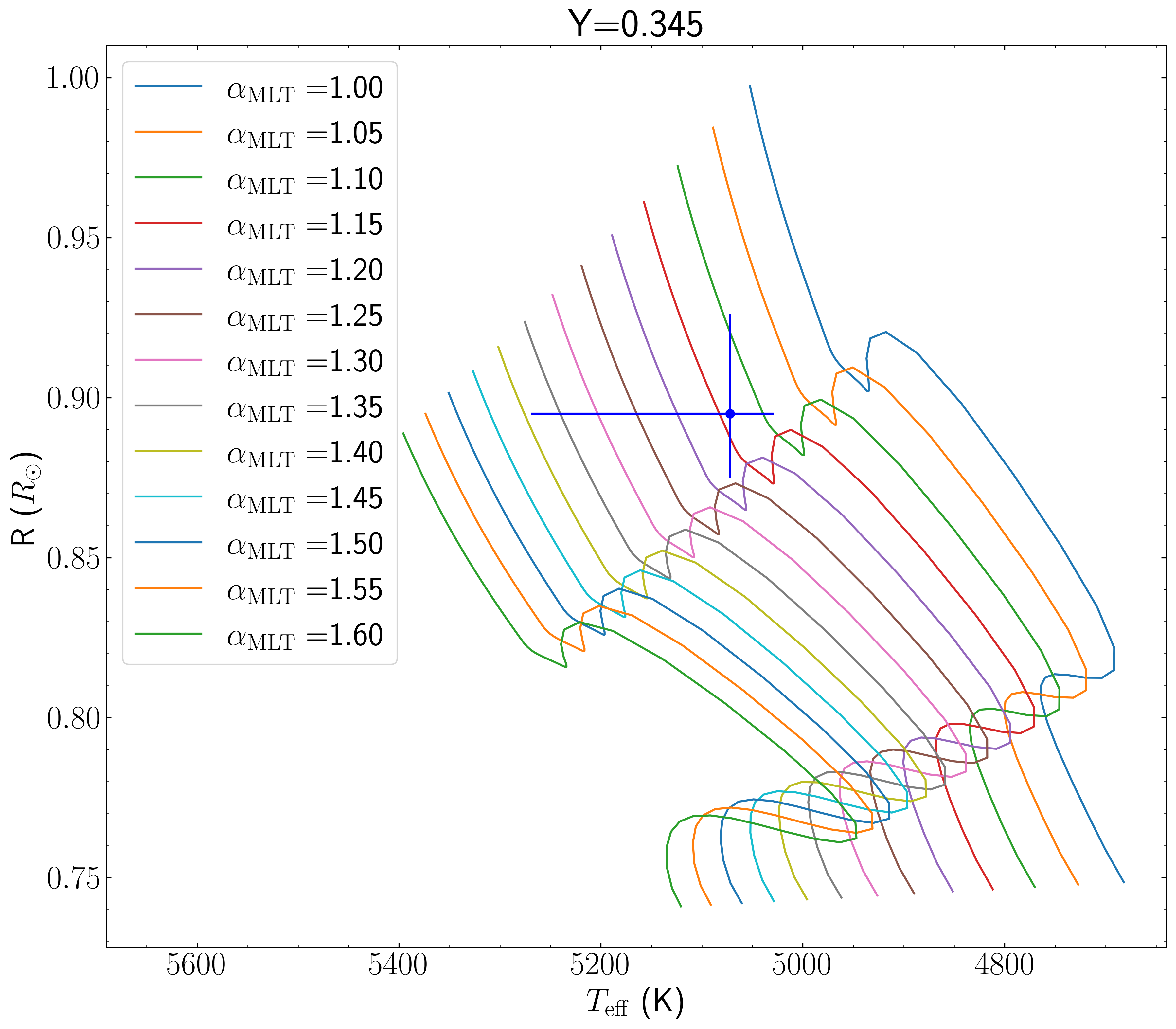}
    \includegraphics[width=0.32\linewidth]{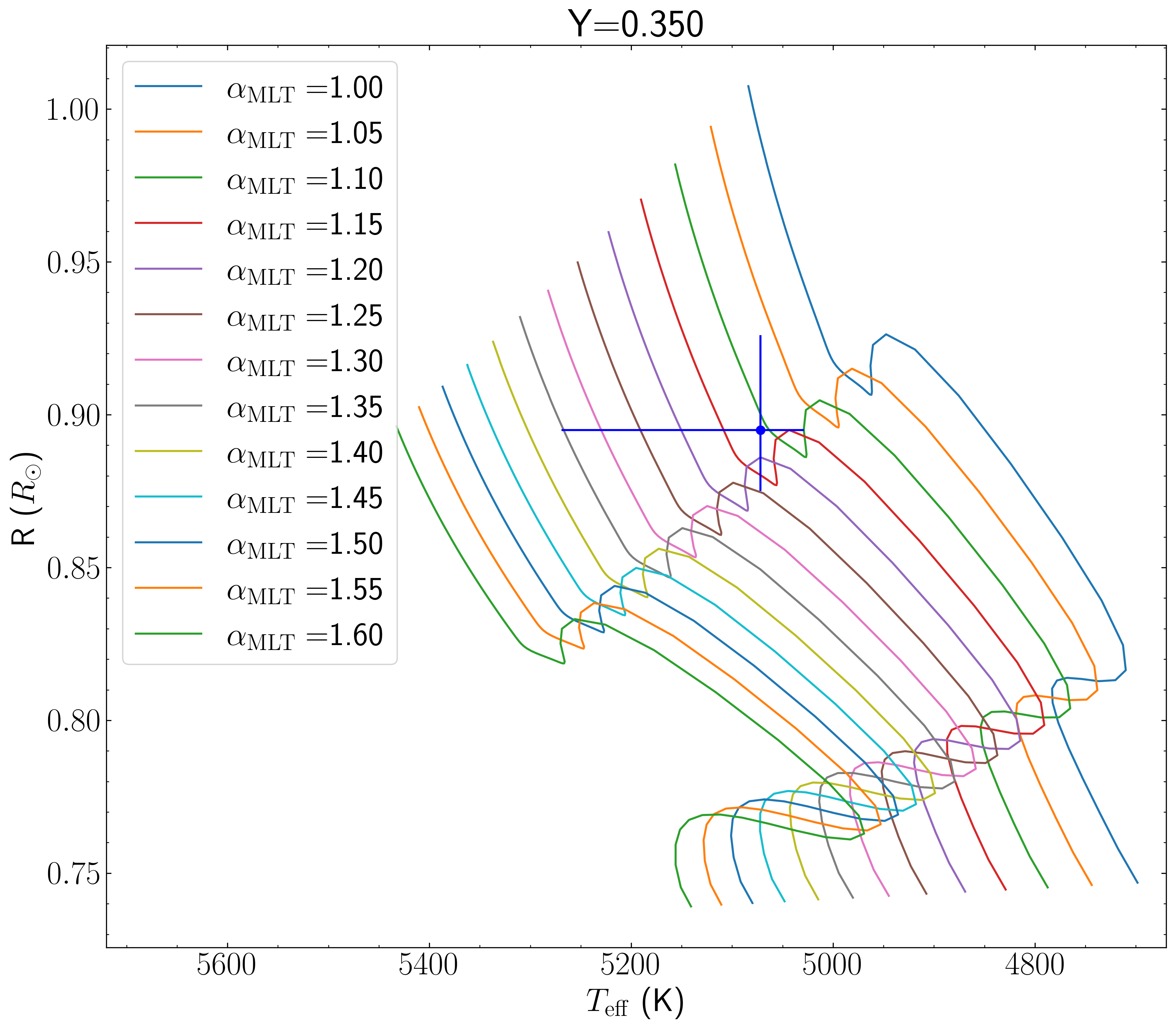}
    \caption{The grid of evolutionary tracks constructed using \texttt{MESA} for the secondary component of V375\,Cep, with $Y$ values ranging from 0.295 to 0.350 in steps of 0.005 and $\alpha_{\rm MLT}$ values ranging from 1.0 to 1.6 in steps of 0.05.}
    \label{fig:MESA_Y}
\end{figure}

Figure~\ref{fig:MESA_Y} shows the evolution tracks with different $Y$ and $\alpha_{\rm MLT}$ values and the position of the secondary component of V375\,Cep in the $R/R_{\odot}$–$T_{\rm eff}$ diagram.

\bibliographystyle{aasjournalv7}



\end{document}